\documentclass[12pt]{article}

\usepackage[margin=1.15in]{geometry}
\usepackage{amsmath,amssymb,amsthm}
\usepackage{mathtools}
\usepackage{hyperref}
\usepackage{natbib}
\usepackage{microtype}
\usepackage{booktabs}
\usepackage{enumitem}
\usepackage{cleveref, comment}
\usepackage[dvipsnames]{xcolor}
\hypersetup{colorlinks=true, linkcolor=MidnightBlue, citecolor=MidnightBlue,
urlcolor=MidnightBlue}
\usepackage{subcaption}

\newtheorem{theorem}{Theorem}
\newtheorem{lemma}{Lemma}
\newtheorem{corollary}{Corollary}
\newtheorem{proposition}{Proposition}
\theoremstyle{definition}

\newtheorem{remark}{Remark}
\newtheorem{example}{Example}
\newtheorem{assumption}{Assumption}

\newcommand{\E}{\mathbb{E}}
\newcommand{\Prob}{\mathbb{P}}

\newcommand{\tr}{\operatorname{tr}}

\newcommand{\Var}{\operatorname{Var}}

\DeclareMathOperator*{\argmin}{arg\,min}

\newcommand{\Efold}{\widehat{\mathcal{E}}}
\newcommand{\Gevent}{\mathcal{G}}

\title{IV Inference Robust to Weak Identification and Treatment Effect Heterogeneity}
\author{Runtong Ding and Luther Yap\thanks{Ding: Princeton University (email: rd5964@princeton.edu); Yap: National University of Singapore (email: lyap@nus.edu.sg). Various versions of Claude and ChatGPT provided research assistance with idea exploration, programming, and copyediting. }}
\date{\today}

\begin{document}
\maketitle

\begin{abstract}\noindent
We consider inference for the two-stage-least-squares (TSLS) estimand in the instrumental variables (IV) setting with a fixed number of random instruments that is simultaneously robust to heterogeneity in treatment effects and identification strength. 
We contribute two valid score tests. 
The first test splits the sample into two independent folds, one of which calibrates the nuisance feature in a first step, while the other constructs the score statistic in the second step. It is asymptotically equivalent to the Wald test under strong identification and a first step that vanishes sufficiently slowly relative to signal strength. The second test adapts a general-purpose Berger-Boos inference procedure to this context by using a convex ordering formulation that makes the previously intractable high-dimensional optimization implementable.
We discuss and show in simulations how the sample-splitting approach could be more powerful when the number of instruments is larger, so we propose using convex ordering for a small number of instruments and switching to sample splitting when the number of instruments is larger. 
These tests are more broadly applicable to any quadratic functional of a potentially weakly identified nuisance vector under a known noise distribution.
\end{abstract}

\section{Introduction}
\label{sec:introduction}

Many empirical studies in economics involve instrumental variable (IV) models with more than one instrument. In these settings, the two-stage-least-squares (TSLS) estimator is the dominant approach, possibly because the TSLS estimand has been shown to be interpretable as a weighted average of treatment effects under treatment effect heterogeneity. Economic applications in IV may contain weak instruments and are likely to display arbitrary heteroskedasticity. Somewhat surprisingly, in spite of a large literature on TSLS inference with a fixed number of instruments, there does not yet exist an inference procedure that is simultaneously robust to heterogeneity in treatment effects, identification strength, and heteroskedasticity in this literature. We fill this gap.

This paper considers inference for the TSLS estimand when the number of instruments is finite and greater than one. This problem can be formulated as one of inference on a quadratic functional with weakly identified nuisance parameters. While there are general-purpose methods that have been developed for this class of problems, they are either very conservative (e.g., the projection method) or intractable (e.g., Berger-Boos). We exploit the structure of the TSLS problem to develop two methods that are both tractable and more powerful than existing general-purpose methods. 

Our main contribution is a practical tool that is fully robust in the IV setting. In developing this practical tool, we also contribute a theoretical insight on how, in order to attain uniform coverage of a scalar target, it suffices to cover the nuisance parameters pointwise rather than uniformly. 

To motivate the significance of our study for practitioners, we first explain the problem of TSLS inference with weak identification and heterogeneity in \Cref{sec:iv}. We present simulation evidence to show that non-robust tests (such as Wald inference for TSLS) can severely over-reject under the null when instruments are weak or treatment effects are heterogeneous. While general-purpose methods such as the projection method are valid, they are extremely conservative. 

We explain our proposal and prove its validity in \Cref{sec:validity}. We develop two score tests --- sample splitting (SS) and convex ordering (CO). SS can be more powerful than CO when the number of instruments $k$ is large, so we propose using CO when $k$ is small and SS when $k$ is large. 
In the sample-splitting method, we split the sample into two independent folds. We use one fold to calibrate the nuisance feature and construct the critical value in a first step, and we use the second fold to construct the score statistic that can then be compared against the critical value. Unlike existing methods in econometrics that work with nuisance parameters, we exploit the structure of the TSLS problem by observing that the object of interest is a scalar while the nuisance parameter is high dimensional. Instead of covering a high-dimensional nuisance parameter uniformly, it suffices to cover the nuisance parameter pointwise over a set of draws from a known distribution for uniform coverage of the target scalar. This trick can yield smaller critical values and hence a more powerful test. 
In convex ordering, we follow the logic of the existing \citet{berger1994p} method. However, the standard Berger-Boos method includes a high-dimensional optimization problem, which leads to numerical problems such as not finding the global optima or being computationally expensive. We overcome this problem by observing that the target object can be bounded above by the conditional value at risk, which simplifies the computation.

Beyond validity, we argue that SS and CO are efficient in \Cref{sec:efficiency}. First, we show that under strong identification and a first step that vanishes sufficiently slowly relative to signal strength, SS is asymptotically equivalent to TSLS-Wald, while CO widens the inverted $95\%$ confidence interval by approximately $20\%$. We isolate the efficiency of first-step calibration in SS and BB and argue that the length of the first-step nuisance set constructed by the former increases at a slower rate in $k$. We also provide heuristic comparisons between our procedures and existing methods including the projection method and \citet{andrews2016geometric}. 

Our simulations (\Cref{sec:simulations}) confirm our theoretical results and numerically show how our proposals can be substantially more powerful than the projection method even at $k=5$, when they can be as powerful as or even more powerful than the minimum distance test by \citet{andrews2016geometric}. 

While we focus on the leading case of TSLS, we discuss in \Cref{sec:validity} how our approach to inference can be applied more generally to problems with nuisance parameters. 

\subsection{Literature review}
This paper is related to the literature on weak instruments and heterogeneous treatment effects. The tests of \citet{moreira2003conditional}, \citet{kleibergen2005testing} and \citet{andrews2016conditional} are robust to weak instruments but impose homogeneous treatment effects. \citet{lee2018consistent} allows different instruments to identify different LATEs but requires strong identification for inference. More recently, \citet{kleibergen2025double} develop a test robust to both weak identification and misspecification for the minimizer of the population continuously updating GMM criterion. However, the same argument that \citet{kolesar2013estimation}
makes for the limited information maximum likelihood (LIML)
estimand implies that this minimizer can lie outside the
convex hull of the LATEs, as we illustrate in
Example~\ref{eg:liml_failure}. We retain the TSLS estimand and its interpretation as a convex average of LATEs.

This paper is also related to inference with nuisance parameters. The projection method \citep{dufour1997some} and geometry-based minimum-distance approaches (e.g., \citet{andrews2016geometric}) have been adopted for inference when there are nuisance parameters, but these general-purpose methods are very conservative. \citet{berger1994p} maximize a quantile over values that the nuisance parameters can take, but this approach can result in a multidimensional nonconvex optimization problem in our setting.\footnote{The original formulation maximizes a p-value, which is equivalent to what we describe here for a continuous score.} Our approach exploits the quadratic structure of the TSLS problem to develop two computationally tractable procedures that, in simulations, are more powerful than projection and the minimum distance test in \citet{andrews2016geometric}. 

\section{Identification and inference in IV models under weak identification and heterogeneity}
\label{sec:iv}

We first introduce the instrumental variables (IV) model of interest. We then summarize results in the literature on the causal interpretation of the TSLS estimand and present an example where alternative estimands fail to identify a convex average of treatment effects. We discuss the general invalidity of existing methods developed for inference on the TSLS estimand that are not robust to either weak identification or treatment effect heterogeneity. In Monte Carlo simulations, we show that they have severe size distortions. Finally, we address the limitations of general-purpose methods for weak-identification-robust inference: they are either overly conservative or computationally intractable in this setting.

\subsection{Model}
Consider the following IV model for observations 
$\mathcal{D}_{in}=(\mathcal{Y}_{in}, \mathcal{X}_{in}, \mathcal{Z}_{in}', W_{in}')'$, $i=1,\dotsc, n$, which are i.i.d. within each row $n$. All components of $\mathcal{D}_{in}$ can be discrete, continuous, or mixed, and we suppress the row index $n$ from their subscripts below. $\mathcal{Y}_i$ is a scalar outcome, $\mathcal{X}_i$ is a scalar endogenous variable, $\mathcal{Z}_i$ is a vector of instruments with fixed dimension $k$, and  $W_i$ is a vector of covariates of fixed dimension $l$ that includes a constant.

Let $\mathsf{X}$ be the treatment domain containing the support of $\mathcal{X}_i$, and let 
$\mathsf{Z}(w)=\operatorname{supp}(\mathcal Z_i\mid W_i=w)$
be the conditional support of the instruments $\mathcal{Z}_i$ given $W_i=w$. Suppose there exist
a latent random vector $U_i$ and measurable functions $\xi$, $\psi$
such that, on a common event of probability one, for every $z\in \mathsf{Z}(W_i)$ and every $x\in \mathsf{X}$, 
\begin{align}
\label{eq:iv_model}
    \text{(Potential outcomes)}\quad &\mathcal{X}_i(z)=\xi(z,W_i, U_i)\in \mathsf{X}, \quad \mathcal{Y}_i(x,z)= \mathcal{Y}_i(x)=\psi(x,W_i, U_i) \nonumber\\ 
    \text{(Consistency)}\quad &\mathcal{X}_i=\mathcal{X}_i(\mathcal{Z}_i), \quad \mathcal{Y}_i=\mathcal{Y}_i(\mathcal{X}_i) \quad \text{almost surely.}
\end{align}
$\mathcal{Y}_i(x,z)= \mathcal{Y}_i(x)$ imposes the exclusion restriction. Validity of instruments $\mathcal{Z}_i$ given $W_i$ follows from further imposing 
\begin{align}
\label{eq:iv_ra}
\text{(Conditional random assignment)} \quad U_i \perp \mathcal{Z}_i \mid W_i. 
\end{align}
Define the reduced-form coefficients $\pi_{Y,n},\pi_n$ and residuals $\zeta_i, \eta_i$ by the population linear projections of $\mathcal{Y}_i$ and $\mathcal{X}_i$ on 
$R_i:=(\mathcal{Z}_i',W_i')'$ as follows. 
\begin{align}
\label{eq:iv_reduced_form}
    \mathcal{Y}_i = \mathcal{Z}_i'\pi_{Y,n} + W_i'\gamma_{Y,n} + \zeta_i, \quad &E[\zeta_iR_i] = 0_{k+l}, \nonumber\\
    \mathcal{X}_i = \mathcal{Z}_i'\pi_n + W_i'\gamma_n + \eta_i, \quad &E[\eta_iR_i] = 0_{k+l}. 
\end{align}

Identification can be arbitrarily weak along sequences with local-to-zero first-stage coefficients $\pi_n$, and treatment effects can be heterogeneous since we do not impose $\pi_{Y,n} = \pi_n b$ for some $b\in \mathbb{R}$. In addition, the conditional expectations $E[\mathcal{Y}_i|R_i]$, $E[\mathcal{X}_i|R_i]$ need not be linear. 

\subsection{Causal identification by the TSLS estimand}

Assume in addition that the conditional expectation of the instruments $\mathcal{Z}_i$ is linear in the covariates $W_i$: 
\begin{align}
\label{eq:iv_linear}
    E[\mathcal{Z}_i|W_i]=\delta'W_i \text{ for some }\delta\in \mathbb{R}^{l\times k}. 
\end{align}
Let $Y_i$, $X_i$ and $Z_i$ be the \emph{population} regression residuals of $\mathcal{Y}_i, \mathcal{X}_i, \mathcal{Z}_i$ after projecting out the covariates $W_i$, and let $\Sigma_Z := E[Z_iZ_i']$, the Moore–Penrose pseudoinverse of which is $\Sigma_Z^{+}$. Then the TSLS estimand $\beta\equiv \beta_n$ can be expressed as 
\begin{align}  
\label{eq:def_tsls_estimand}
    \beta_n = \argmin_{b\in \mathbb{R}} E[(Y_i-X_ib)Z_i]'\Sigma_Z^{+}E[(Y_i-X_i b)Z_i]. 
\end{align}
We suppress the subscript $n$ when testing whether $\beta_n$ equals a fixed null value $\beta_0\in \mathbb{R}$. 
Under the relevance condition $\pi_n'\Sigma_Z \pi_n>0$, $\beta = (\pi_{Y,n}'\Sigma_Z \pi_n)/(\pi_n'\Sigma_Z \pi_n)$. It is, by definition, the pseudo-true value for the parameter of interest $b$ in a GMM model with the potentially misspecified moment condition 
\begin{align}
\label{eq:gmm_mmt_cond}
    E[(Y_i-X_ib )Z_i]=0_k
\end{align}
and weight matrix $\Sigma_Z^{+}$. With homogeneous treatment effects, $\beta$, which satisfies $\Sigma_Z^{1/2}(\pi_{Y,n}-\pi_n\beta)=0_k$, is the unique value of $b$ at which \eqref{eq:gmm_mmt_cond} holds and hence identifies the treatment effect; under heterogeneous treatment effects and with more than one instrument $k\geq 2$, a value of $b$ that satisfies \eqref{eq:gmm_mmt_cond} may not exist. 

The estimand $\beta$ is known to have a causal interpretation as a convex combination of individual marginal effects under a general set of conditions, including the monotonicity of the conditional mean of the fitted first stage $Z_i'\pi_n$ 
over the support of the treatment $\mathcal{X}_i$ conditional on $(W_i,U_i)$ for almost every $(W_i,U_i)$. A formal statement of this result with one instrument is given by \citet{kolesar2025dynamic}, and its generalization to a fixed number of instruments is given in Appendix \ref{app:tsls_causal_threorem}. Below, we illustrate the causal interpretation of the TSLS estimand in the LATE framework of \citet{ImbensAngrist1994} with a binary treatment, discrete instruments and discrete covariates. 

\begin{proposition}[Causal identification by TSLS in a LATE framework]
\label{prop:tsls_id_late}
    Suppose treatment is binary $\mathcal{X}_i\in \left\{0,1\right\}$ and both the instruments $\mathcal{Z}_i$ and the covariates $W_i$ have finite supports. Label each element in the support of $W_i$ by $w\in \left\{1,\dotsc, G\right\}$ and denote the support of $\mathcal{Z}_i$ given $W_i=w$ by $z_{1w},\dotsc, z_{J_w w}$ for $J_w\in \mathbb{N}$. Assume \eqref{eq:iv_model}, \eqref{eq:iv_ra}, \eqref{eq:iv_linear} and the following:
    \begin{enumerate}
        \item[(i)] (Relevance) $\pi_n'\Sigma_Z \pi_n >0$; 
        \item[(ii)] (Monotonicity) $\mathcal{X}_i(z_{1w})\leq \dotsc \leq \mathcal{X}_i(z_{J_w w})$ almost surely conditionally on each $W_i=w$, and $\bar{\Delta}_p(w,z_{jw}):= E[(Z_i'\pi_n)\mathbf{1}[\mathcal{Z}_i\in \left\{z_{jw}, \dots, z_{J_w w}\right\}]\mid W_i=w]\geq 0$.
    \end{enumerate}
    Then, with $p(w,z_{jw}):=\Prob(\mathcal{X}_i=1|\mathcal{Z}_i=z_{jw},W_i=w)$ and $\Delta_p(w,z_{jw}):=p(w,z_{jw})-p(w,z_{(j-1)w})$ for $j\geq 2$, the TSLS estimand $\beta$ in \eqref{eq:def_tsls_estimand} can be expressed as 
    \begin{align*}
        \beta=\sum_{1\leq w\leq G} \sum_{\substack{j:2\leq j\leq J_w,\\
        \Delta_p(w,z_{jw})>0}} \omega_{jw} \cdot \text{LATE}(j,w),
    \end{align*}
    where, for each complier group $(j,w)$ satisfying $2\leq j\leq J_w$ and $\Delta_p(w,z_{jw})>0$, the local average treatment effect $\text{LATE}(j,w)$ and the corresponding weight $\omega_{jw}$ are 
    \begin{align*}
        \text{LATE}(j,w) &=E[\mathcal{Y}_i(1)-\mathcal{Y}_i(0)|\mathcal{X}_i(z_{jw})>\mathcal{X}_i(z_{(j-1)w}), W_i=w], \\
        \omega_{jw} &= \frac{\Prob(W_i=w) \Delta_p (w,z_{j w}) \bar{\Delta}_{p}(w,z_{jw})}{\pi_n'\Sigma_Z \pi_n }. 
    \end{align*}
    Furthermore, the weights satisfy 
    \begin{align*}
        \omega_{jw} \geq 0 , \quad \sum_{1\leq w\leq G} \sum_{\substack{j:2\leq j\leq J_w\\  \Delta_p(w,z_{jw})>0}} \omega_{jw} =1. 
    \end{align*}
\end{proposition}

\paragraph{The CU-GMM estimand may not have a causal interpretation.} When the treatment effect is homogeneous, i.e., $\mathcal{Y}_i(1)-\mathcal{Y}_i(0)$ is the same for all $i$, it is, under standard regularity conditions, identified by both the TSLS estimand $\beta$ and the 
continuously updating GMM (CU-GMM) estimand \citep{hansen1996finite}
\begin{align*}
    \beta_{CU} &:= \argmin_{b\in \mathbb{R}} E[(Y_i-X_ib)Z_i]'V_g(b)^{+} E[(Y_i-X_i b)Z_i], 
\end{align*}
where $V_g(b)=\text{Var}((Y_i-X_i b)Z_i)$ is the moment covariance, 
the inverse of which is the optimal weight under correct specification and standard strong-identification conditions.\footnote{It is standard in the literature to assume that the asymptotic limit of the moment covariance exists and to define $V_g(b)$ as this limit. We leave out the limit operator, as our setup does not impose the existence of this limit. The plug-in estimator for  $V_g(b)$ does not change.}\footnote{Unlike the TSLS and LIML estimands, the CU-GMM estimand computed before residualization, $\beta_{CU2}$, defined in Appendix~\ref{app:other_estimands}, differs from $\beta_{CU}$ in general when \eqref{eq:gmm_mmt_cond} is misspecified, e.g., under heterogeneous treatment effects. We computed both for Example~\ref{eg:liml_failure}.} $\beta_{CU}$ is the object of interest studied in \citet{kleibergen2025double}. Under the additional conditions that the reduced-form regression errors are homoskedastic, the conditional expectations $E[\mathcal{Y}_i\mid R_i]$, $E[\mathcal{X}_i\mid R_i]$ are linear, and the signal is weak in the sense that $\sqrt{n}\pi_n, \sqrt{n}\pi_{Y,n}=O(1)$, $V_g(b)$ is asymptotically equal to the inverse of the weight matrix for the LIML estimand $\beta_{LIML}$ defined in Appendix~\ref{app:other_estimands}. 

However, under heterogeneous treatment effects, $\beta_{CU}$ may not have a causal interpretation: since there may not exist any $b$ for which  \eqref{eq:gmm_mmt_cond} holds, $\beta_{CU}$ may assign a negative weight to a particular $\text{LATE}(j,w)$ when minimizing the instrument-explained variance \emph{relative to} the residual variance $V_g(b)$. The same argument is made by \citet{kolesar2013estimation} to demonstrate 
the lack of a causal interpretation for the LIML estimand. In the following example, while both LATEs are nonnegative, both $\beta_{CU}$ and $\beta_{LIML}$ lie far outside the convex hull of the LATEs with a wrong negative sign. 

\begin{example}[The CU-GMM estimand falls outside the convex hull of treatment effects]
\label{eg:liml_failure}
    Consider independent random variables 
    \begin{align*}
        C_i &\sim \text{Bernoulli}(0.3), \quad Q_i \sim \text{Bernoulli}(0.5),\\ 
        v_i &\sim \text{Uniform}[0,1], \quad u_i \sim 0.16  (\text{Bernoulli}(1/2)-1/2). 
    \end{align*}
    Define the potential outcomes by 
    \begin{align*}
        \mathcal{X}_i(q) &= \mathbf{1}\left[\frac{1-\delta}{2}+\delta q\geq v_i\right], \quad \mathcal{Y}_i(x) = \left(2C_i+\kappa_{C_i}\mathbf{1}\left[v_i\leq \frac{1-\delta}{2}\right]\right)x+u_i,
    \end{align*}
    where $(\kappa_{0},\kappa_{1})'=(0.51,-1.05)'$ gives the differences in treatment effects between always-takers and compliers in each covariate group, and $\delta$ controls identification strength, which we keep at $\delta=0.005$ for now. 
    With $W_i:=(1,C_i)'$ and $\mathcal{Z}_i:=(Q_i, C_iQ_i)'$, this example is consistent with the model in \eqref{eq:iv_model}. The reduced form \eqref{eq:iv_reduced_form} has coefficients
    \begin{align*}
        \pi_{Y,n} = \begin{pmatrix}
            0\\
            2\delta
        \end{pmatrix}, \quad \pi_n =
        \begin{pmatrix}
            \delta\\
            0
        \end{pmatrix}, \quad \gamma_{Y,n} = \frac{1-\delta}{2}
        \begin{pmatrix}
            0.51\\
            0.44
        \end{pmatrix}, \quad \gamma_n = \frac{1-\delta}{2}\begin{pmatrix}
            1\\
            0
        \end{pmatrix}
    \end{align*}
    and reduced-form
 regression errors 
    \begin{align}
    \label{eq:eg_rf_error}           
        \eta_i &= \mathcal{X}_i-\frac{1-\delta}{2}-\delta Q_i,\nonumber\\
        \zeta_i &= u_i+2C_i\eta_i+\kappa_{C_i}\left(\mathbf{1}\left[v_i\leq \frac{1-\delta}{2}\right]-\frac{1-\delta}{2}\right)
    \end{align}
    In this special case, \eqref{eq:iv_reduced_form} gives the linear conditional expectations $E[\mathcal{Y}_i|R_i]$, $E[\mathcal{X}_i|R_i]$, and $u_i=\mathcal{Y}_i(0)$. Heterogeneous treatment effects $\beta_i = \mathcal{Y}_i(1)-\mathcal{Y}_i(0)$ are as follows: 
    \begin{center}
         \begin{tabular}{lcc}
    \hline
Stratum & $\beta_i$ (Always-takers) & $\beta_i$ (Compliers and never-takers) \\
\hline
$C_i=0$ & $0.51$   & $0$ \\
$C_i=1$ & $0.95$ & $2$ \\
\hline
\end{tabular}
    \end{center}
    Since $\Prob(\mathcal{X}_i=1\mid C_i=c, Q_i=1)-\Prob(\mathcal{X}_i=1\mid C_i=c, Q_i=0)=0.005$ for $c=0,1$, the TSLS estimand simply weights the treatment effects on the two groups of compliers by their population shares $(\Prob(C_i=0), \Prob(C_i=1))=(0.7,0.3)$, i.e., $\beta = 0.7\cdot 0 + 0.3\cdot 2= 0.6$. The table gives the corresponding values for all four estimands. 
    \begin{center}
         \begin{tabular}{lrrr}
\hline
Estimand & Value & Implied weight on $C_i=0$ & Implied weight on $C_i=1$ \\
\hline
TSLS $\beta$                       &   $0.6$   &  $0.7$   &   $0.3$   \\
CU-GMM $\beta_{CU}$ & $-3.02$ & $2.51$ & $-1.51$ \\
CU-GMM $\beta_{CU2}$ & $-3.02$ & $2.51$ & $-1.51$ \\
LIML $\beta_{LIML}$ &  $-17.76$ &  $9.88$ &  $-8.88$ \\
\hline
\end{tabular}
    \end{center}
The definitions of $\beta_{CU2}$ and $\beta_{LIML}$ are given in Appendix~\ref{app:other_estimands}. 
\end{example}

\begin{remark}[Reduced-form errors are generally heteroskedastic]
\label{rem:heteroskedasticity}
    Heteroskedasticity of the reduced-form errors $(\zeta_i,\eta_i)'$ is a feature of the model in \eqref{eq:iv_reduced_form}, arising from either of the following: 
    \begin{enumerate}
        \item[(i)] Binary treatment $\mathcal{X}_i\in \left\{0,1\right\}$. $\text{Var}(\eta_i\mid R_i)= p_i(1-p_i)$ where $p_i:=E[\mathcal{X}_i\mid R_i]$. In our example, $\text{Var}(\eta_i\mid R_i)$ is made to equal $(1-\delta^2)/4$ at all values of $R_i=(\mathcal{Z}_i',W_i')'$ on purpose to isolate the source of heteroskedasticity in (ii). For general values of $(\pi_n', \gamma_n')'$, $\text{Var}(\eta_i\mid R_i)= p_i(1-p_i)$ is not a constant; 
        \item[(ii)] Heterogeneous treatment effects $\beta_i\neq \beta$. In \eqref{eq:eg_rf_error}, the outcome reduced-form error 
        $\zeta_i$ depends on $W_i$ through $\beta_i$ as a function of $W_i$, and so does its conditional variance $\text{Var}(\zeta_i\mid R_i)$. This can occur even when the structural and first-stage errors are jointly homoskedastic, i.e., $\text{Var}((u_i,\eta_i)'\mid R_i)$ does not depend on $R_i$, which we make Example~\ref{eg:liml_failure} satisfy by setting $(\pi_n', \gamma_n')'$ at specific values. 
    \end{enumerate}
    As explained in Remark~\ref{rem:dim_nuisance}, the heteroskedasticity of reduced-form errors implies that the dimension of the nuisance space in a test for $H_0:\beta=\beta_0$ generally equals $2k$. A consequence is that general-purpose methods are either too conservative or computationally infeasible. 
\end{remark}

\subsection{Failure of nonrobust methods for TSLS inference}

We now list existing IV inference methods for the TSLS estimand in the IV literature and show their notable size distortions in simulations of the DGP in Example~\ref{eg:liml_failure}. Since TSLS-IV inference that is robust to weak identification \emph{or} treatment effect heterogeneity has been well studied in the literature, we restrict our attention to methods that are valid under at least one of these departures from the classic setup. These nonrobust tests are defined in Appendix~\ref{app:nonrobust_tests}. 

\paragraph{Weak-identification-robust tests for a homogeneous treatment effect.} The generalized Anderson-Rubin test \citep{stock2000gmm} is constructed by evaluating the overidentifying GMM moment condition in \eqref{eq:gmm_mmt_cond} at $\beta_0$, given that 
    \begin{align}
    \label{eq:gmm_mmt_cond_null}
        E[(Y_i-X_i\beta_0)Z_i] = 0_k \quad \text{under } H_0. 
    \end{align}
Its robustness to weak identification results from avoiding the estimated Jacobian of the moment condition, which can be noisy under weak identification. 
    However, as we discussed above, \eqref{eq:gmm_mmt_cond_null} does not hold in general under heterogeneous treatment effects when $k>1$. Distinct instruments can 
identify distinct weighted effects, so that a joint test of a common coefficient $\beta_0$ can overreject even when every
instrument is valid. The same argument applies to the CLR test \citep{moreira2003conditional}, the quasi-CLR test \citep{kleibergen2005testing} and the CLC test \citep{andrews2016conditional}, as they all depend on \eqref{eq:gmm_mmt_cond_null} for validity. Below, we present simulation results for Example~\ref{eg:liml_failure} where the Anderson-Rubin and quasi-CLR tests overreject substantially. 

\paragraph{Misspecification-robust tests valid under a strong signal.} The LM/score, Wald and LR tests for \eqref{eq:def_tsls_estimand} that use $\chi_{1,1-\alpha}^2$ as the critical value are valid under strong-identification conditions defined in Appendix~\ref{app:tsls_trinity}, when they are also asymptotically equivalent to each other, provided that the LM and Wald tests use misspecification-robust variance estimators and the LR test does not impose $\pi_{Y,n}=\pi_{n}\beta_0$ on the restricted model. This is not surprising, given that their counterparts under a homogeneous treatment effect are also nonrobust to weak identification \citep{StaigerStock97}. Below, we present simulation results where the misspecification-robust TSLS-Wald test overrejects when $\sqrt{n}\pi_{Y,n}, \sqrt{n}\pi_n$ are fixed as $n$ increases in the design of  Example~\ref{eg:liml_failure}.

\begin{example}[Example~\ref{eg:liml_failure} under a weak signal, when nonrobust tests overreject]
\label{eg:nonrobust}
Now consider Example~\ref{eg:liml_failure} with $\delta= 2/\sqrt{n}$ and $n=20000$, so that $\beta_0=0.6$ and the population mean of the effective first-stage $F$ statistic is $E[F_{\text{eff}}]=3.00$. The number of replications is $25000$ for quasi-CLR and $100000$ for the other tests. 

\begin{center}
\begin{tabular}{lr}
\hline
Test at nominal level 5\% & Rejection rate \\
\hline
Misspecification-robust TSLS-Wald & 11.62\% \\
Anderson-Rubin & 99.99\% \\
quasi-CLR & 98.26\% \\
\hline
\end{tabular}
\end{center}
\end{example}

\subsection{Limitations of general-purpose methods for TSLS inference}
\label{sec:iv_general_methods}

In Section~\ref{sec:efficiency}, we adapt general-purpose methods to the TSLS-IV problem, including the projection method \citep{dufour1997some} and geometry-based critical value adjustments to the minimum-distance test \citep{andrews2016geometric}. We then compare their efficiency with that of our proposals in theory and in the simulations in Section~\ref{sec:simulations}, and conclude that they are either more conservative or computationally infeasible unless the number of instruments is very small. Example~\ref{eg:bb_opt_failure} shows how Berger-Boos critical value adjustments \citep{berger1994p} can involve nonconvex optimization. 

The list of competitors we considered may not be exhaustive. However, our analysis applies to all methods that accommodate weak identification by covering or searching over a nuisance space whose dimension is generally $2k$ according to Remark~\ref{rem:dim_nuisance}. When $k$ is large, covering the nuisance space can be  conservative, while numerically searching over it can be computationally intractable. 

\section{Proposal}
\label{sec:validity}

First, we introduce our setup and the benchmark testing problem. We then characterize a two-step inference framework based on a Bonferroni split, to which our proposals and competitors belong. We then present our proposals and prove their validity. We discuss the novelty and efficiency of each method separately.

\subsection{TSLS score and a quadratic benchmark}
\label{sec:setup}

\paragraph{The population TSLS score.} With the TSLS estimand defined in \eqref{eq:def_tsls_estimand}, we are interested in testing the null $H_0:\beta=\beta_0$ for some $\beta_0\in \mathbb{R}$. Under the relevance condition $\pi_n'\Sigma_Z \pi_n >0$, $\beta$ is identified by the population TSLS score equaling zero as the first-order condition of \eqref{eq:def_tsls_estimand}, i.e., 
\begin{align}
\label{eq:tsls_score}
    \pi_n'\Sigma_Z (\pi_{Y,n}-\pi_n \beta) &= 0.
\end{align}
For $b\in \mathbb{R}$, let 
\begin{align*}
    &\mu_{e,n}(b):= \Sigma_Z^{1/2}\sqrt{n}(\pi_{Y,n}-\pi_n b), \quad \mu_{X,n}:= \Sigma_Z^{1/2}\sqrt{n}\pi_n, \\
    &\mu_n(b):=(\mu_{e,n}(b)', \mu_{X,n}')',\quad H := \frac{1}{2}\begin{pmatrix}
        0_k & I_k\\
        I_k & 0_k\end{pmatrix}, 
\end{align*}
so that, for each sample size $n\in \mathbb{N}$, \eqref{eq:tsls_score} is equivalent to $\mu_n(\beta)'H\mu_n(\beta)=\mu_{e,n}(\beta)'\mu_{X,n}=0$. The null $H_0:\beta=\beta_0$ is then equivalent to 
\begin{align} 
\label{eq:iv_null_quadratic}    H_0:\mu_n(\beta_0)'H\mu_n(\beta_0)=0.
\end{align}
Let the $i$th row of $\mathbf{W}\in \mathbb{R}^{n\times l}$ be $W_i'$ and let $M_W:=I_n-\mathbf{W}(\mathbf{W}'\mathbf{W})^{-1}\mathbf{W}'$. Let $\mathbf{Y}:=M_W\mathcal{Y}$, $\mathbf{X}:=M_W\mathcal{X}$, $\mathbf{Z}:=M_W\mathcal{Z}$ be the sample OLS residuals. We seek a test for \eqref{eq:iv_null_quadratic} built from $r_n(\beta_0)$ where 
\begin{align*}
   r_n(b) := 
    \begin{pmatrix}
            [(\mathbf{Z}'\mathbf{Z})^{+}]^{1/2}\mathbf{Z}'(\mathbf{Y} - \mathbf{X}b)\\
            [(\mathbf{Z}'\mathbf{Z})^{+}]^{1/2}\mathbf{Z}'\mathbf{X}
        \end{pmatrix}, 
\end{align*}
which, under standard, mild conditions listed in Appendix~\ref{app:iv_score_clt}, satisfies 
\begin{align}
\label{eq:clt_full}
&\Sigma_n(b)^{-1/2}(r_n(b) - \mu_n(b)) \to_d \mathcal{N}(0_{2k}, I_{2k}), 
\end{align}
where the estimator $\widehat{\Sigma}_n(b)$ of $\Sigma_n(b)$ is defined in Appendix~\ref{app:iv_Sigma_hat} and satisfies a consistency condition $\lVert \Sigma_n(b)^{-1/2}(\widehat{\Sigma}_n(b)-\Sigma_n(b))\Sigma_n(b)^{-1/2}\rVert_F = o_p(1)$. 

For a fixed null $\beta_0$, we define the following benchmark problem with the noise distribution being exactly known, as opposed to being only asymptotically known as in \eqref{eq:clt_full}. We introduce this benchmark testing problem for three purposes: first, we use this benchmark problem as a device for proving asymptotic validity of the proposed split-sample test when applied to the TSLS problem; second, we study local power under the benchmark with Gaussianity further imposed, before extending these results to asymptotic efficiency in the TSLS problem; third, we show that our proposals are also applicable to other setups that are asymptotically reducible to the quadratic benchmark, e.g., inference on (co)variance components with fixed rank in linear regression models.

\paragraph{The benchmark testing problem.} We observe a $p$-dimensional vector $r$ with an unknown mean $\mu$ and a known noise distribution. We wish to test the quadratic restriction $\mu'H\mu=\theta_0\in \Theta$, where $H$ is a symmetric, known and nonzero $p\times p$ matrix. 
\begin{align}
\label{eq:benchmark}
  &r = \mu + \Sigma^{1/2} W,
  \quad W \sim F,\quad E[W]=0_p,\quad \Var(W)=I_p, \quad \text{known } F \text{ and }\Sigma \succ 0\nonumber\\
  &H_0: f(\mu)=\mu'H\mu=\theta_0, \quad\text{known } H=H'\neq 0_{p\times p} 
\end{align}

When applied to inference on the TSLS estimand $\beta$, $\mu$, $r$ and $W$ are counterparts to $\mu_n(\beta_0)$, $r_n(\beta_0)$ and $\widehat{\Sigma}_n(\beta_0)^{-1/2}(r_n(\beta_0)-\mu_n(\beta_0))$, where we have fixed $\beta_0$ and suppress the dependence of $\mu$ and $\Sigma$ on it. In addition, $p=2k$, $H=H'$, $\theta_0=0$, and $F$ is standard normal. We do not impose Gaussianity yet, as one of our proposals (SS) is valid under non-Gaussian noise as well.  

When $\Sigma_n(\beta_0)\to \Sigma(\beta_0)\succ 0$ and $\mu_n(\beta_0)\to \mu(\beta_0)\in \mathbb{R}^{2k}$ in the TSLS problem, the latter of which corresponds to weak identification under a homogeneous treatment effect, \eqref{eq:benchmark} can be considered as the limiting test problem of \eqref{eq:clt_full}, as $r_n(\beta_0)\overset{d}{\to} \mathcal{N}(\mu(\beta_0),\Sigma(\beta_0))$.\footnote{\citet{andrews2016geometric} study this Gaussian benchmark as their limit problem.} Along a sequence where $\lVert \mu_n(\beta_0)\rVert\to \infty$, \eqref{eq:benchmark} represents a \emph{sequence} of experiments with the approximation in the whitened coordinates of~\eqref{eq:clt_full}. We nevertheless suppress the subscript $n$ in the benchmark, since the validity of our procedures holds \emph{at each $n$}. 

\paragraph{Bias-corrected TSLS score.} Let $\widehat{\theta}:=r'Hr-\text{tr}(\Sigma H)$ be a plug-in estimator of $\theta:=\mu'H\mu$ with correction for the known bias $E[r'Hr]-\theta =\text{tr}(\Sigma H)$. The centered score statistic is then $S(\theta_0):=\lvert \widehat{\theta}-\theta_0\rvert$, where 
\begin{align}
\label{eq:score_stat_decomposition}
    \widehat{\theta}-\theta_0 &= (\theta-\theta_0) + \underbrace{2\mu'H\Sigma^{1/2}W}_{g(\mu,W)} + \underbrace{W'\Sigma^{1/2}H\Sigma^{1/2}W - \text{tr}(\Sigma H)}_{q(W)}.
\end{align}

The null distribution of $S(\theta_0)$ depends on the $p$-dimensional nuisance parameter $\mu$ only through the linear term $g(\mu,W)=O_p(\lVert \Sigma^{1/2}H\mu \rVert)$. The mean-zero, quadratic-in-$W$ term $q(W)=O_p(\lVert \Sigma^{1/2}H\Sigma^{1/2}\rVert_F)$ has a distribution determined by the known objects $F$, $H$ and $\Sigma$. 

\paragraph{Signal strength.} Define 
\begin{align}
    \text{(Weak signal)} \quad &\frac{\lVert \Sigma^{1/2}H\mu\rVert}{\lVert \Sigma^{1/2}H\Sigma^{1/2}\rVert_F} = O(1), \label{eq:weak_signal}\\
    \text{(Strong signal)} \quad &\frac{\lVert \Sigma^{1/2}H\mu\rVert}{\lVert \Sigma^{1/2}H\Sigma^{1/2}\rVert_F} \to \infty.\label{eq:strong_signal}
\end{align}
Under a strong signal, $g(\mu,W)$ dominates $q(W)$. With $W\sim \mathcal{N}(0_p, I_p)$, the Wald test for the benchmark problem in \eqref{eq:benchmark} that rejects $H_0$ if and only if the following test statistic exceeds $\chi_{1,1-\alpha}^2$ is valid in the limit.\footnote{This differs from the Wald test for the TSLS problem \eqref{eq:def_tsls_estimand} due to reparameterization. In fact, it is equal to a centered version of the LM test defined in Appendix~\ref{app:nonrobust_tests} that estimates the variance of the TSLS score at the null value $\beta_0$.}
\begin{align}
\label{eq:def_wald}
    \text{Wald}_\theta(\theta_0) := \frac{\lvert \widehat{\theta}-\theta_0\rvert^2}{4\lVert \Sigma^{1/2}Hr\rVert^2}  =_{H_0} \frac{\lvert g(\mu,W)\rvert^2}{\text{Var}(g(\mu,W))} + o_p(1) \overset{d}{\to} \chi_1^2
\end{align}
In particular, $4\lVert \Sigma^{1/2}Hr\rVert^2/\text{Var}(g(\mu,W))\to_p 1$ under a strong signal. This test is efficient in the sense that
under alternatives satisfying $\frac{\mu'H\mu-\theta_0}{\lVert \Sigma^{1/2}H\mu\rVert}\to \delta\in \mathbb{R}$, the test statistic $\text{Wald}_\theta(\theta_0)$ converges in distribution to $N(\delta/2, 1)^2$ --- the limiting two-sided normal test is uniformly most powerful within the unbiased class.

In the case of TSLS-IV, with the additional restrictions that $\Sigma_{n}(\beta_0)\to \Sigma(\beta_0)\succ 0$ and $\Sigma_{Z,n}\to \Sigma_Z\succ 0$, the signal is weak if and only if $\pi_n, \pi_{Y,n}-\pi_n\beta_0=O(n^{-1/2})$. Furthermore, under a homogeneous treatment effect, $\pi_{Y,n}-\pi_n\beta_0=\pi_n(\beta-\beta_0)$, so that weak/strong identification is equivalent to a weak/strong signal as long as the distance from the alternative $\lvert\beta-\beta_0\rvert$ is fixed. 
When the signal is weak, the null distribution of $\text{Wald}_\theta(\theta_0)$ is nonpivotal, as neither the asymptotic normality of $\text{Var}(\widehat{\theta})^{-1/2}(\widehat{\theta}-\theta_0)$ nor the consistency of the plug-in variance estimator $4\lVert \Sigma^{1/2}Hr\rVert^2$ holds in general. Thus, both of our proposals attempt to construct a valid level-$\alpha$ critical value based on the null distribution of the \emph{unstudentized} score statistic $S(\theta_0)$. 
We study $S(\theta_0)$ as its benchmark null distribution permits direct construction of valid critical values.\footnote{We cover LR and LM tests from the Gaussianity of $r\sim \mathcal{N}(\mu,\Sigma)$ in Section~\ref{sec:am16}. We discuss the construction of weak-signal-robust critical values for these test statistics in Appendix~\ref{app:gaussian_bb} and find them computationally intractable under a large $k$. } 

\subsection{Summary of proposals}
\label{sec:proposal_summary}

We propose two tests that are exactly valid for the benchmark problem in \eqref{eq:benchmark} at each $n$. Corollaries~\ref{cor:ss_validity_iv} and~\ref{cor:co_validity_iv} further show that they are asymptotically valid when applied to the TSLS problem, potentially under additional regularity conditions arising from having to estimate the covariance matrix $\Sigma_n(\beta_0)$. 

Our first proposal uses sample splitting (SS) and the second depends on a convex ordering argument (CO) under the additional assumption of Gaussian noise. We propose using SS when $p$ is large and CO when $p$ is small, as heuristic discussions in Section~\ref{sec:efficiency} show that SS can be less conservative and more powerful when $p$ is large, while CO avoids the efficiency loss from splitting the sample. In simulations, both are more powerful than computationally tractable general-purpose methods robust to a weak signal.
Both proposals construct critical values from the null distribution of the score statistic $S(\theta_0)$ using a two-step procedure with a Bonferroni split, which also covers all our competitors. We describe this common framework next.  

\paragraph{Two-step framework.} Choose a test statistic $T(\theta_0)$ that equals $t_0(g(\mu,W_T),W_T)$ almost surely under the null, where $t_0$ is a nonrandom measurable function, $W_T$ is a random vector whose distribution is known given $F$, the noise distribution in $r$, and $g(\mu,W_T)$ is some \emph{nuisance feature} such that $T(\theta_0)$ depends on $\mu$ only through $g(\mu,W_T)$. Choose $\varepsilon_1\in [0,\alpha]$ a priori.\footnote{The rule of thumb in \citet{romano2014practical} is $\varepsilon_1=\alpha/10$. 
We set $\varepsilon_1=\alpha/n^{1/3}$ in our simulations, so that it equals $\alpha/10$ at $n=1000$. We motivate this choice in Remark~\ref{rem:ss_implementation} and Proposition~\ref{prop:ss_wald_equivalence}.}

\begin{itemize}
    \item[] \textbf{Step 1: Calibrate the nuisance.} Using $r$, build a set $\widehat{\mathcal{E}}_{\varepsilon_1}(W_T)$ such that $\Prob(g(\mu,W_T)\in \widehat{\mathcal{E}}_{\varepsilon_1}(W_T))\geq 1-\varepsilon_1$; 
    \item[] \textbf{Step 2: Obtain the critical value via supremization.} Find $c_\alpha\equiv c_\alpha(r;\varepsilon_1, \theta_0)$ so that, for every $\mu$ under $H_0$, the joint probability of $T(\theta_0)$ exceeding $c_\alpha$ and $g(\mu,W_T)\in \widehat{\mathcal{E}}_{\varepsilon_1}(W_T)$ is at most $\alpha-\varepsilon_1$;
    \item[] \textbf{Rejection rule.} Reject $H_0$ if $T(\theta_0)>c_\alpha(r;\varepsilon_1,\theta_0)$. 
\end{itemize}
When the signal is strong \eqref{eq:strong_signal}, an appropriately scaled nuisance feature $g(\mu,W_T)$ is consistently estimable,  e.g., $r_n(b)/\sqrt{n}\overset{p}{\to} (I_2\otimes \Sigma_Z^{1/2})(\pi_Y'-\pi' b, \pi')'$ if $\Sigma_{Z,n}\to \Sigma_Z$ and $\pi_{Y,n},\pi_n$ are fixed at $\pi_{Y},\pi$ in the TSLS-IV problem, so that Step 1 is unnecessary and, under Gaussianity, the Wald test in \eqref{eq:def_wald} using $\chi_{1,1-\alpha}^2$ as its critical value suffices. 

Our TSLS score statistic $T(\theta_0)$ is unstudentized in both of our proposals. Standard Berger-Boos-type approaches, to be defined in Section~\ref{sec:co},  choose $g(\mu)\equiv g(\mu,W_T)$ free of $W_T$, set the critical value $c_\alpha$ at the supremum of the $(1-\alpha+\varepsilon_1)$-quantile of $t_0(\dot{g},W_T)$ over $\widehat{\mathcal{E}}_{\varepsilon_1} \cap \left\{g(\dot{\mu}): f(\dot{\mu})=\theta_0\right\}\ni \dot{g}$, i.e., the set of candidate values of $g(\mu)\equiv  g(\mu,W_T)$ in $\widehat{\mathcal{E}}_{\varepsilon_1}$ consistent with the null, if that set is nonempty, and set $c_\alpha=-\infty$ if 
the intersection is empty.\footnote{This is equivalent to rejecting $H_0$ straight away if the intersection is empty.} Setting $\varepsilon_1=\alpha$, $c_\alpha=-\infty$ if 
$\widehat{\mathcal{E}}_{\varepsilon_1} \cap \left\{g(\dot{\mu}): f(\dot{\mu})=\theta_0\right\}=\emptyset$ and 
$c_\alpha=+\infty$ otherwise with any test statistic $T(\theta_0)$ yields, upon inversion, the projection confidence set 
$\{f(\dot\mu):g(\dot\mu)\in\widehat{\mathcal E}_\alpha\}$. Under Gaussian noise, the approach taken by \citet{andrews2016geometric}, which we define in Section~\ref{sec:am16}, falls under this framework with $\varepsilon_1=0$, $\widehat{\mathcal{E}}_{\varepsilon_1}(W_T)=\mathbb{R}^{\text{dim}(g)}$; the authors found a valid $c_\alpha$ for the minimum distance statistic $T(\theta_0)= MD(\theta_0)$ through a geometry argument. 

\subsection{Sample splitting}
\label{sec:ss}

We introduce the application of the sample-splitting approach to the quadratic benchmark problem in \eqref{eq:benchmark}. The procedure is also generally applicable to a smooth functional $f(\mu)$, an extension we discuss in Remark~\ref{rem:ss_nonquadratic}. 

Assume in addition that the data can be split to yield \emph{independent} fold statistics $r^{(1)}, r^{(2)}$, each satisfying \eqref{eq:benchmark}. The benchmark problem with the split is 
\begin{align}
\label{eq:benchmark_split}
  &r^{(j)} = \mu + \Sigma_j^{1/2} W^{(j)}, \quad W^{(1)}\perp W^{(2)}, \quad j = 1,2\nonumber\\
  &W^{(j)} \sim F_j,\quad \E[W^{(j)}]=0,\quad \Var(W^{(j)})=I_p, \quad \text{known } F_j \text{ and } \Sigma_j\succ 0 \nonumber\\
  &H_0: f(\mu)=\mu'H\mu=\theta_0, \quad\text{known } H=H'\neq 0_{p\times p}. 
\end{align}

\paragraph{TSLS-IV case.} 

Just as \eqref{eq:benchmark} benchmarks the full-sample problem \eqref{eq:clt_full} with asymptotic noise exactly known, \eqref{eq:benchmark_split} benchmarks $r^{\smash{(1)}}_n(\beta_0), r^{\smash{(2)}}_n(\beta_0)$ constructed respectively from two disjoint subsets of the  data $(\mathcal{Y}_i, \mathcal{X}_i, \mathcal{Z}_i, W_i)_{i=1}^n$ as follows: first, split the full sample into two subsets of sizes $n_1, n_2$ with $n_1+n_2=n$, denoted $(\mathcal{Y}^{(j)}_i, \mathcal{X}^{\smash{(j)}}_i, \mathcal{Z}^{\smash{(j)}}_i, W_i^{\smash{(j)}})_{i=1}^{n_j}$ for $j=1,2$. Let the $i$th row of $\mathbf{W}^{(j)}\in \mathbb{R}^{n_j\times l}$ be $W_i^{(j)'}$ and let $M_W^{(j)}:=I_{n_j}-\mathbf{W}^{(j)}(\mathbf{W}^{(j)'}\mathbf{W}^{(j)})^{-1}\mathbf{W}^{(j)'}$. Let $\mathbf{Y}^{(j)}:=M_W^{(j)}\mathcal{Y}^{(j)}$, $\mathbf{X}^{(j)}:=M_W^{(j)}\mathcal{X}^{(j)}$, $\mathbf{Z}^{(j)}:=M_W^{(j)}\mathcal{Z}^{(j)}$ be the sample OLS residuals. Then set 
\begin{align*}
    r_n^{(j)}(b):=\sqrt{\frac{n}{n_j}}\begin{pmatrix}      [(\mathbf{Z}^{(j)'}\mathbf{Z}^{(j)})^+]^{1/2}\mathbf{Z}^{(j)'}(\mathbf{Y}^{(j)}-\mathbf{X}^{(j)}b)\\   [(\mathbf{Z}^{(j)'}\mathbf{Z}^{(j)})^+]^{1/2}\mathbf{Z}^{(j)'}\mathbf{X}^{(j)}
    \end{pmatrix}. 
\end{align*}
Assumption~\ref{assump:clt_split} implies $n_j\to\infty$ and yields the split-sample counterpart to the full-sample CLT \eqref{eq:clt_full}
\begin{align} 
\label{eq:clt_split}
\Sigma_{j,n}(\beta_0)^{-1/2}(r_n^{(j)}(\beta_0) - \mu_n(\beta_0))   
    \to_d \mathcal{N}\left(0_{p}, I_p\right), \quad r_n^{(1)}(\beta_0)\perp r_n^{(2)}(\beta_0), 
\end{align}
with $F_1=F_2=\Phi$ being the standard normal distribution and $\Sigma_{j,n}=\frac{n}{n_j}\Sigma_n(\beta_0)$ in \eqref{eq:benchmark_split}.\footnote{We allow $n_j/n$ to converge to $0$ or $1$, in which case the split benchmark \eqref{eq:benchmark_split} loses its interpretation as the limiting problem even if $\mu_n(\beta_0)\to \mu(\beta_0)$ and $\Sigma_n(\beta_0)\to \Sigma(\beta_0)\succ 0$.}\footnote{Note that the benchmark problem with the split in \eqref{eq:benchmark_split} differs from the finite-$n$ TSLS-IV problem with Gaussian errors based on the definition of $r_n^{(j)}(\beta_0)$, which does not have mean exactly equal to $\mu_n(\beta_0)$ at each $n$.} $\widehat{\Sigma}_{j,n}(\beta_0):= (n/n_j)\widehat{\Sigma}_n(\beta_0)$ satisfies the same estimation consistency condition as $\widehat{\Sigma}_n(\beta_0)$. 

For the test defined below to remain valid when applied to the TSLS problem, the split ratio $(n_1/n, n_2/n)$ needs to be chosen a priori by the user. To discuss the optimal choice for this split, we will make further assumptions on how $r^{(1)}, r^{(2)}$ in the split-sample benchmark \eqref{eq:benchmark_split} relate to $r$ in the full-sample benchmark \eqref{eq:benchmark} and further parameterize the $\Sigma_{j}$'s. These additional restrictions, however, are not necessary for the validity of the test under \eqref{eq:benchmark_split}, so we only impose them afterwards when discussing efficiency. 

We use $r^{\smash{(1)}}$ in Step 1 to construct the calibration set $\widehat{\mathcal{E}}_{\varepsilon_1}(W^{\smash{(2)}})$ for the nuisance feature $g(\mu,W^{\smash{(2)}})$, and $r^{\smash{(2)}}$ to construct the score statistic $S^{\smash{(2)}}(\theta_0):=\lvert r^{(2)'}Hr^{(2)}-\text{tr}(\Sigma_2 H) -\theta_0\rvert$. Accordingly, we refer to $r^{\smash{(1)}}$ as the \emph{feature fold} statistic, and $r^{\smash{(2)}}$ as the \emph{inference fold} statistic. 

We now formally introduce our split-sample test (SS).

\paragraph{Notation.} $M^{1/2}$ is the symmetric positive semidefinite square root of a positive semidefinite matrix $M$; if $M=P\text{diag}(d_l)P'$ with $d_l\geq 0$, then $M^{1/2}:=P\text{diag}(d_l^{1/2})P'$. $Q_{\delta}(X):=\inf\left\{x:\Prob(X\leq x)\geq \delta\right\}$ is the $\delta$-quantile of $X$. Write $\mathcal{Z}_\delta$ for the corresponding standard normal quantile. Similarly, $Q_{\delta}(X\mid Y):=\inf\left\{x:\Prob(X\leq x\mid Y)\geq \delta\right\}$ is the conditional $\delta$-quantile of $X$ given $Y$. 

\paragraph{The split-sample test.} A test $\Phi_{\alpha}^{SS}(\theta_0)$ for $H_0: \mu'H\mu=\theta_0$ in the setup \eqref{eq:benchmark_split}, given that $N_{\mu}(\theta_0):=\left\{\dot{\mu}: \dot{\mu}'H\dot{\mu}=\theta_0\right\}$ is nonempty, proceeds as follows: 
\begin{enumerate}[label=\textup{\arabic*.},leftmargin=2.4em,itemsep=3pt]
\item Choose $\varepsilon_1\in (0,\alpha)$. Also choose any split ratio $n_1/n, n_2/n\in (0,1)$ required for computing $r^{(1)}, r^{(2)}$; 
\item Compute $r^{(1)}$ from the \emph{feature fold} and $r^{(2)}$ from the \emph{inference fold};
\item \emph{Step 1, from the feature fold.} At the realized $r^{(1)}$, for each possible value $w$ of $W^{(2)}$, form a $100(1-\varepsilon_1)\%$ conditional confidence region
$\Efold_{\varepsilon_1}(w)=\left[L_g\left(w\right),U_g\left(w\right)\right]$ for the nuisance feature $g(\mu, w):=2\mu'H\Sigma_2^{1/2}w$ as 
\begin{align}   
       \label{eq:ss_fs_set_bounds} L_g\left(w\right) &= 2r^{(1)\prime}H\Sigma_2^{1/2}w -
        Q_{1-\frac{\varepsilon_1}{2}}\left(2W^{(1)\prime}A_{12}w\right),\nonumber\\
        U_g\left(w\right) &= 2r^{(1)\prime}H\Sigma_2^{1/2}w -
        Q_{\frac{\varepsilon_1}{2}}\left(2W^{(1)\prime}A_{12}w\right)
    \end{align}
    where $A_{12}=\Sigma_1^{1/2}H\Sigma_2^{1/2}$. The quantiles in $L_g\left(w\right), U_g\left(w\right)$ are known from $W^{(1)}\sim F_1$. If the set $\Efold_{0,\varepsilon_1}\left(w\right)\equiv \Efold_{\varepsilon_1}\left(w\right)\cap \left\{g(\dot{\mu}, w): \dot{\mu}'H\dot{\mu} =\theta_0\right\}$ is nonempty, denote its infimum and supremum as  functions of $w$ by $L_{g}^0(w),U_{g}^0(w)$, respectively; 
\item \emph{Step 2, from the inference fold.} 
Compute the critical value $c_\alpha^{SS}\equiv c_\alpha^{SS} (r^{(1)};s_1, \varepsilon_1,\theta_0)$ from the distribution of $W^{(2)}\sim F_2$: 
\begin{align}
\label{eq:def_cval_ss_sym}
    c_\alpha^{SS} (r^{(1)};s_1, \varepsilon_1,\theta_0) &:= Q_{1-(\alpha-\varepsilon_1)}\left(\Delta(W^{(2)})\bigm| r^{(1)}\right),\nonumber\\
    \Delta(w) &:= \begin{cases}
        \max\left\{\lvert L_g^0(w)+ q(w)\rvert, \lvert U_g^0(w)+ q(w)\rvert \right\} &\Efold_{0,\varepsilon_1}\left(w\right)\neq \emptyset,\\
        -\infty &\Efold_{0,\varepsilon_1}\left(w\right)= \emptyset
    \end{cases}
\end{align}
where the remainder is defined by $q(w):=w'A_{2} w-\text{tr}(A_2)$ with $A_2:=\Sigma_2^{1/2}H\Sigma_2^{1/2}$; 
\item From $r^{(2)}$, form the unbiased estimator of $\theta$ 
\begin{equation*}    \widehat{\theta}^{SS}=r^{(2)\prime}Hr^{(2)}-\tr(A_2).
\end{equation*}
Reject $H_0$ if $S^{(2)}(\theta_0)=\lvert\widehat{\theta}^{SS}-\theta_0 \rvert> c_\alpha^{SS}$. 
\end{enumerate}

The following remark contains details on the implementation of the test, so we state it first. Justifications for some of these choices will be further discussed following the formal statement of test validity. 

\begin{remark}[Implementation]
\label{rem:ss_implementation}

We recommend choosing a small first-step level $\varepsilon_1\in (0,\alpha)$ and a small relative size for the \emph{feature fold} $n_1/n\in (0,1)$, especially if the user expects a strong signal (e.g., if they believe the instruments are strong). Our suggestion is motivated by the asymptotic equivalence of the test to the uniformly most powerful test within the unbiased class under certain parameter sequences satisfying the strong signal condition \eqref{eq:strong_signal}, $\varepsilon_1\to 0$ and $s_1\to 0$, when the noises are Gaussian. This result is formalized in  Proposition~\ref{prop:ss_wald_equivalence}. This suggestion is consistent with the standard practice in the literature to use a small $\varepsilon_1$, e.g., $\alpha/10$, as suggested by the rule of thumb in \citet{romano2014practical}.

When $F_1$ is Gaussian, which is the case for TSLS-IV, 
\begin{equation*}
    \Efold_{\varepsilon_1}(w)=[L_g(w), U_g(w)]=\left[2r^{\smash{(1)\prime}}H\Sigma_2^{1/2}w\pm \mathcal{Z}_{1-\frac{\varepsilon_1}{2}}\sqrt{4w^{\prime}A_{12}'A_{12}w}\right]. 
\end{equation*}
For non-Gaussian $F_{1}$, $Q_{\varepsilon_1/2}\left(W^{(1)\prime}A_{12}w\right)$ and $Q_{1-\varepsilon_1/2}\left(W^{(1)\prime}A_{12}w\right)$ can be obtained from CDF inversion. In the TSLS-IV application,  $\left\{g(\dot{\mu}, w): \dot{\mu}'H\dot{\mu} =\theta_0\right\}$ equals $\mathbb{R}$ if $H\Sigma_2^{1/2}w\neq0_p$
and equals $\left\{0\right\}$ otherwise, so that $L^0_g(w)=L_g(w)$ and $U^0_g(w)=U_g(w)$ always. For general values of $H$ and $\theta_0$, closed-form solutions for $L_g^0(w), U_g^0(w)$ are given in Appendix~\ref{app:ss_first_step_set}. 

In the \emph{inference fold} step, we recommend estimating $c_\alpha^{SS}$ by the empirical $(1-\alpha+\varepsilon_1)$-quantile of $\Delta(W_b^{(2)})$ using $B$ i.i.d. draws $W^{(2)}_b\sim F_2$, $b=1,\dotsc, B$ independent of $r^{(1)}$ and $r^{(2)}$. Conditional on $r^{(1)}$, the empirical CDF of $\{\Delta(W_b^{(2)})\}_{b=1}^B$ converges uniformly to the CDF of $\Delta(W^{(2)})$ as $B\to\infty$. As discussed in Remark~\ref{rem:ss}, $c_\alpha$ can also be obtained from an inversion of the law of $\Delta(W^{\smash{(2)}})\mid r^{\smash{(1)}}$, which is known from $F_2$ given the independence of $W^{(2)}$ and $r^{(1)}$; the $W^{(2)}_b$ draws help avoid numerical CDF inversion. 

The procedure is fast and does not involve any numerical optimization. However, different random partitions can give different intervals. This variation can be accounted for by aggregating confidence sets across repeated random splits, as in \citet{chernozhukov2025fisher}.
\end{remark}

The following remark elaborates on the construction of the critical value in \eqref{eq:def_cval_ss_sym}. 

\begin{remark}[Construction of the critical value and outline of the proof]
\label{rem:ss_cval}
\label{rem:ss_pf_strategy}

In \eqref{eq:def_cval_ss_sym}, the expression for $\Delta(w)$ is the closed form for 
\begin{align*}
    \sup\nolimits_{\dot{g}(w)\in \widehat{\mathcal{E}}_{0,\varepsilon_1}(w)} \lvert 
    \dot{g}(w)+q(w)
    \rvert, 
\end{align*}
with $\sup \emptyset=-\infty$. 
The test statistic of our choice $S^{(2)}(\theta_0)$ under the null equals $t_0(g(\mu,W^{(2)}),W^{(2)})=\lvert 
    g(\mu, W^{(2)})+q(W^{(2)})
    \rvert $ by the decomposition in \eqref{eq:score_stat_decomposition}. This construction ensures that, at any $\mu$ where the null $\mu'H\mu=\theta_0$ holds, the joint probability of rejection $S^{(2)}(\theta_0)>c_\alpha$ and first-step coverage $g(\mu,W^{(2)})\in\widehat{\mathcal{E}}_{0,\varepsilon_1}(W^{(2)})$ is at most $\alpha-\varepsilon_1$. The standard Bonferroni argument then proves test validity. On the other hand, $\Efold_{0,\varepsilon_1}\left(W^{(2)}\right)= \emptyset$ implies $g(\mu,W^{(2)})\not\in \widehat{\mathcal{E}}_{\varepsilon_1}(W^{(2)})$, in which case any definition of $\Delta(W^{(2)})$ keeps the test valid. 
\end{remark}

The following remark outlines the distinct features of our approach, as well as the motivations for adopting them.

\begin{remark}[The scalar random nuisance feature $g(\mu,W_T)$]
\label{rem:ss_nuisance_feature}
    The nuisance feature $g$ in our proposal depends on the noise in the score statistic, which equals the noise in the \emph{inference fold} $W_T=W^{(2)}$; it is a scalar linear transformation of $\mu$ given the decomposition of the score statistic in \eqref{eq:score_stat_decomposition}. As mentioned, this is a departure from the standard Berger-Boos (BB) approach, which chooses $g$ as a function of $\mu$ alone. 

    Choosing this particular \emph{random} feature allows us to construct a valid critical value $c_\alpha$ without any numerical optimization over the first-step set $\widehat{\mathcal{E}}_{\varepsilon_1}(W^{(2)})$, as Remark~\ref{rem:ss_implementation} shows. In contrast, as Remark \ref{rem:bb} in Section~\ref{sec:co} will show, the nuisance feature $g$ chosen by BB is generally a vector, and the $c_\alpha$ implied generally needs to be solved from a nonconvex numerical optimization over a multidimensional set. Section~\ref{sec:efficiency} will further discuss how the choice of $g$ in SS could lead to efficiency gains that can offset the efficiency loss due to sample splitting.

    The (quasi)-CLR test \citep{moreira2003conditional,kleibergen2005testing} and the CLC test \citep{andrews2016conditional}, which are valid for IV inference under homogeneous treatment effects, also use a random nuisance feature  $g(\mu,W_T)$ that measures identification strength.\footnote{The first-step set is then just the singleton set containing $g$, i.e.,  $\widehat{\mathcal{E}}_{\varepsilon_1}(W_T)=\left\{g(\mu,W_T)\right\}$ with $\varepsilon_1=0$. The critical value is $c_\alpha = Q_{1-\alpha}\left(T(\theta_0)\mid g(\mu,W_T), H_0\right)$, which is known from $\pi_{Y,n}=\pi_n\beta_0$ under the null. The expression for $g(\mu,W_T)$ in the quasi-CLR test is in Appendix~\ref{app:qclr}.} The construction of their critical values does not require sample-splitting, but depends crucially on the proportionality restriction $\pi_{Y}=\pi\beta$, which we do not impose.
\end{remark}

Next, we present formal statements on the validity of the procedure when applied to the benchmark problem and its asymptotic validity when applied to inference on the TSLS estimand. 

\paragraph{Validity of the SS test.} The split-sample test $\Phi_\alpha^{SS}(\theta_0)$ above is valid for the split benchmark problem \eqref{eq:benchmark_split} by Theorem~\ref{thm:ss_validity}. Corollary~\ref{cor:ss_validity_iv} proves asymptotic validity of the method when applied to inference on the TSLS estimand $\beta$ in \eqref{eq:def_tsls_estimand}. 

\begin{theorem}[Validity of the split-sample test]
\label{thm:ss_validity}
Consider the model in \eqref{eq:benchmark_split}. For any $\alpha \in (0,1)$, $\varepsilon_1\in (0,\alpha)$ and $\mu, \theta_0$ such that $\mu\in N_\mu(\theta_0)=\left\{\dot{\mu}: \dot{\mu}'H\dot{\mu}=\theta_0\right\}$, $\E_\mu[\Phi_{\alpha}^{SS}(\varepsilon_1, \theta_0)]\leq \alpha$. 
\end{theorem}

\begin{corollary}[Asymptotic validity of the split-sample test applied to TSLS-IV]
\label{cor:ss_validity_iv}
    Suppose a sequence of IV models in \eqref{eq:iv_model} with reduced form \eqref{eq:iv_reduced_form} satisfies 
    $\beta_n=\beta_0$ for some fixed $\beta_0\in \mathbb{R}$ and Assumption~\ref{assump:clt_split}. Fix $\alpha\in(0,1)$ and take $0<\varepsilon_{1n}<\alpha$ with
$\varepsilon_{1n}\to\varepsilon_1\in[0,\alpha]$. Define $\Phi_{\alpha,n}^{SS}(\varepsilon_{1n}, \beta_0)$ by replacing $r^{(j)}, \Sigma_j$ in $\Phi_{\alpha}^{SS}(\varepsilon_{1n}, 0)$ with $r_n^{(j)}(\beta_0),\frac{n}{n_j}\widehat{\Sigma}_n(\beta_0)$, with  $\widehat{\Sigma}_n(\beta_0)$ defined in Appendix~\ref{app:iv_Sigma_hat}. Then $\limsup\nolimits_{n\to\infty}E_{n}[\Phi_{\alpha,n}^{SS}(\varepsilon_{1n}, \beta_0)]\leq \alpha$. 
\end{corollary}

The following remarks discuss how the important features of our split-sample method are employed in the validity proofs. 

\begin{remark}[The role of quadraticity of the null]
\label{rem:ss_quadratic}
    Quadraticity of $\theta=f(\mu)=\mu'H\mu$ implies that the nuisance feature $g(\mu,W^{(2)})$ is linear in $\mu$. Hence, the half-width of the first-step calibration set $\Efold_{\varepsilon_1}(w)$ for each value $w$ of $W^{(2)}$, the center of which depends on $\mu$ only through $r^{(1)}$, is pivotal in $\mu$. 
    This allows $\Efold_{\varepsilon_1}(w)$ to be constructed easily from its closed form and can also improve efficiency, as Section~\ref{sec:efficiency} will discuss. 
\end{remark}

\begin{remark}[The role of sample-splitting]
\label{rem:ss}
    Sample splitting implies the independence of $r^{(1)}$ and $W^{(2)}$, used twice in the proof of validity: first, it ensures that 
    $\Prob_{\mu}(g(\mu,w)\in \Efold_{\varepsilon_1}(w))\geq 1-\varepsilon_1$ for each $w$ 
    is sufficient for $\Prob_{\mu}(g(\mu,W^{(2)})\in \Efold_{\varepsilon_1}(W^{(2)}))\geq 1-\varepsilon_1$ unconditionally; second, it ensures that the law of $\Delta(W^{(2)})\mid r^{(1)}$ is known given $F_{2}$, so that the quantile that defines $c_\alpha^{SS}$ can be computed. 
\end{remark}

\paragraph{Extensions.} The following remarks suggest potential extensions to the method as well as its scope of application. 

\begin{remark}[Symmetric versus asymmetric critical values]
\label{rem:ss_asymm_critval}
        The proposed procedure above uses a symmetric critical value $c_\alpha^{SS}$ computed from the quantile of an envelope for $S^{(2)}(\theta_0)$, $\Delta(W^{(2)})$,  conditional on $r^{(1)}$. Alternatively, one may use a pair of asymmetric critical values 
        \begin{align}
\label{eq:def_cvals_ss_asym}
    \begin{pmatrix}
        c_\alpha^{SS,-}\\
        c_\alpha^{SS,+}
    \end{pmatrix} &:= \begin{pmatrix}
     Q_{\varepsilon_{2,1}}\left(\Delta^-(W^{(2)})\bigm| r^{(1)}\right)\\
      Q_{1-\varepsilon_{2,2}}\left(\Delta^+(W^{(2)})\bigm| r^{(1)}\right)
    \end{pmatrix},
\end{align}
where 
\begin{align*}
     (\Delta^-(w), \Delta^+(w)) &:= \begin{cases}
        (L_g^0(w)+q(w), U_g^0(w)+q(w))&\Efold_{0,\varepsilon_1}\left(w\right)\neq \emptyset,\\
        (+\infty,-\infty) &\Efold_{0,\varepsilon_1}\left(w\right)= \emptyset
    \end{cases},\nonumber\\
    (\varepsilon_{2,1}, \varepsilon_{2,2}) &:= \argmin_{\substack{e_1,e_2\in [0,\alpha-\varepsilon_1]\\ e_1+e_2=\alpha-\varepsilon_1}} Q_{1-e_2}\left(\Delta^+(W^{(2)})\bigm| r^{(1)}\right) -  Q_{e_1}\left(\Delta^-(W^{(2)})\bigm| r^{(1)}\right)
\end{align*}
and reject $H_0$ if $\widehat{\theta}^{SS}-\theta_0 \not\in [c_\alpha^{SS,-}, c_\alpha^{SS,+}]$. In particular, $\varepsilon_{2,1}, \varepsilon_{2,2}$ can be chosen as a function of $r^{(1)}$ due to the independence of $r^{(1)}$ and $W^{(2)}$. Alternatively, to prioritize simplicity, one may use the equal-tailed convention $\varepsilon_{2,1}=\varepsilon_{2,2}=(\alpha-\varepsilon_1)/2$. A proof of the validity of this asymmetric test is given in Appendix~\ref{app:ss_proofs}. 

The procedure using $(c_\alpha^{SS,-}, c_\alpha^{SS,+})$ should approach the Wald test under Gaussianity and conditions similar to  \eqref{eq:cond_ss_wald_equivalence}, but generally differs from the procedure using $c_\alpha^{SS}$. 
Neither construction generally dominates the other in power or in the length of the inverted confidence set. When the null distribution of the score is skewed, the symmetric construction generally allocates unequal rejection probabilities to the two tails, whereas the asymmetric construction allows unequal cutoffs. However, the asymmetric construction may incur additional conservatism from optimizing the lower and upper critical values separately. 
\end{remark}

\begin{remark}[Extensions to non-quadratic functionals $f(\mu)$ and other test statistics $T(\theta_0)$]
\label{rem:ss_nonquadratic}
So far, the split-sample procedure has been applied to inference on quadratic functionals only, but it also applies to
the general setup in~\eqref{eq:benchmark} with a nonquadratic null $f(\mu)$ and a test statistic $T(\theta_0)$ based on the inference fold. The decomposition of $T(\theta_0)$ into $t_0(g(\mu,W_T),W_T)$ is always possible: without a better choice, one can always set $g(\mu,W_T)=\mu$ and $W_T=W^{(2)}$.  Projection is one generally available way to construct a set $\Efold_{\varepsilon_1}(w)$ for some nuisance feature $g(\mu, w)$ satisfying $\Prob_\mu(g(\mu, W^{(2)})\in \Efold_{\varepsilon_1}(W^{(2)}))\geq 1-\varepsilon_1$. The pivotality of the quantiles in constructing $\Efold_{\varepsilon_1}$ in \eqref{eq:ss_fs_set_bounds} is not generally preserved, unless $\mu$ still enters $T(\theta_0)$ through a monotonic transformation of a linear combination that is deterministic given the inference fold. For example, if $g(\mu, w)=\mu'v(w)$, then we can set $\Efold_{\varepsilon_1}(w)=[L_g(w), U_g(w)]$ where 
\begin{align*}
    L_g(w) &= v(w)'r^{(1)} -
        Q_{1-\varepsilon_{1,1}}(v(w)'\Sigma_1^{1/2}W^{(1)}), \quad 
    U_g(w) = v(w)'r^{(1)} -
        Q_{\varepsilon_{1,2}}(v(w)'\Sigma_1^{1/2}W^{(1)})
\end{align*}
with $\varepsilon_{1,1}+\varepsilon_{1,2}=\varepsilon_1$. 

\end{remark}

\subsection{Convex ordering}
\label{sec:co}

We now introduce our second proposal, applicable to the full-sample Gaussian counterpart to \eqref{eq:benchmark_gaussian_split}\footnote{\eqref{eq:benchmark_gaussian_full} is implied by \eqref{eq:benchmark_gaussian_split}, but we impose it separately for this section given that the split and coupling are not needed by the results in this section. We impose \eqref{eq:benchmark_gaussian_full} through \eqref{eq:benchmark_gaussian_split} when comparing the efficiency of the tests in the TSLS setup in Section~\ref{sec:efficiency}.}
\begin{align}    
\label{eq:benchmark_gaussian_full}
  &r \sim \mathcal{N}\left(\mu, \Sigma\right), \quad \text{ known }\Sigma\succ 0  \nonumber\\
  &H_0: f(\mu)=\mu'H\mu=\theta_0, \quad\text{known } H=H'\neq 0_{p\times p}.
\end{align}
We write the reparameterized problem as 
\begin{align}
\label{eq:benchmark_gaussian_reparam}
  &\widehat{\eta}_j+m_j\sim \chi_{m_j}^2(\eta_j) \text{ independently for } j= 1,\dotsc, m, \quad 
  \text{unknown }
  \eta_j\geq 0, \quad 
  \text{known } m_j\in \mathbb{N}\nonumber\\
  &H_0: \tilde{f}(\eta) = \lambda'\eta = \theta_0 ,\quad \text{known } \lambda_j \in \mathbb{R}
\end{align}
where $m\leq p$ is the number of distinct nonzero eigenvalues of $\Sigma^{1/2}H\Sigma^{1/2}$.  

\paragraph{Reparameterization of the quadratic, Gaussian problem.} Let $Q\Lambda Q'$ be the eigendecomposition of $\Sigma^{1/2}H\Sigma^{1/2}$, where $\Lambda$ is diagonal with the $q\leq p$ nonzero eigenvalues of $\Sigma^{1/2}H\Sigma^{1/2}$ and $Q$ is a $p\times q$ matrix containing the eigenvectors. Denote the distinct nonzero eigenvalues by $\lambda_1\geq \dotsc \geq \lambda_m$, so that $m\leq q$. Each $\lambda_j$ has multiplicity $m_j$, so that $\sum_j m_j=q$. Denote the indices of the columns of $Q$ corresponding to $\lambda_j$ by $I_j$, so that $|I_j|=m_j$. Let $\eta_j:= \widetilde{\mu}_{I_j}'\widetilde{\mu}_{I_j}$ where $\widetilde{\mu}:= Q'\Sigma^{-1/2}\mu$ and $\eta:= (\eta_1, \dotsc, \eta_m)'$,  $\lambda:= (\lambda_1, \dotsc, \lambda_m)'$, so that $\theta = \widetilde{\mu}'\Lambda \widetilde{\mu}=\lambda' \eta$. Correspondingly, let $\widehat{\eta}_j := \widetilde{r}_{I_j}'\widetilde{r}_{I_j}-m_j$ where $\widetilde{r}:= Q'\Sigma^{-1/2}r$ and $\widehat{\eta}:= (\widehat{\eta}_1, \dotsc, \widehat{\eta}_m)'$, so that $\widetilde{r}_{I_j}'\widetilde{r}_{I_j}\sim \chi_{m_j}^2(\eta_j)$ and $\widehat{\theta}:= r'Hr-\text{tr}(\Sigma H)=\widetilde{r}'\Lambda \widetilde{r}-\text{tr}(\Lambda)=\lambda'\widehat{\eta}$. For $a \in (0,1)$ and $a_m := 1-(1-a)^{1/m}$, 
\begin{align}
    \widehat{\mathcal{E}}_{a}^{B}
    := &\left\{\dot{\eta}\in \mathbb{R}_+^m: \chi_{m_j, a_m/2}^2(\dot{\eta}_j)\leq \widehat{\eta}_j+m_j\leq \chi_{m_j, 1-a_m/2}^2(\dot{\eta}_j)  \text{ for all } 1\leq j\leq m\right\}\label{eq:cs_eta_box}\\    \widehat{\mathcal{E}}_{a}^{E} := &\left\{\dot{\eta}\in \mathbb{R}_+^m: \lvert \sqrt{\dot{\eta}_j}-\sqrt{\widehat{\eta}_{j}+m_j}\rvert\leq \sqrt{\chi_{p,1-a}^2} \text{ for all } 1\leq j\leq m\right\}\nonumber\\
    = &\prod_{j=1}^{m}\left[\max\left\{\lVert \widetilde{r}_{I_j}\rVert -\sqrt{\chi_{p,1-a}^2}, 0\right\}^2, \left(\lVert \widetilde{r}_{I_j}\rVert+\sqrt{\chi_{p,1-a}^2}\right)^2\right]
    \label{eq:cs_eta_ellipsoid}
\end{align}
are sets constructed from $\widehat{\eta}$ that contain $\eta$ with probability at least $100(1-a)\%$. Specifically, $\widehat{\mathcal{E}}_{a}^{B}$ has coverage $1-a$ by independence of the blocks, and $\widehat{\mathcal{E}}_{a}^{E}$ contains the image of the $100(1-a)\%$ Gaussian ellipsoid $\left\{\dot{\mu}\in \mathbb{R}^p:\lVert \Sigma^{-1/2}(r-\dot{\mu})\rVert^2\leq \chi_{p,1-a}^2\right\}$ taken under $\dot{\mu}\mapsto\eta(\dot{\mu})$
by the reverse triangle inequality.\footnote{
$\widehat{\mathcal{E}}_a^B$ equals the empty set $\emptyset$ if $\widehat{\eta}_j+m_j< \chi_{m_j, a_m/2}^2(0)$ for any $j$, and equals $\prod_{j=1}^{m}\left[\left(\chi_{m_j,1-a_m/2}^2\right)^{-1}(\max\{\widehat{\eta}_j+m_j, \chi_{m_j,1-a_m/2}^2(0)\}),    \left(\chi_{m_j,a_m/2}^2\right)^{-1}(\widehat{\eta}_j+m_j)\right]$ otherwise.}

With the distinct nonzero eigenvalues of $\Sigma^{1/2}H\Sigma^{1/2}$, $\{\lambda_j\}_{j=1}^m$, and their multiplicities $\{m_j\}_{j=1}^m$ known, we want to test for $H_0:\lambda'\eta=\theta_0$ from the $\widehat{\eta}_j$'s. 

The distribution of $\widehat{\theta}-\theta_0$ can be decomposed into 
\begin{align}
\label{eq:score_stat_decomposition_co}
    \widehat{\theta}-\theta_0 &= (\theta-\theta_0) + \sum\nolimits_{j=1}^m \lambda_j (\widehat{\eta}_j-\eta_j) \text{ where } \widehat{\eta}_j\sim \chi_{m_j}^2(\eta_j)-m_j \text{ independently over } j,
\end{align}
so that the distribution of the noise $W_T$ in the full-sample score statistic $T(\theta_0)\equiv S(\theta_0)=\lvert\widehat{\theta}-\theta_0\rvert$ given $\eta$ is known. That is, there exists a nonrandom measurable function $t_0$ such that $S(\theta_0)=t_0(\eta,W_T)$. We therefore use $\eta=g(\mu)\equiv g(\mu,W_T)$ as a nuisance feature. 

Below are the steps for our second proposal, denoted CO due to its use of a convex ordering argument when deriving a valid critical value. 

\paragraph{The convex-ordering test.} A test $\Phi_{\alpha}^{CO}(\theta_0)$ for $H_0: \lambda'\eta=\theta_0$ in the setup \eqref{eq:benchmark_gaussian_reparam}, given that $N_{\eta}(\theta_0):=\left\{\dot{\eta}\in \mathbb{R}_+^m: \lambda'\dot{\eta}=\theta_0\right\}$ is nonempty, proceeds as follows: 
\begin{enumerate}[label=\textup{\arabic*.},leftmargin=2.4em,itemsep=3pt]
\item Choose $\varepsilon_1\in (0,\alpha)$; 
\item Compute $\widehat{\eta}$;
\item \emph{First-step calibration set.} Form a $100(1-\varepsilon_1)\%$ confidence set
$\Efold_{\varepsilon_1} \in \{\widehat{\mathcal{E}}_{\varepsilon_1}^B, \widehat{\mathcal{E}}_{\varepsilon_1}^E\}$ for the nuisance feature $g(\mu)=\eta$. Reject $H_0$ if $\widehat{\mathcal{E}}_{\varepsilon_1}\cap N_\eta(\theta_0)=\emptyset$, where $N_\eta(\theta_0)=\{\dot{\eta}\in \mathbb{R}_+^m:\lambda'\dot{\eta}=\theta_0\}$; otherwise, continue with the following steps;
\item \emph{Critical value.} 
Compute the critical value $c_\alpha^{CO}\equiv c_\alpha^{CO}(\widehat{\eta}; \varepsilon_1,\theta_0)$ as 
\begin{align}
\label{eq:def_cval_co}
     c_\alpha^{CO}(\widehat{\eta}; \varepsilon_1,\theta_0) &= E_{\eta^*}\left[S^*_0(\eta^*)\mid S_0^*(\eta^*)>Q_{1-(\alpha-\varepsilon_1)}\left(S_0^*(\eta^*)\right)\right] 
\end{align}
where 
\begin{align}
\label{eq:score_null_full}
S_0^*(\dot{\eta})=t_0(\dot{\eta},W_T) = \left\lvert \sum_{j=1}^m \lambda_j \left(Y^*_j(\dot{\eta}_j)-m_j-\dot{\eta}_j\right)\right\rvert, 
\end{align}
with the draws $Y^*_j(\dot{\eta}_j)\sim \chi_{m_j}^2(\dot{\eta}_j)$ independent over $j$, so that $S_0^*(\dot{\eta})$ has the same distribution as the test statistic $S(\theta_0)$ at a candidate nuisance feature value $\dot{\eta}$ satisfying the null $\lambda'\dot{\eta}=\theta_0$. $\eta^*$ is constructed as follows: denote $\widehat{\mathcal{E}}_{\varepsilon_1}$ by $\prod_{j=1}^m [L_j,U_j]$. Let $(\widetilde{L}_j,\widetilde{U}_j)$ be $(L_j,U_j)$ if $\lambda_j>0$ and $(U_j,L_j)$ if $\lambda_j<0$. Let $\theta_{\min}=\sum_j \lambda_j \widetilde{L}_j$ and $\theta_{\max}=\sum_j \lambda_j \widetilde{U}_j$.
Since $\theta_0\in [\theta_{\min}, \theta_{\max}]$ whenever $H_0$ is not rejected in the last step, there exists some $1\leq c\leq m$ such that 
$\sum_{j< c} \lambda_j (\widetilde{U}_j-\widetilde{L}_j)\leq \theta_0-\theta_{\min} \leq \sum_{j\leq c} \lambda_j (\widetilde{U}_j-\widetilde{L}_j)$. Let $\eta_j^*=\widetilde{U}_j$ for $j< c$, $\eta_c^*=\widetilde{L}_c+\frac{(\theta_0-\theta_{\min})-\sum_{j<c} \lambda_j(\widetilde{U}_j-\widetilde{L}_j)}{\lambda_c}$, and 
$\eta_j^*=\widetilde{L}_j$ for $j>c$; 
\item From $\widehat{\eta}$, form the unbiased estimator for $\theta$, $\widehat{\theta}=\lambda'\widehat{\eta}$.
Reject $H_0$ if $\lvert\widehat{\theta}-\theta_0 \rvert> c_\alpha^{CO}$. 
\end{enumerate}

The following remarks describe the implementation and its relation to the standard Berger-Boos procedure. 

\begin{remark}[Implementation]
\label{rem:co_implementation}
    Consistent with standard practice, we recommend choosing a small first-step level $\varepsilon_1\in (0,\alpha)$, e.g., $\varepsilon_1=\alpha/10$, especially if the user expects a strong signal. Under $\varepsilon_1\to 0$ and a strong signal \eqref{eq:strong_signal}, we quantify the efficiency loss of the CO test relative to the efficient Wald test \eqref{eq:def_wald} in Proposition~\ref{prop:co_power_strong_signal}. 

    The critical value $c_\alpha^{CO}$ can be computed via numerical integration or Monte Carlo simulation. When taking the latter approach, in each replication $b=1,\dotsc, B$, draw independent $Y_{j,b}^*\sim \chi_{m_j}^2(\eta_j^*)$ for $1\leq j\leq m$, compute $S_{0,b}^*(\eta^*) = \lvert\sum_j \lambda_j(Y^*_{j,b}-\eta_j^*-m_j)\rvert$ and estimate $c_\alpha^{CO}$ by the sample mean of the upper tail of mass $(\alpha-\varepsilon_1)$ of $\{S_{0,b}^*(\eta^*)\}_{b=1}^B$. 
\end{remark}

\begin{remark}[Construction of the critical value and innovation relative to the standard Berger-Boos procedure]
\label{rem:co_cval}
\label{rem:bb}
The proof of Theorem~\ref{thm:co_validity} shows that $\eta^*$ is the closed-form solution to the following supremization problem
\begin{align}
\label{eq:def_cval_co_opt}
    \sup\nolimits_{\dot{\eta}\in \widehat{\mathcal{E}}_{0,\varepsilon_1}} \text{CVaR}_{1-(\alpha-\varepsilon_1)}(S_0^*(\dot{\eta})), 
\end{align}
where $\widehat{\mathcal{E}}_{0,\varepsilon_1}=N_{\eta}(\theta_0)\cap\widehat{\mathcal{E}}_{\varepsilon_1}$ contains the set of null-consistent candidate feature values $\dot{\eta}$ in the $100(1-\varepsilon_1)\%$ first-step set $\widehat{\mathcal{E}}_{\varepsilon_1}$, nonempty given that the test does not reject in the \emph{calibration} step, and $\text{CVaR}_{1-(\alpha-\varepsilon_1)}(S_0^*(\dot{\eta}))$, the conditional value-at-risk of $S_0^*(\dot{\eta})$ at level $\alpha-\varepsilon_1$, is 
\begin{align}
\label{eq:def_cvar}
\text{CVaR}_{1-(\alpha-\varepsilon_1)}(S_0^*(\dot{\eta})) &:=\inf_{a\in \mathbb{R}} \left(a+\frac{1}{\alpha-\varepsilon_1}E_{\dot{\eta}}[(S_0^*(\dot{\eta})-a)_+]\right)\nonumber\\
    &= E_{\dot{\eta}}\left[S_0^*(\dot{\eta})\mid S_0^*(\dot{\eta})>Q_{1-(\alpha-\varepsilon_1)}\left(S_0^*(\dot{\eta})\right)\right],
\end{align}
where the second equality follows from the absence of atoms in the distribution of $S_0^*(\dot{\eta})$. The critical value $c_\alpha^{CO}$ then equals the maximized objective in \eqref{eq:def_cval_co_opt}. 

The standard Berger-Boos strategy, applied to the same test statistic $S(\theta_0)$, nuisance feature $\eta$ and first-step set $\widehat{\mathcal{E}}_{\varepsilon_1}$, instead constructs the critical value in the second step as 
\begin{align}
\label{eq:def_cval_bb}
    c_{\alpha}^{BB}(\widehat{\eta};\varepsilon_1,\theta_0) := \sup\nolimits_{\dot{\eta}\in \widehat{\mathcal{E}}_{0,\varepsilon_1}} Q_{1-(\alpha-\varepsilon_1)}\left(S_0^*(\dot{\eta})\right).
\end{align}
The validity of the test that rejects $H_0$ if and only if $S(\theta_0)>c_\alpha^{BB}$ follows from $\Prob_\eta(S(\theta_0)>c_{\alpha}^{BB}, \eta\in \widehat{\mathcal{E}}_{0,\varepsilon_1})\leq \alpha-\varepsilon_1$. It then follows that the proposed CO test is also valid, albeit more conservative, as the objective in \eqref{eq:def_cval_co_opt}, i.e., $\text{CVaR}_{1-(\alpha-\varepsilon_1)}(S_0^*(\dot{\eta}))$, is by definition larger than $Q_{1-(\alpha-\varepsilon_1)}\left(S_0^*(\dot{\eta})\right)$ at each $\dot{\eta}$. 

Unlike the case for the CO test, however, $c_\alpha^{BB}$ is not available in closed form; as the optimization problem in \eqref{eq:def_cval_bb} is nonconvex, numerically solving for it is imprecise and impractical, especially when the dimension of the nuisance feature $m$ is large --- as Remark~\ref{rem:dim_nuisance} reveals, this is generally the case for TSLS-IV under heterogeneous treatment effects, where $m=p=2k$. Example~\ref{eg:bb_opt_failure} in Appendix~\ref{app:co} presents one case where a numerical optimization algorithm converges to the wrong local optimizer when solving for \eqref{eq:def_cval_bb}, resulting in rejection of the null when the standard Berger-Boos test should not have rejected the null. 
\end{remark}

\begin{remark}[Dimension of the nuisance space in the TSLS problem]
\label{rem:dim_nuisance}
    In the TSLS problem, reduced-form error heteroskedasticity implies that the part of the  asymptotic variance of $r_n(\beta_0)$ in \eqref{eq:clt_full} that arises from the estimated coefficients $\widehat{\pi}_n$ and $\widehat{\pi}_{Y,n}$ does not generally have the Kronecker structure under homoskedasticity, i.e., $E[(\zeta_i-\beta_0\eta_i, \eta_i)'(\zeta_i-\beta_0\eta_i, \eta_i)]\otimes I_k$. Consequently, the number of distinct nonzero eigenvalues of $\Sigma_n(\beta_0)^{1/2}H\Sigma_n(\beta_0)^{1/2}$, which is the dimension of the nuisance feature $\eta$ in the reparameterized benchmark problem \eqref{eq:benchmark_gaussian_reparam}, equals $m=p=2k$ in general.\footnote{In Example~\ref{eg:nonrobust} with $k=2$ instruments, the $2k$ distinct eigenvalues of $\Sigma(\beta_0)^{1/2}H\Sigma(\beta_0)^{1/2}$ are $\lambda=(0.092, 0.0117,  -0.004,-0.034)'$.} 
    
    Furthermore, our assumption of random instruments contributes an additional component to $\Sigma_n(\beta_0)$ that generally lacks a Kronecker structure and does not vanish asymptotically when the signal is sufficiently strong, e.g., in the classic setup where $\pi_n,\pi_{Y,n}$ are fixed vectors. This can be seen from the expression for $\Sigma_n(\beta_0)$ in Proposition~\ref{prop:clt_full}.
\end{remark}

\paragraph{Validity of the CO test.} We now formally state the validity of the CO test. 

\begin{theorem}[Validity of the convex-ordering test]
\label{thm:co_validity}
Consider the reparameterization \eqref{eq:benchmark_gaussian_reparam} of the model in \eqref{eq:benchmark_gaussian_full}. For any $\alpha \in (0,1)$, $\varepsilon_1\in (0,\alpha)$ and $\mu, \theta_0$ such that $\eta\in N_\eta(\theta_0)=\left\{\dot{\eta}: \lambda'\dot{\eta}=\theta_0\right\}$, $\E_{\eta}[\Phi_{\alpha}^{CO}(\varepsilon_1,\theta_0)]\leq \alpha$. 
\end{theorem}

\begin{corollary}[Asymptotic validity of the convex-ordering test applied to TSLS-IV]
\label{cor:co_validity_iv}
    Suppose a sequence of IV models in \eqref{eq:iv_model} with reduced form \eqref{eq:iv_reduced_form} satisfies 
    $\beta_n=\beta_0$ for some fixed $\beta_0\in \mathbb{R}$ and the premise of Proposition~\ref{prop:clt_full}. Fix $\alpha\in(0,1)$ and take $0<\varepsilon_{1n}<\alpha$ with
$\varepsilon_{1n}\to\varepsilon_1\in[0,\alpha]$. Define $\Phi_{\alpha,n}^{CO}(\varepsilon_{1n},\beta_0)$ by computing $\lambda, \widehat{\eta}, m_1, \dotsc, m_m$ in $\Phi_{\alpha}^{CO}(\varepsilon_{1n},0)$ from $r_n(\beta_0)$ and $\widehat{\Sigma}_n(\beta_0)$ defined in Appendix~\ref{app:iv_Sigma_hat} instead of    
    $r, \Sigma$, and use  the ellipsoid-based first-step set $\widehat{\mathcal{E}}_{\varepsilon_{1n}}=\widehat{\mathcal{E}}_{\varepsilon_{1n }}^{E}$. Then $\limsup\nolimits_{n\to\infty}E_{n}[\Phi_{\alpha,n}^{CO}(\varepsilon_{1n}, \beta_0)]\leq \alpha$.
\end{corollary}

The next remark outlines the proof strategy, pinpointing where the quadraticity of the null and the Gaussianity of the noise are used. 

\begin{remark}[The roles of Gaussianity and quadraticity of the null]
\label{rem:co_pf_strategy}
    The validity of the CO test follows directly from the standard Berger-Boos argument, once $\eta^*$ is proven to be the solution to the supremization problem in \eqref{eq:def_cval_co_opt}. To show this, for each $a\in \mathbb{R}$, we let $\psi(x):=\max\{\lvert x\rvert -a,0\}$ be the function that maps the null distribution of the signed score statistic $S_{s}^*(\dot{\eta}):=\sum_{j=1}^m \lambda_j(Y^*_j(\dot{\eta}_j)-\dot{\eta}_j-m_j)$, where $Y^*_j(\dot{\eta}_j)\sim \chi_{m_j}^2(\dot{\eta}_j)$ are independent, to each $(a+\frac{1}{\alpha-\varepsilon_1}E_{\dot{\eta}}[(S_0^*(\dot{\eta})-a)_+])$
    in the definition of $\text{CVaR}_{1-(\alpha-\varepsilon_1)}(S_0^*(\dot{\eta}))$ in \eqref{eq:def_cvar}, and prove that 
    \begin{align}
    \label{eq:co_pf_strategy_1}
        \frac{\partial}{\partial z_j}E[\psi(S_s^*(\eta))] =: E[D_{\lambda_j}\psi(S_s^*(\eta))], \text{ where } z_j:=\lambda_j\eta_j
    \end{align}
    is increasing in each $\lambda_j$. 

    Both the quadraticity of the null and the Gaussianity of the noise allow for the expression of $S_{s}^*(\dot{\eta})$ as a weighted sum of independent centered noncentral chi-squared random variables, and Gaussianity is used again to imply 
    \begin{align*}
        \frac{\partial}{\partial \eta_j}p_{m_j,\eta_j}(y)=\frac{1}{2}\left(p_{m_j+2,\eta_j}(y)-p_{m_j,\eta_j}(y)\right),
    \end{align*}
    where $p_{m_j,\dot{\eta}_j}$ is the density of $Y^*_{j}(\dot{\eta}_j)\sim \chi_{m_j}^2(\dot{\eta}_j)$. Based on these results, the proof of Theorem~\ref{thm:co_validity} then shows that  
\begin{align*}
    D_{\lambda_j}\psi(S_{s}^*(\dot{\eta})) 
    &= \frac{1}{2}E_{V_j}\left[V_j \left\{\frac{\psi(S_{s}^*(\dot{\eta})+\lambda_j V_j)-\psi(S_{s}^*(\dot{\eta}))}{\lambda_j V_j}-\psi'(S_{s}^*(\dot{\eta}))\right\}\right],
\end{align*}
where $V_j\sim \chi_2^2(0)$ is independent of the $Y^*_j(\dot{\eta}_j)$'s. 
Finally, the convexity of $\psi$ implies  $D_{\lambda_j}\psi(S_{s}^*(\dot{\eta}))\geq D_{\lambda_k}\psi(S_{s}^*(\dot{\eta}))$ for $\lambda_j\geq \lambda_k$, which suffices for \eqref{eq:co_pf_strategy_1}. 

Both of these restrictions, together with the choice of $\text{CVaR}_{1-(\alpha-\varepsilon_1)}(S_0^*(\dot{\eta}))$ as an upper bound for $Q_{1-(\alpha-\varepsilon_1)}\left(S_0^*(\dot{\eta}\right))$, are therefore integral to the validity of the CO test and cannot be easily relaxed as in the case for SS, where Gaussian noise is not necessary.\footnote{$c_\alpha^{CO}$ as defined in \eqref{eq:def_cval_co_opt} can remain valid without Gaussianity, but $\eta$ may have to be redefined, and the optimizer $\eta^*$ will no longer be generally available in closed form. Computing the critical value may require numerical optimization.} 
\end{remark}

\begin{remark}[First-step nuisance set for the feasible test $\Phi_{\alpha,n}^{CO}(\varepsilon_{1n};\beta_0)$ applied to TSLS]
\label{rem:co_feasible}
    Both $\widehat{\mathcal{E}}_{\varepsilon_1}^B$ and $\widehat{\mathcal{E}}_{\varepsilon_1}^E$ lead to a valid test $\Phi_{\alpha}^{CO}(\varepsilon_1,\theta_0)$ for the benchmark problem~\eqref{eq:benchmark_gaussian_full}, and $\widehat{\mathcal{E}}_{\varepsilon_1}^B$ can be tighter from blockwise inversion with critical values $\chi_{m_j,\varepsilon_{1,m}/2}^2, \chi_{m_j,1-\varepsilon_{1,m}/2}^2$ instead of $\chi_{p,1-\varepsilon_1}^2$. However, Corollary~\ref{cor:co_validity_iv} establishes asymptotic validity only for the feasible CO test $\Phi_{\alpha,n}^{CO}(\varepsilon_{1n},\beta_0)$ using $\widehat{\mathcal{E}}_{\varepsilon_1}^E$. 
    With an estimated covariance matrix, first-step coverage of the blockwise inversion underlying $\widehat{\mathcal{E}}_{\varepsilon_1}^B$ is no longer guaranteed by the same argument: if estimation splits a repeated population eigenvalue, the estimated directions within the corresponding eigenspace can depend on the sampling error even asymptotically; even with distinct population eigenvalues and consistent estimated directions, a vanishing rotation error can change a projected mean by a nonvanishing amount when $\lVert\mu_n \rVert$ is unbounded, i.e., with $\widehat{Q}'\widehat{\Sigma}^{-1/2}-Q'\Sigma^{-1/2}=O_p(n^{-1/2})$ and $\lVert \mu_n\rVert \asymp \sqrt{n}$, 
 $(\widehat{Q}'\widehat{\Sigma}^{-1/2}-Q'\Sigma^{-1/2})\mu_n= O_p(1)$ may not vanish in the limit. 
    
    The noncentrality in the estimated basis can then depend on the same sampling error that enters the projected observation. Pooling nearby estimated eigenvalues could address eigenvalue splitting. A coverage argument for the pooled construction would also need to justify the calibration along growing-mean sequences.
\end{remark}

\section{Efficiency}
\label{sec:efficiency}

Section~\ref{sec:efficiency_ss_co} presents efficiency results on our proposals, SS and CO, in the quadratic-null, Gaussian-noise problem of interest. In particular, SS attains the UMP unbiased limiting power envelope along particular parameter sequences with a strong signal and a vanishing first step. Section~\ref{sec:other_valid_tests} derives new results that adapt general-purpose weak-signal-robust methods 
to our problem, followed by heuristic discussions on their relative conservativeness. These comparisons are supported by simulation results in Section~\ref{sec:simulations}.

\subsection{Efficiency of the proposed SS and CO tests}
\label{sec:efficiency_benchmark}
\label{sec:efficiency_ss_co}

We study the efficiency of our proposals in the benchmark problem with sample splitting \eqref{eq:benchmark_split} under Gaussian noise $W^{(j)}\overset{iid}{\sim}\mathcal{N}(0_p, I_p)$. Extensions of these results to the IV problem are made at the end. 

\paragraph{Quadratic Gaussian benchmark.} To compare the SS test against the others that employ a full sample, we assume a coupling relationship between $r^{(1)}, r^{(2)}$ and $r$ in the full-sample benchmark problem \eqref{eq:benchmark}. The updated benchmark problem is 
\begin{align}
\label{eq:benchmark_gaussian_split}
     \text{(Gaussianity)} \quad &r^{(j)} \sim \mathcal{N}(\mu, s_j^{-1}\Sigma), \quad r^{(1)}\perp r^{(2)}, \quad  \Sigma\succ 0, \quad s_j\in (0,1), \quad s_1+s_2=1,\nonumber \\
     \text{(Coupling)} \quad &r = s_1r^{(1)}+s_2 r^{(2)}\nonumber\\
     &H_0: f(\mu)=\mu'H\mu=\theta_0, \quad\text{known } H=H'\neq 0_{p\times p} 
\end{align}
so that $\Sigma_j = s_j^{-1}\Sigma$ in \eqref{eq:benchmark_split} and $W=\sqrt{s_1}W^{(1)}+\sqrt{s_2}W^{(2)}\sim \mathcal{N}(0_p,I_p)$ in \eqref{eq:benchmark}, implying the full-sample benchmark problem is also Gaussian $F_1=F_2=F=\Phi$. \eqref{eq:benchmark_gaussian_split} implies \eqref{eq:benchmark_gaussian_full}, the Gaussian benchmark problem for which the CO test is proposed. 

In the TSLS problem, the coupling relationship corresponds to $r_n(\beta_0)=\frac{n_1}{n}r_{n}^{(1)}(\beta_0)+\frac{n_2}{n}r_{n}^{(2)}(\beta_0)+o_p(1)$ by the definitions of $r_n(\beta_0)$ and $r^{(j)}_{n}(\beta_0)$, so that the coupling weights $(s_1,s_2)$ correspond to the split ratio of the two subsamples with sizes $n_1,n_2$, $n_1+n_2=n$ used to construct $r_n^{(1)}(\beta_0)$ and $r_n^{(2)}(\beta_0)$. 

\paragraph{UMP unbiased benchmark under a strong signal.} As mentioned in Section~\ref{sec:setup}, along strong-signal and local-alternative sequences 
\begin{align}
    \label{eq:cond_wald_ump}    
    \frac{\lVert \Sigma^{1/2}H\mu\rVert}{\lVert \Sigma^{1/2}H\Sigma^{1/2}\rVert_F} \to \infty, \quad 
    \frac{\mu'H\mu-\theta_0}{\lVert \Sigma^{1/2}H\mu\rVert}\to \delta\in \mathbb{R}, 
\end{align}
the Wald test defined in~\eqref{eq:def_wald} that rejects $H_0:\theta=\theta_0$ if and only if $\frac{\lvert \widehat{\theta}-\theta_0\rvert^2}{4\lVert \Sigma^{1/2}Hr\rVert^2} > \chi_{1,1-\alpha}^2$
has its limiting size equal to $\alpha$ given that  
\begin{align*}
    \frac{\widehat{\theta}-\theta_0}{2\lVert \Sigma^{1/2}Hr\rVert} &\overset{d}{\to} \mathcal{N}(\delta/2, 1). 
\end{align*}
Furthermore, it is equivalent to the two-sided UMP unbiased test in the Gaussian drift limit experiment, given by   
\begin{align}
\label{eq:strong_signal_benchmark_test}
    \text{(Strong-signal benchmark test)}
    \quad &\mathbf{1}\left[\lvert \mathcal{N}(\delta/2,1)\rvert >\mathcal{Z}_{1-\alpha/2}\right]. 
\end{align}
Consider sequences of DGPs for the split benchmark~\eqref{eq:benchmark_gaussian_split} indexed by 
\begin{align}
\label{eq:def_ss_params}
    \vartheta :=\left(\frac{\mu'H\mu-\theta_0}{\lVert \Sigma^{1/2}H\mu\rVert}, \frac{\lVert \Sigma^{1/2}H\mu\rVert}{\lVert \Sigma^{1/2}H\Sigma^{1/2}\rVert_F}, \varepsilon_1, s_1\right). 
\end{align}
The first two, which depend on the unknown $\mu$, measure the departure from the null and the signal strength,  respectively, while the last two parameters are a priori chosen by the user. The following proposition reveals that the SS test asymptotically approaches the UMP unbiased benchmark along particular strong-signal sequences of $\vartheta$ with a vanishing \emph{feature fold}. 

\begin{proposition}[SS-Wald equivalence under a strong signal]
\label{prop:ss_wald_equivalence}
Consider the model in \eqref{eq:benchmark_gaussian_split}. Under sequences of $\vartheta$ in \eqref{eq:def_ss_params} satisfying 
 \begin{align}       
     \label{eq:cond_ss_wald_equivalence}
     \frac{\mu'H\mu-\theta_0}{\lVert \Sigma^{1/2}H\mu\rVert}\to \delta\in \mathbb{R}, \quad
        \varepsilon_1\to 0, \quad s_1\to 0, \quad \mathcal{Z}_{1-\varepsilon_1/2}\frac{1}{\sqrt{s_1}}\frac{\lVert \Sigma^{1/2}H\Sigma^{1/2}\rVert_F}{\lVert \Sigma^{1/2}H\mu\rVert}\to 0,  
    \end{align}
the split-sample test is asymptotically equivalent to the full-sample Wald test in \eqref{eq:def_wald}, i.e., 
\begin{align*}
    \Prob_{\vartheta}\left(\Phi_{\alpha}^{SS}(\theta_0)\neq \mathbf{1}[\text{Wald}_\theta(\theta_0)>\chi_{1,1-\alpha}^2]\right) \to 0.
\end{align*}
\end{proposition}

Proposition~\ref{prop:bb_wald_equivalence} in Appendix~\ref{app:gaussian_bb} proves that the Berger-Boos score test defined in~\eqref{eq:def_cval_bb} approaches the same UMP limit under the following conditions, which are strictly weaker than~\eqref{eq:cond_ss_wald_equivalence}: 
\begin{align}       
    \label{eq:cond_bb_wald_equivalence}
     \frac{\mu'H\mu-\theta_0}{\lVert \Sigma^{1/2}H\mu\rVert}\to \delta\in \mathbb{R}, \quad
        \varepsilon_1\to 0, \quad \mathcal{Z}_{1-\varepsilon_1/2}\frac{\lVert \Sigma^{1/2}H\Sigma^{1/2}\rVert_F}{\lVert \Sigma^{1/2}H\mu\rVert}\to 0, 
\end{align}

Based on this result, we further quantify the efficiency loss of the CO test under 
the same strong-signal, local-alternative sequence with a vanishing first step $\varepsilon_1\to 0$ relative to the strong-signal benchmark. 

\begin{proposition}[CO efficiency under a strong signal]
    \label{prop:co_power_strong_signal}
    Consider the Gaussian benchmark problem in~\eqref{eq:benchmark_gaussian_split}. Under sequences of parameters satisfying~\eqref{eq:cond_ss_wald_equivalence}, the limiting power of $\Phi_\alpha^{CO}$ relative to that of SS, BB and the strong-identification Wald test satisfies 
     \begin{align}
      \label{eq:co_relative_power} 
        &\frac{\Pi_{\infty}(\Phi_\alpha^{CO})}{\Pi_{\infty}(\Phi_\alpha^{SS})} = \frac{\Prob\left(\left|\mathcal{N}(\delta/2,1)\right| >2\phi(\mathcal{Z}_{1-\alpha/2})/\alpha\right)}{\Prob\left(\left|\mathcal{N}(\delta/2,1)\right| >\mathcal{Z}_{1-\alpha/2}\right)}
        <1, 
    \end{align}
    given that 
     \begin{align*}
        \Pi_{\infty}(\Phi_\alpha^{\text{Wald}}) = \Pi_{\infty}(\Phi_\alpha^{BB})=\Pi_{\infty}(\Phi_\alpha^{SS}) &= \Prob\left(\left|\mathcal{N}(\delta/2,1)\right| >\mathcal{Z}_{1-\alpha/2}\right),\\
        \Pi_{\infty}(\Phi_\alpha^{CO}) &= \Prob\left(\left|\mathcal{N}(\delta/2,1)\right| >2\phi(\mathcal{Z}_{1-\alpha/2})/\alpha\right). 
    \end{align*} 
\end{proposition}
The result on the conservativeness of $\Phi_\alpha^{CO}$ uses $E[\left|\mathcal{N}(0,1)\right|\mid \left|\mathcal{N}(0,1)\right|>\mathcal{Z}_{1-\alpha/2}]=2\phi(\mathcal{Z}_{1-\alpha/2})/\alpha$. Consequently, at nominal level $\alpha=0.05$, the proposed CO test has a conservative limiting null rejection probability of $1.94\%$ and the implied confidence interval for $\theta=\mu'H\mu$ widens by a factor of approximately $1.2$. 

Figure~\ref{fig:pow_sid_BB_CO} in the appendix plots the limiting powers under \eqref{eq:cond_bb_wald_equivalence}. At $\delta/2=1$, CO's power is approximately $53.4\%$ of Wald's; by $\delta/2=5$, both reject with probability practically $1$. 

\paragraph{An oracle benchmark for two-step score tests.} We consider the following oracle critical value $c_\alpha^{\text{or}}(\theta_0)$ as a benchmark for $c_\alpha$ in the two-step framework that sets $T(\theta_0)$ to be the full-sample score statistic. $c_\alpha^{\text{or}}(\theta_0)$ accounts for the randomness arising from the statistic $W_T\equiv W$ in the second step, but knows $\mu$ and hence skips the first step. It makes sense to compare $c_\alpha^{SS}$, $c_\alpha^{BB}$ and $c_\alpha^{CO}$ against $c_\alpha^{\text{or}}$, which informs us of their efficiency in the first step.
\begin{align}
    c_\alpha^{\text{or}}(\theta_0) &= Q_{1-\alpha}\left(\left|2\mu'H\Sigma^{1/2}W+W'\Sigma^{1/2}H\Sigma^{1/2}W-\text{tr}(\Sigma^{1/2}H\Sigma^{1/2})\right|\right)
\end{align}
Under a strong signal~\eqref{eq:strong_signal}, $\frac{c_\alpha^{\text{or}}(\theta_0)}{\mathcal{Z}_{1-\alpha/2}\lVert 2\Sigma^{1/2}H\mu\rVert} \to 1$, so that the oracle benchmark test
\begin{align}
    \label{eq:oracle_benchmark_test}
    \text{(Oracle benchmark score test)}\quad &\mathbf{1}[S(\theta_0)>c_\alpha^{\text{or}}(\theta_0)], 
\end{align}
where $S(\theta_0)=\lvert \widehat{\theta}-\theta_0\rvert$
is the full-sample score statistic used in BB and CO, is equivalent to \eqref{eq:strong_signal_benchmark_test}
in the strong-identification limit \eqref{eq:cond_wald_ump} implied by \eqref{eq:cond_ss_wald_equivalence} and \eqref{eq:cond_bb_wald_equivalence}. 

In the IV benchmark, with $H=\frac{1}{2}\begin{psmallmatrix}
    0_k & I_k\\
    I_k & 0_k
\end{psmallmatrix}$ and $\theta_0=0$, we have $\widehat{\mathcal{E}}_{\varepsilon_1}(W_T)=\widehat{\mathcal{E}}_{0,\varepsilon_1}(W_T)$ almost surely. The SS critical value $c_\alpha^{SS}(r^{(1)};\varepsilon_1, \theta_0)$ does not exceed the $(1-\alpha+\varepsilon_1)$-th quantile conditional on $r^{(1)}$ of  
\begin{align*}
    &\left|\frac{2}{\sqrt{s_2}} \mu'H\Sigma^{1/2}W^{(2)}+ \frac{1}{s_2}\left( W^{(2)'}AW^{(2)}-\text{tr}(A)\right)\right|\\
    +&\left|\frac{2}{\sqrt{s_1s_2}}W^{(1)'}AW^{(2)}\right|\\
    +&\left|\frac{2}{\sqrt{s_1s_2}}\mathcal{Z}_{1-\frac{\varepsilon_1}{2}}\lVert AW^{(2)}\rVert\right|
\end{align*}
where $A:=\Sigma^{1/2}H\Sigma^{1/2}$. Since $W^{(2)},W$ are both standard normal, the efficiency loss of SS relative to the infeasible benchmark then results from (i) multiplication of the linear and quadratic noise terms by factors of $s_2^{-1/2}$ and $s_2^{-1}$,  respectively,
(ii) a feature estimation error of $\frac{2}{\sqrt{s_1s_2}}W^{(1)'}AW^{(2)}$, (iii) allocation of the first-step error from the $(1-\alpha)$-th quantile to the $(1-\alpha+\varepsilon_1)$-th 
quantile, and (iv) the radius of the first-step set $\widehat{\mathcal{E}}_{\varepsilon_1}$, $\frac{2}{\sqrt{s_1s_2}}\mathcal{Z}_{1-\frac{\varepsilon_1}{2}}\lVert AW^{(2)}\rVert$. 

On the other hand, while (i) does not apply to BB or CO, (ii), (iii) and (iv) still do. 
In particular, the ellipsoidal first-step set $\widehat{\mathcal{E}}_{\varepsilon_1}=\left\{\dot{\mu}:\lVert \Sigma^{-1/2}(r-\dot{\mu})\rVert^2\leq \chi_{p,1-\varepsilon_1}^2\right\}$ for the nonrandom vector nuisance feature $\mu$ has a radius of $2(\chi_{p,1-\varepsilon_1}^2)^{1/2}\lVert AW\rVert$. Unlike $\mathcal{Z}_{1-\frac{\varepsilon_1}{2}}$, $(\chi_{p,1-\varepsilon_1}^2)^{1/2}\asymp \sqrt{p}$ increases with $p$. This suggests that the efficiency gain from calibrating a scalar nuisance feature in SS may increasingly
offset the loss from sample splitting as $p$
increases. We therefore expect SS to be particularly attractive when the number of instruments is large.\footnote{If the reparameterized feature $\eta$ and $\widehat{\mathcal{E}}_{\varepsilon_1}^B$ are used, a similar argument yields a counterpart to $\mathcal{Z}_{1-\varepsilon_1/2}$ that increases with $m$, which generally equals $p$ in the TSLS problem as Remark~\ref{rem:dim_nuisance} argues.}

\paragraph{The optimal split ratio.} As mentioned in Remarks~\ref{rem:ss_implementation} and \ref{rem:co_implementation}, the strong-signal UMP unbiased result on SS implies that one should choose a small feature fold $s_1$ if they expect a strong signal. In general, the coupling weights (i.e., split ratio) that maximize power at a given alternative depend on the unknown $\mu$. In the Gaussian IV benchmark with the indefinite $H=\frac{1}{2}\begin{psmallmatrix}
      0_k & I_k\\
      I_k & 0_k
    \end{psmallmatrix}$  and $\theta_0=0$,   for fixed unknown $\mu=(\mu_e',\mu_X')'$, known full-sample covariance $\Sigma$ and  $\varepsilon_1\in (0,\alpha)$, the power of the SS test converges to $0$ as $s_1\to 0$ and to $\alpha-\varepsilon_1$ as $s_1\to 1$; at any fixed $\varepsilon_1\in (0,\alpha)$,  $s_1\in (0,1)$, $\beta\neq \beta_0$ and $\Sigma$, the power converges to one along 
    strong-identification sequences where 
    $\lVert \mu_X\rVert\to\infty$ and 
     $\lVert M_{\mu_X}\mu_e\rVert=o_p(\lVert\mu_X \rVert^2 )$, with $M_{\mu_X}=I_k-\mu_X\mu_X'/\lVert\mu_X\rVert^2$. The latter holds automatically under a homogeneous treatment effect where $\mu_e=(\beta-\beta_0)\mu_X$, implying $M_{\mu_X}\mu_e=0_k$.  Consequently, in these cases, an interior power-maximizing split exists for sufficiently strong signals. In our numerical experiments under homogeneous treatment effects, the power-maximizing feature-fold share $s_1^*$ decreases with $\lVert \mu_X\rVert$.\footnote{When both identification strength and treatment effect heterogeneity are weak and errors are homoskedastic, numerically looking for $s_1^*$ that minimaxes regret over a compact parameter space or maximizes weighted average power over a uniform distribution for the parameter space also tends to deliver a value $s_1^*<1/2$ that  decreases with the upper bound for identification strength.}

\paragraph{Efficiency in TSLS inference under strong identification.} We now map the UMP unbiased benchmark result \eqref{eq:strong_signal_benchmark_test} under a strong signal to the TSLS problem in Section~\ref{sec:setup}. Along sequences where the following TSLS counterparts to the benchmark conditions \eqref{eq:cond_ss_wald_equivalence} are satisfied, 
\begin{align}    
\text{(Local alternatives in TSLS)}\quad 
    &\frac{(\beta-\beta_0)\lVert \mu_{X,n}\rVert^2}{\left\lVert \Sigma_n(\beta_0)^{1/2}(
        \mu_{X,n}', 
        \mu_{e,n}(\beta_0)')'\right\rVert} \to \frac{\delta}{2} \in \mathbb{R},\label{eq:tsls_local_alternative}\\
        \text{(Vanishing feature fold)} \quad &\varepsilon_{1n}\to 0, \quad  n_1/n\to 0, \label{eq:tsls_vanishing_feature}\\
        \text{(Stronger signal)} \quad &\mathcal{Z}_{1-\frac{\varepsilon_{1n}}{2}}
        \sqrt{\frac{n}{n_1}}\frac{\lVert \Sigma_n(\beta_0)^{1/2}H\Sigma_n(\beta_0)^{1/2}\rVert_F}{\left\lVert \Sigma_n(\beta_0)^{1/2}(
        \mu_{X,n}', 
        \mu_{e,n}(\beta_0)')'\right\rVert} \to 0,\label{eq:stronger_signal_tsls} 
\end{align}
the split-sample (SS) test 
attains the limiting local power of the UMP unbiased two-sided test in the limiting Gaussian shift experiment~\eqref{eq:strong_signal_benchmark_test} and the relative limiting power of the feasible CO test in Corollary~\ref{cor:co_validity_iv} is given by~\eqref{eq:co_relative_power}.\footnote{Furthermore, SS attains the local asymptotic power bound of Theorem 1(ii) in 
\citet{muller2011efficient}
for tests that are asymptotically unbiased and of size $\alpha$ under any sequence of DGPs along which the signed, standardized full-sample score statistic converges to the Gaussian limit $\mathcal{N}(\delta/2,1)$.} The local power arguments use the CLTs and covariance estimation consistency from the size proofs for the feasible SS and CO tests, i.e., the proofs of Corollaries \ref{cor:ss_validity_iv} and \ref{cor:co_validity_iv}.

In particular, the local-alternative condition \eqref{eq:tsls_local_alternative} is derived from its benchmark counterpart in \eqref{eq:cond_ss_wald_equivalence}; under a homogeneous treatment effect when $\pi_{Y,n}=\beta\pi_n$, $\Sigma_{n}(\beta_0)\to \Sigma(\beta_0)\succ 0$, $\Sigma_{Z,n}\to \Sigma_Z\succ 0$ and a fixed first-stage coefficient that satisfies $\pi_n=\pi\neq 0_k$, \eqref{eq:tsls_local_alternative} is implied by the standard local-alternative sequence $\beta=\beta_0 + B/\sqrt{n}$ with a fixed $B\in \mathbb{R}$.

Furthermore, the UMP unbiased benchmark under a strong signal in \eqref{eq:strong_signal_benchmark_test} implies the asymptotic optimality of the TSLS Wald, LM and LR tests defined in Appendix~\ref{app:tsls_trinity} when they have the correct asymptotic size. As mentioned in Section~\ref{sec:setup}, the TSLS-LM test, using a centered and studentized score statistic, equals the Wald test for the benchmark problem in \eqref{eq:def_wald}. Thus, the TSLS-LM and LR tests, asymptotically valid under \eqref{eq:strong_signal_tsls}, a condition weaker than \eqref{eq:stronger_signal_tsls}, attain the limiting local power of the UMP unbiased two-sided test in the scalar Gaussian shift experiment~\eqref{eq:strong_signal_benchmark_test} under the conditions displayed above, as does SS. The same holds for the TSLS-Wald test under the further assumption of strong identification~\eqref{eq:strong_iv}, which makes the latter asymptotically valid.

\subsection{Comparison against other robust methods}
\label{sec:other_valid_tests}

We now adapt general-purpose inference procedures for nonlinear functions $f(\mu)$ of a potentially weakly identified nuisance $\mu$ to our quadratic problem under Gaussian noise in \eqref{eq:benchmark_gaussian_full}. Berger-Boos adjustments to tests valid under a strong signal (e.g., the Wald, LM and LR tests) that are analogous to the score test we defined in \eqref{eq:def_cval_bb} also exist, but are also computationally intractable as we discussed in Section~\ref{sec:co}, so we omit them from this discussion. In addition, more general versions of the projection and the Berger-Boos methods apply to non-Gaussian cases in \eqref{eq:benchmark}, and to nonquadratic nulls $f$ as well. Since we study efficiency under quadraticity and Gaussianity, we include these generalizations only in Appendix~\ref{app:nongaussian}.  

\subsubsection{Projection}
\label{sec:projection}

We apply the projection method described by \citet{dufour1997some} to the Gaussian benchmark problem \eqref{eq:benchmark_gaussian_full} with $\eta$ in the reparameterization~\eqref{eq:benchmark_gaussian_reparam} as the nuisance feature. The map of interest $\widetilde{f}(\dot{\eta})=\lambda'\dot{\eta}$ is linear, so the resulting $100(1-\alpha)\%$ confidence set $\widetilde{f}(\widehat{\mathcal{E}}_\alpha)$ has a closed form. For either first-step box $\widehat{\mathcal{E}}_\alpha\in \{\widehat{\mathcal{E}}_\alpha^{B}, \widehat{\mathcal{E}}_\alpha^{E}\}$,  $\widetilde{f}(\widehat{\mathcal{E}}_\alpha)=\emptyset$ if $\widehat{\mathcal{E}}_\alpha=\emptyset$; otherwise, with $\widehat{\mathcal{E}}_\alpha=:\prod_{j=1}^m [L_j, U_j]$, $\widetilde{f}(\widehat{\mathcal{E}}_\alpha) = [\text{lb}, \text{ub}]$ where 
\begin{align}
\label{eq:cs_proj_gaussian}
    \text{lb} &:= \inf\nolimits_{\dot{\eta}\in \widehat{\mathcal{E}}_\alpha} \lambda'\dot{\eta} = \sum\nolimits_{j=1}^m \lambda_j \left(\mathbf{1}[\lambda_j>0]L_j+\mathbf{1}[\lambda_j<0]U_j\right), \nonumber\\
    \text{ub} &:= \sup\nolimits_{\dot{\eta}\in \widehat{\mathcal{E}}_\alpha} \lambda'\dot{\eta} = \sum\nolimits_{j=1}^m \lambda_j \left(\mathbf{1}[\lambda_j>0]U_j+\mathbf{1}[\lambda_j<0]L_j\right). 
\end{align}
The projection of $\widehat{\mathcal{E}}_{\alpha}^{E}$ through $\widetilde{f}$ is weakly more conservative than the projection of the Gaussian ellipsoid $\left\{\dot{\mu}:\lVert \Sigma^{-1/2}(r-\dot{\mu})\rVert^2 \leq \chi_{p,1-\alpha}^2\right\}$ through $f$. 

The same argument as in Corollary~\ref{cor:co_validity_iv} implies the asymptotic validity of the procedure that uses $\widehat{\mathcal{E}}_{\alpha}^E$ when it is applied to the TSLS-IV problem. Each of the intervals defined in \eqref{eq:cs_proj_gaussian} is indexed by one candidate value for $\beta$, $\beta_0$, so we label them as $\widetilde{f}(\widehat{\mathcal{E}}_\alpha;\beta_0)$. 
Collect the candidate values $\beta_0$ for which $0\in \widetilde{f}(\widehat{\mathcal{E}}_\alpha;\beta_0)$ to obtain a $100(1-\alpha)\%$ confidence set
\begin{align*}
    \text{CS}_\alpha^{\beta, \text{proj}}(r) &:= \{\beta_0: 0\in \widetilde{f}(\widehat{\mathcal{E}}_\alpha;\beta_0)\}. 
\end{align*}

\paragraph{Efficiency.} While the projection method has a trivial second step and hence the efficiency benchmarks in neither~\eqref{eq:strong_signal_benchmark_test} nor~\eqref{eq:oracle_benchmark_test} apply, the discussion of the first-step radius in Section~\ref{sec:efficiency_benchmark} implies that the length of the projection-based confidence set for $\theta=\mu'H\mu$ increases with $p$ and/or $m$. We show in simulations that projection-based tests indeed lose power relative to our proposals as the dimension of the nuisance feature $p$ increases.  
 
\subsubsection{Minimum distance test with curvature correction}
\label{sec:am16}

We now apply the proposal in \citet{andrews2016geometric} to the quadratic null $H_0: \mu'H\mu=\theta_0$. A valid level-$\alpha$ test rejects $H_0$ if and only if 
        \begin{align}
        \label{eq:am16_test}            MD(\theta_0):=\min\nolimits_{\dot{\mu}'H\dot{\mu}=\theta_0} \lVert \Sigma^{-1/2}(r-\dot{\mu})\rVert^2 > \chi_{p_{\text{curv}}, 1-\alpha}^2
        \end{align}
        where the effective number of degrees of freedom $p_{\text{curv}}\in \mathbb{R}$ satisfying $1\leq p_{\text{curv}}\leq p=\text{dim}(\mu)$ depends on the maximum curvature of (a subspace of) the null manifold $\{\Sigma^{-1/2}(r-\dot{\mu}): f(\dot{\mu})=\theta_0\}$. Setting $p_{\text{curv}} =p$ gives back the test defined in the last section formed from projecting the ellipsoid $\mathcal{E}_\alpha(r)= \left\{\dot{\mu}:\lVert\Sigma^{-1/2}(r-\dot{\mu})\rVert^2\leq \chi_{p,1-\alpha}^2\right\}$ through $f(\mu)=\mu'H\mu$.\footnote{Unlike the optimization problem that defines $c_\alpha^{BB}$ in \eqref{eq:def_cval_bb}, $MD(\theta_0)$ can be solved via a global optimization and does not face the same computational difficulty even with larger $p$.} 
        
         For any valid $p_{\text{curv}}$, $\chi_{p_{\text{curv}},1-\alpha}^2$ is a valid critical value $c_\alpha$ in the two-step framework described in Section~\ref{sec:proposal_summary} for the minimum distance statistic $T(\theta_0)=MD(\theta_0)$ and also bounds the Berger-Boos-adjusted critical value for $MD(\theta_0)$ when $\varepsilon_1=0$, defined analogously to $c_\alpha^{BB}(r;0,\theta_0)$ in \eqref{eq:def_cval_bb} for the score statistic. It is easy to check that, when $k\geq 2$, $MD(\theta_0)$ equals the LR statistic for the Gaussian problem in~\eqref{eq:benchmark_gaussian_full} with restriction $\mu'H\mu=\theta_0$.\footnote{It also equals the LM statistic for \eqref{eq:benchmark_gaussian_full} when the latter exists, i.e., when $H\widetilde{\mu}\neq 0$ with $\widetilde{\mu}$ being the constrained MLE. For $k\geq 2$, Appendix~\ref{app:tsls_lr} shows that it is also the LR statistic for the TSLS problem \eqref{eq:tsls_score}. That is, the further parameterization of $r,\Sigma$ by $\beta_0$ in the TSLS problem adds no further restriction to the model.}
         
         The following proposition gives $\chi_{p_{\text{eff}},1-\alpha}^2$ as a valid critical value under the quadratic null, where the number of degrees of freedom $p_{\text{eff}}$ is generally smaller than $p$.

       \begin{proposition}[Curvature correction for the minimum-distance test under the quadratic null $\mu'H\mu=\theta_0$]
       \label{prop:am16}
       Under \eqref{eq:benchmark_gaussian_full}, for any $\mu$ such that $\mu'H\mu=\theta_0$, $\Prob_\mu(MD(\theta_0) > \chi_{p_{\text{eff}}, 1-\alpha}^2\mid H_0) \leq \alpha$ with 
       \begin{align*}
                p_{\text{eff}} &= \begin{cases}
    \max\left\{n_+, n_-\right\} & \theta_0=0\\
    \max\left\{n_+, n_-+1\right\} & \theta_0>0\\ 
    \max\left\{n_++1, n_-\right\} & \theta_0<0
\end{cases},\end{align*} 
where $n_+, n_-, n_0$ are the numbers of positive, negative and zero eigenvalues of $H$, counted with multiplicity so that $n_+ + n_- +n_0=p$. 
       \end{proposition}
            
With $\theta_0=0$ and $H=\frac{1}{2}\begin{psmallmatrix}
    0_k & I_k\\
    I_k & 0_k
\end{psmallmatrix}$, $n_+=n_-=k$, $n_0=0$ and $\theta_0=0$, so that $p_{\text{eff}} = k<2k$. Arguments similar to those in Corollary~\ref{cor:co_validity_iv} imply that the procedure remains asymptotically valid when $r_n(\beta_0), \widehat{\Sigma}_n(\beta_0)$ replace $r, \Sigma$ in an application to TSLS inference. Each test using the statistic $MD(0)$ is indexed by a candidate $\beta_0$. We therefore denote the statistic by $MD(\beta_0)$ instead. A $100(1-\alpha)\%$ confidence set for $\beta$ is 
\begin{align*}
    \text{CS}_\alpha^{\beta, \text{MD}}(r) &:= \left\{\beta_0: MD(\beta_0)\leq \chi_{k,1-\alpha}^2\right\}. 
\end{align*}

\paragraph{Efficiency.} 
The baseline result in \citet{andrews2016geometric} implies using $\mathbf{1}[MD(\theta_0)>\chi^2_{p_{\text{curv}},1-\alpha}]$, where $1\leq p_{\text{curv}}\leq p$ increases with the maximal curvature of the null manifold $\left\{\Sigma^{-1/2}(r-\dot{\mu}): \dot{\mu}'H\dot{\mu}=\theta_0\right\}$. They show that, under 
a strong signal \eqref{eq:strong_signal} and 
additional regularity conditions where the maximal curvature of the null manifold converges to zero, $p_{\text{curv}}\to 1$, so that the minimum distance test is asymptotically efficient under the strong-signal sequence in \eqref{eq:cond_wald_ump}, when the limiting distribution of $MD(\theta_0)$ is $\mathcal{N}(\delta/2,1)^2$ and the efficient critical value is $\chi_{1,1-\alpha}^2$.\footnote{The limiting power of the oracle benchmark score test~\eqref{eq:oracle_benchmark_test} in Section~\ref{sec:efficiency_benchmark} applies when MD uses the efficient cutoff.}

When the null manifold contains a point of singularity making maximal curvature equal to positive infinity, the conditions above are violated, and their baseline proposal yields $p_{\text{curv}}=p$, equivalent to projecting $f(\mu)$ through the ellipsoid $\{\dot{\mu}: \lVert\Sigma^{-1/2}(r-\dot{\mu})\rVert^2\leq \chi_{p,1-\alpha}^2\}$ that is generally conservative. This is the case for IV, when $f(\mu)=\mu'H\mu$ with an indefinite $H$ and any null-consistent $\mu$ satisfying $H\mu=0_p$ gives a singularity point. 
Proposition~\ref{prop:am16} proves the validity of the less conservative critical value $\chi_{p_{\text{eff}},1-\alpha}^2$ with $1\leq p_{\text{eff}}\leq p$ based on the quadraticity of the null. The resulting test, however, remains asymptotically inefficient in the IV case under \eqref{eq:cond_wald_ump} when $p_{\text{eff}}=k>1$. Under \eqref{eq:cond_ss_wald_equivalence} and $\alpha=0.05$, $(\chi_{k,1-\alpha}^2)^{1/2}$ is larger than the CO limiting cutoff of $2.3378$ for all $k\geq 2$, so that the MD test is more conservative than CO. We show in simulations below that the test loses power relative to our proposals when $p$ increases even under a weak signal. \citet{bei2026inference} demonstrate in simulations that a two-step procedure similar to the Berger-Boos LR test defined in Appendix~\ref{app:gaussian_bb} in our problem \eqref{eq:benchmark_gaussian_full} with a 
quadratic null and Gaussian noise can improve the power of $\mathbf{1}[MD(\theta_0)>\chi_{p_{\text{curv}},1-\alpha}^2]$.

\section{Simulations}
\label{sec:simulations}

We perform Monte Carlo simulations on the following linear special case of the model in~\eqref{eq:iv_model} with reduced form 
\begin{align}
\label{eq:iv_rf_linear}
Y_i &= Z_i'\pi_{Y,n} + \zeta_i, \quad X_i = Z_i'\pi_{n} + \eta_i,\quad E[(\zeta_i, \eta_i)'\mid Z_i] = 0_2. 
\end{align}
The simulation results support our earlier claims in Section~\ref{sec:efficiency} that SS and CO can be more powerful than their general-purpose competitors in Section~\ref{sec:other_valid_tests} when $k$ is not too small, and in Section~\ref{sec:proposal_summary} that SS can be increasingly preferred to CO when $k$ increases. 

\paragraph{Design.} Instruments are standard normal $Z_i\overset{iid}{\sim} N(0_k,I_k)$ with $k\geq 2$. To generate heteroskedastic errors $(\zeta_i,\eta_i)'$ with a conditional covariance matrix that depends on $Z_i$, let 
\begin{align*}
 a_{1j} &=-0.8+\frac{1.6(j-1)}{k-1},\qquad
 a_{2j}=-0.7+\frac{1.6(j-1)}{k-1} \quad j = 1,\dotsc, k. 
\end{align*}
Then, for a given $0\leq \gamma< 5/4$\footnote{The upper bound of $5/4$ ensures the moment restrictions in the premise of Proposition~\ref{prop:clt_full} by implying $1-4t a_{\ell j}>0$ for all $j$, $l$.}, which controls the dispersion of conditional variances across values of $Z_i$, let  
\begin{align*}
 h_\ell(z) &\equiv\exp\left(t\sum_{j=1}^k a_{\ell j}z_j^2-c_\ell\right) \text{ where }
 t \equiv \frac{\gamma}{2(1+\gamma)}, \quad 
 c_\ell \equiv-\frac12\sum_{j=1}^k\log(1-2t a_{\ell j}), 
\end{align*}
so that $E[h_\ell(Z_i)]=1$. In particular, $\gamma=0$ gives the homoskedastic case where $h_1=h_2=1$. Let $u_{0i},u_{1i},u_{2i}\sim N(0,1)$ be mutually independent and independent of the instruments $Z_i$. For $\rho \in (-1,1)$, let
\begin{align*}
 \zeta_i&=\sqrt{|\rho|}u_{0i}+\sqrt{1-|\rho|}\sqrt{h_1(Z_i)}u_{1i},\\
 \eta_i&=\operatorname{sgn}(\rho)\sqrt{|\rho|}u_{0i}+\sqrt{1-|\rho|}\sqrt{h_2(Z_i)}u_{2i}, 
\end{align*}
so that unconditionally, $\operatorname{Var}(\zeta_i)=\operatorname{Var}(\eta_i)=1$ and $\operatorname{Cov}(\zeta_i,\eta_i)=\rho$. 

Motivated by the $\sqrt{k}$ normalization in \citet{mikusheva2022inference}, we measure identification strength by 
\begin{align}
\label{eq:id_str_measure}
\kappa &= \frac{n\pi_n'\Sigma_Z \pi_n}{\sqrt{\text{tr}\left(\left(\Sigma_Z^{-1/2}E[\eta_i^2 Z_iZ_i']\Sigma_Z^{-1/2}\right)^2\right)}}. 
\end{align}
When $\eta_i$ is homoskedastic, $\kappa=\frac{n\pi_n'\Sigma_Z \pi_n}{\sqrt{k}\text{Var}(\eta_i)}=\sqrt{k}(E[F_{\text{eff}}]-1)$, where $F_{\text{eff}}$ is the effective F statistic in \citet{olea2013robust} evaluated with the population first-stage error variance. Let $d_X=k^{-1/2}(1,\ldots,1)'\in \mathbb{R}^k$ be the direction of $\mu_{X,n}$, and choose the length $\lVert \mu_{X,n}\rVert>0$ of $\mu_{X,n}=\lVert \mu_{X,n}\rVert d_X$ to obtain a target identification strength $\kappa$. Compute $\pi_n = \mu_{X,n}/\sqrt{n}$ given $\Sigma_Z=I_k$. Choose $d_Y^\perp$ to be the direction of the component of $\mu_{Y,n}$ orthogonal to $d_X$. Choose the length of this orthogonal component relative to $\lVert \mu_{X,n} \rVert$, $\lVert \mu_{Y,n}^\perp \rVert/\lVert \mu_{X,n} \rVert$, to vary the degree of reduced-form nonproportionality under heterogeneous treatment effects; this ratio equals $0$ when a homogeneous treatment effect is imposed. For each $\beta\in \mathbb{R}$, obtain $\pi_{Y,n}$ from 
\begin{align*}
 \pi_{Y,n}(\beta) = \frac{1}{\sqrt{n}} \mu_{Y,n}(\beta) = \frac{1}{\sqrt{n}}\left(\beta\mu_{X,n}+\lVert\mu_{Y,n}^\perp\rVert d_Y^\perp \right). 
\end{align*}

\begin{figure}[p]
\centering
\begin{subfigure}{0.48\textwidth}
    \centering
    \includegraphics[width=\linewidth]{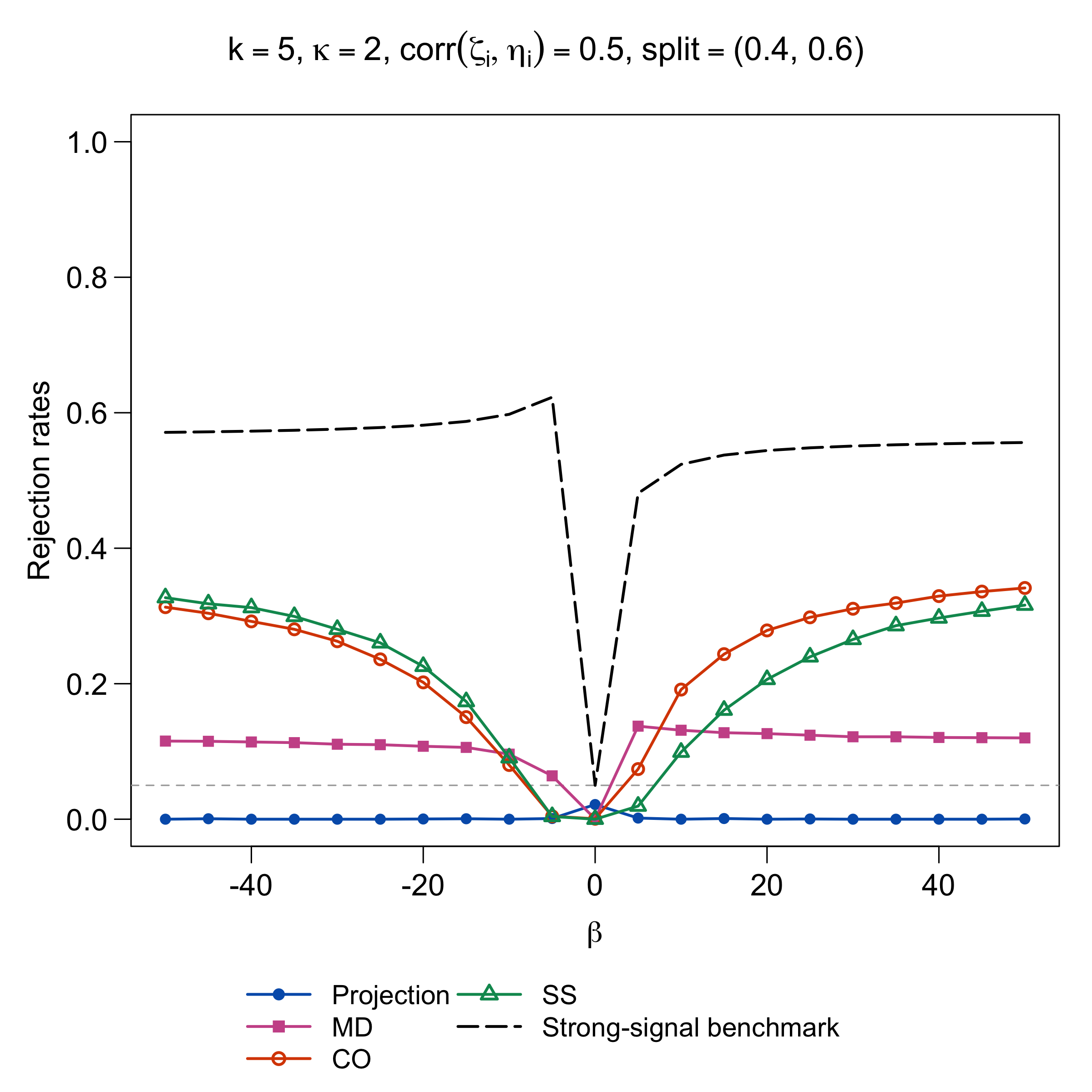}
\end{subfigure}
\hfill
\begin{subfigure}{0.48\textwidth}
    \centering
    \includegraphics[width=\linewidth]{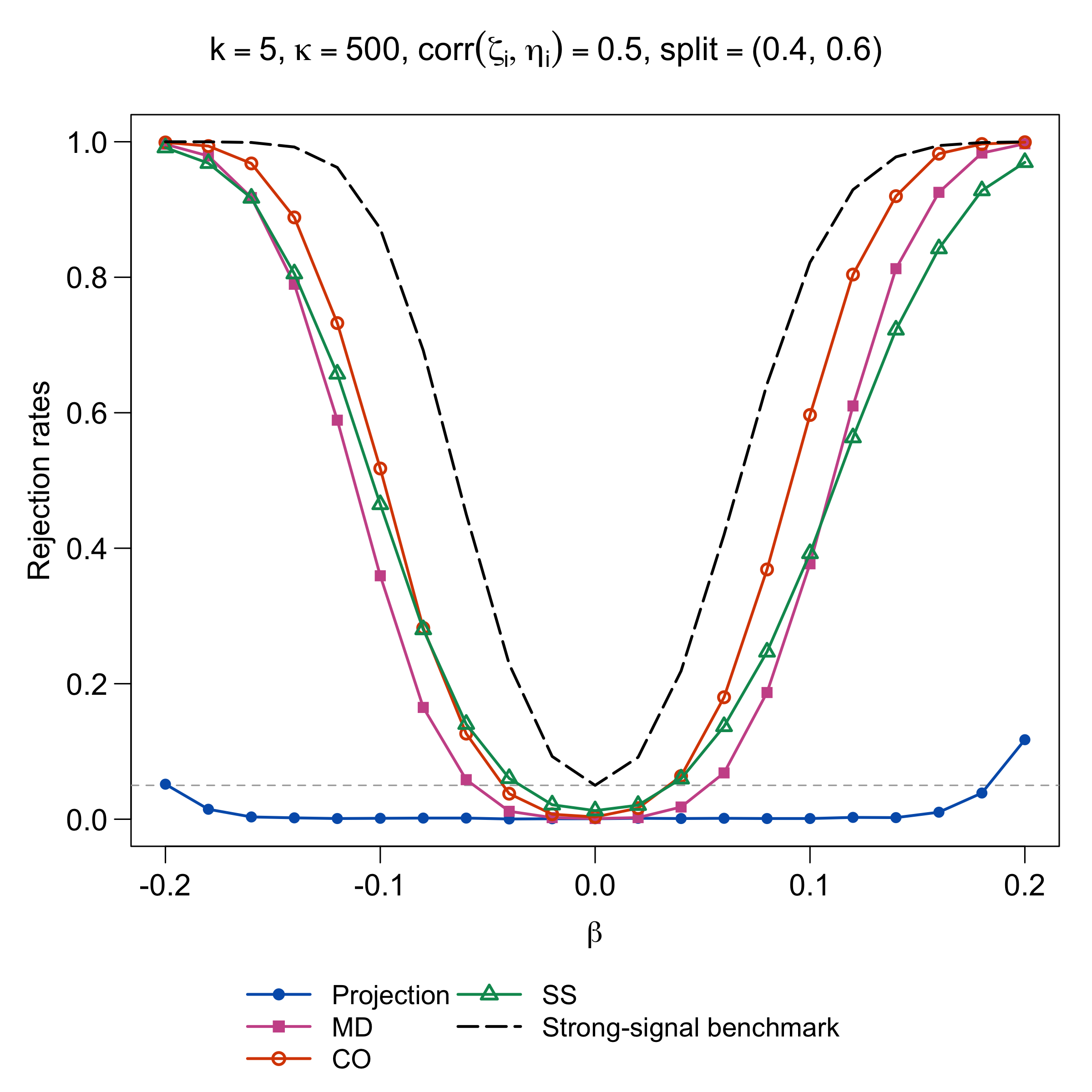}
\end{subfigure} 
\begin{subfigure}{0.48\textwidth}
    \centering
    \includegraphics[width=\linewidth]{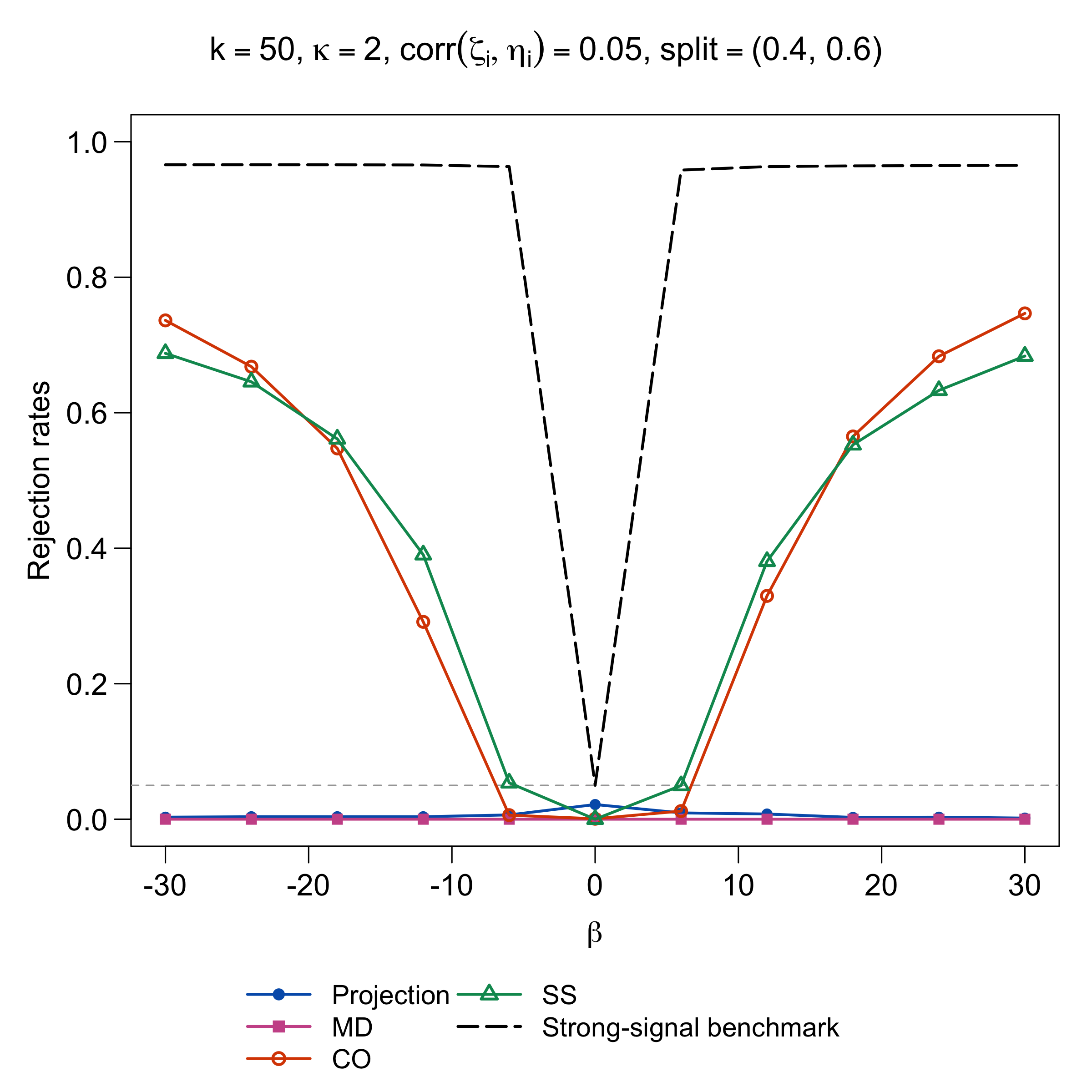}
\end{subfigure}
\hfill
\begin{subfigure}{0.48\textwidth}
    \centering
    \includegraphics[width=\linewidth]{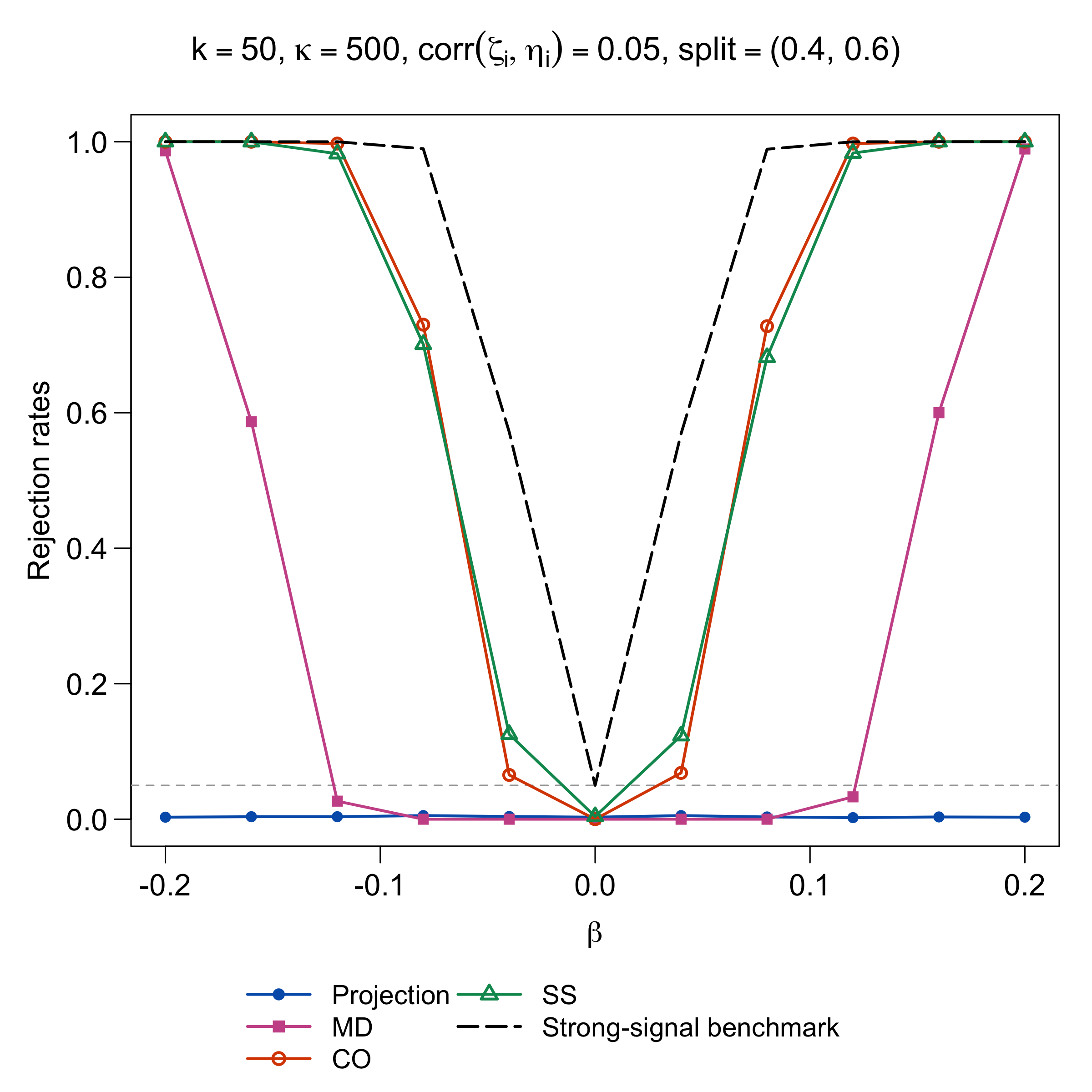}
\end{subfigure}

\caption{Rejection rates of robust tests under a fixed null $\beta_0=0$}
\medskip

 \begin{minipage}{0.98\textwidth}
        \scriptsize
        The nominal significance level of $5\%$ is indicated by a horizontal gray dashed line. The sample size is set at $n=20000$. The number of instruments is $k$. The measure of identification strength $\kappa$ is as defined in~\eqref{eq:id_str_measure}. Treatment effect heterogeneity 
        is modelled by $\lVert \mu_{Y,n}^\perp \rVert/\lVert \mu_{X,n} \rVert=0.5$. The reduced-form errors $\zeta_i$ and $\eta_i$ each have unit unconditional variance, and their correlation $\text{Corr}(\zeta_i, \eta_i)$ is fixed in each plot. We use $3000$ replications, with $3000$ draws of $W_b^{(2)}$ for each SS test and $3000$ draws of $S_0^*(\eta^*)$ for each CO test. Both two-step tests (SS, CO) use the first-step level $\varepsilon_1=\alpha/n^{1/3}$. 
        
        The projection test is defined in Section \ref{sec:projection} and uses $\widehat{\mathcal{E}}_\alpha^B$, the box-shaped confidence set for $\eta$ in \eqref{eq:cs_eta_box} built from equal-tailed inversion of chi-squared quantiles. Similarly, CO uses $\widehat{\mathcal{E}}_{\varepsilon_1}^B$. MD uses the minimum distance statistic in \citet{andrews2016geometric} and the critical value $\chi_{k,1-\alpha}^2$, whose asymptotic validity is proven in Proposition~\ref{prop:am16}. It is weakly less conservative than the projection-based test that uses the Gaussian ellipsoid $\{\dot{\mu}: \lVert\widehat{\Sigma}_n(\beta_0)^{-1/2}(r_n(\beta_0)-\dot{\mu})\rVert^2\leq \chi_{2k,1-\alpha}^2\}$. All tests (projection, MD, SS, CO) use the estimated covariance matrix $\widehat{\Sigma}_n(\beta_0)$ in Proposition~\ref{prop:Sigma_hat} of Appendix~\ref{app:iv_Sigma_hat}. 

        The strong-signal benchmark $\text{Pr}(\lvert \mathcal{N}(\delta/2,1)\rvert>\mathcal{Z}_{1-\alpha/2})$, where $\delta =(\mu_n(\beta_0)'H\mu_n(\beta_0))/\lVert \Sigma_n(\beta_0)^{1/2}H\mu_n(\beta_0)\rVert$, is analytically computed. It is the UMP unbiased envelope under a strong signal \eqref{eq:strong_signal_tsls} and the limiting power of SS under \eqref{eq:tsls_vanishing_feature} and \eqref{eq:stronger_signal_tsls}. It is not the envelope under a weak signal. 
    \end{minipage}
    \label{fig:power_main}
\end{figure}

\paragraph{Simulation results.} Figure~\ref{fig:power_main} fixes $\gamma=0.5$, $\lVert \mu_{Y,n}^\perp \rVert/\lVert \mu_{X,n} \rVert=0.5$ and plots the power of the robust and computationally tractable tests when $\beta$ varies around a fixed null $\beta_0$, holding the distribution of the reduced-form errors $(\zeta_i,\eta_i)'$ fixed.\footnote{The alternative that varies the null value to be tested $\beta_0$ around a fixed $\beta$ in \citet{andrews2019optimal} is in \Cref{fig:power_fixedbeta} in Appendix~\ref{app:simulations}. As discussed by \citet{van2023power}, this alternative design is equivalent to keeping the variance-covariance matrix of $(u_i,\eta_i)'$ fixed along the power curve, where $u_i = \zeta_i-\eta_i\beta$ is the structural error under a homogeneous treatment effect, so that the degree of endogeneity $\text{corr}(u_i, \eta_i)$ is also fixed in each plot.} Under weak identification with $\kappa=2$, even with a small number of instruments $k=5$, both CO and SS are more powerful than projection and the minimum distance test at distant alternatives, and their powers cross each other under this DGP. When $k=5$ and the signal is strong, CO is uniformly more powerful than both competitors over the range of $\beta$ and SS is more powerful than them at values of $\beta$ closer to the null in this simulation DGP. When $k=50$, both competitors are much less powerful than SS and CO under both weak and strong identification, and SS is more powerful than CO at alternatives closer to the null. 

It is worth noting that, although \Cref{cor:co_validity_iv} only proves the CO test built from the ellipsoid-derived first-step nuisance set $\widehat{\mathcal{E}}_{\varepsilon_1}^E$ to be asymptotically valid, we use $\widehat{\mathcal{E}}_{\varepsilon_1}^B$ for CO and BB and $\widehat{\mathcal{E}}_{\alpha}^B$ for the projection-based test in all our simulations. $\widehat{\mathcal{E}}_{\varepsilon_1}^B$ often yields less conservative inference than $\widehat{\mathcal{E}}_{\varepsilon_1}^E$, as it makes use of the independence of the $m$ chi-squared random variables $Y_j\sim \chi_{m_j}^2(\eta_j)$ constituting  $S(\theta_0)$ in the reparameterized problem \eqref{eq:benchmark_gaussian_reparam}. Simulation results show that the projection-based test remains much less powerful relative to our proposals even if $\widehat{\mathcal{E}}_{\alpha}^B$ is used. 

Powers of the Berger-Boos score test in \eqref{eq:def_cval_bb} for $k=5$, the nonrobust TSLS-LM and Wald tests, and the infeasible tests that use the oracle $\Sigma_n(\beta_0)$ in \eqref{eq:def_Sigma_sim}, which has a closed form under the current simulation setup, are plotted in Figure~\ref{fig:power_app} of Appendix~\ref{app:simulations}.

\bibliographystyle{ecta}
\bibliography{bibliography}

\begin{thebibliography}{23}
\newcommand{\enquote}[1]{``#1''}
\expandafter\ifx\csname natexlab\endcsname\relax\def\natexlab#1{#1}\fi

\bibitem[\protect\citeauthoryear{Andrews, Marmer, and Yu}{Andrews et~al.}{2019}]{andrews2019optimal}
\textsc{Andrews, D. W.~K., V.~Marmer, and Z.~Yu} (2019): \enquote{On optimal inference in the linear IV model,} \emph{Quantitative Economics}, 10, 457--485.

\bibitem[\protect\citeauthoryear{Andrews}{Andrews}{2016}]{andrews2016conditional}
\textsc{Andrews, I.} (2016): \enquote{Conditional linear combination tests for weakly identified models,} \emph{Econometrica}, 84, 2155--2182.

\bibitem[\protect\citeauthoryear{Andrews and Mikusheva}{Andrews and Mikusheva}{2016}]{andrews2016geometric}
\textsc{Andrews, I. and A.~Mikusheva} (2016): \enquote{A geometric approach to nonlinear econometric models,} \emph{Econometrica}, 84, 1249--1264.

\bibitem[\protect\citeauthoryear{Bei and Navjeevan}{Bei and Navjeevan}{2026}]{bei2026inference}
\textsc{Bei, X. and M.~Navjeevan} (2026): \enquote{Inference under First-Order Degeneracy,} \emph{arXiv preprint arXiv:2602.07377}.

\bibitem[\protect\citeauthoryear{Berger and Boos}{Berger and Boos}{1994}]{berger1994p}
\textsc{Berger, R.~L. and D.~D. Boos} (1994): \enquote{P values maximized over a confidence set for the nuisance parameter,} \emph{Journal of the American Statistical Association}, 89, 1012--1016.

\bibitem[\protect\citeauthoryear{Chernozhukov, Demirer, Duflo, and Fern{\'a}ndez-Val}{Chernozhukov et~al.}{2025}]{chernozhukov2025fisher}
\textsc{Chernozhukov, V., M.~Demirer, E.~Duflo, and I.~Fern{\'a}ndez-Val} (2025): \enquote{Fisher--Schultz lecture: Generic machine learning inference on heterogeneous treatment effects in randomized experiments, with an application to immunization in India,} \emph{Econometrica}, 93, 1121--1164.

\bibitem[\protect\citeauthoryear{Dufour}{Dufour}{1997}]{dufour1997some}
\textsc{Dufour, J.-M.} (1997): \enquote{Some impossibility theorems in econometrics with applications to structural and dynamic models,} \emph{Econometrica: Journal of the Econometric Society}, 65, 1365--1387.

\bibitem[\protect\citeauthoryear{Evdokimov and Koles{\'a}r}{Evdokimov and Koles{\'a}r}{2018}]{evdokimov2018inference}
\textsc{Evdokimov, K.~S. and M.~Koles{\'a}r} (2018): \enquote{Inference in Instrumental Variables Analysis with Heterogeneous Treatment Effects,} \emph{Working paper}.

\bibitem[\protect\citeauthoryear{Hansen, Heaton, and Yaron}{Hansen et~al.}{1996}]{hansen1996finite}
\textsc{Hansen, L.~P., J.~Heaton, and A.~Yaron} (1996): \enquote{Finite-sample properties of some alternative GMM estimators,} \emph{Journal of Business \& Economic Statistics}, 14, 262--280.

\bibitem[\protect\citeauthoryear{Imbens and Angrist}{Imbens and Angrist}{1994}]{ImbensAngrist1994}
\textsc{Imbens, G.~W. and J.~D. Angrist} (1994): \enquote{Identification and Estimation of Local Average Treatment Effects,} \emph{Econometrica}, 62, 467--475.

\bibitem[\protect\citeauthoryear{Kleibergen}{Kleibergen}{2005}]{kleibergen2005testing}
\textsc{Kleibergen, F.} (2005): \enquote{Testing parameters in GMM without assuming that they are identified,} \emph{Econometrica}, 73, 1103--1123.

\bibitem[\protect\citeauthoryear{Kleibergen and Zhan}{Kleibergen and Zhan}{2025}]{kleibergen2025double}
\textsc{Kleibergen, F. and Z.~Zhan} (2025): \enquote{Double robust inference for continuous updating GMM,} \emph{Quantitative Economics}, 16, 295--327.

\bibitem[\protect\citeauthoryear{Koles{\'a}r}{Koles{\'a}r}{2013}]{kolesar2013estimation}
\textsc{Koles{\'a}r, M.} (2013): \enquote{{Estimation in an Instrumental Variables Model With Treatment Effect Heterogeneity},} Working Papers 2013-2, Princeton University. Economics Department.

\bibitem[\protect\citeauthoryear{Koles{\'a}r and Plagborg-M{\o}ller}{Koles{\'a}r and Plagborg-M{\o}ller}{2025}]{kolesar2025dynamic}
\textsc{Koles{\'a}r, M. and M.~Plagborg-M{\o}ller} (2025): \enquote{Dynamic causal effects in a nonlinear world: the good, the bad, and the ugly,} \emph{Journal of Business \& Economic Statistics}, 43, 737--754.

\bibitem[\protect\citeauthoryear{Lee}{Lee}{2018}]{lee2018consistent}
\textsc{Lee, S.} (2018): \enquote{A consistent variance estimator for 2SLS when instruments identify different LATEs,} \emph{Journal of Business \& Economic Statistics}, 36, 400--410.

\bibitem[\protect\citeauthoryear{Mikusheva and Sun}{Mikusheva and Sun}{2022}]{mikusheva2022inference}
\textsc{Mikusheva, A. and L.~Sun} (2022): \enquote{Inference with many weak instruments,} \emph{The Review of Economic Studies}, 89, 2663--2686.

\bibitem[\protect\citeauthoryear{Montiel~Olea and Pflueger}{Montiel~Olea and Pflueger}{2013}]{olea2013robust}
\textsc{Montiel~Olea, J.~L. and C.~Pflueger} (2013): \enquote{A robust test for weak instruments,} \emph{Journal of Business \& Economic Statistics}, 31, 358--369.

\bibitem[\protect\citeauthoryear{Moreira}{Moreira}{2003}]{moreira2003conditional}
\textsc{Moreira, M.~J.} (2003): \enquote{A conditional likelihood ratio test for structural models,} \emph{Econometrica}, 71, 1027--1048.

\bibitem[\protect\citeauthoryear{M{\"u}ller}{M{\"u}ller}{2011}]{muller2011efficient}
\textsc{M{\"u}ller, U.~K.} (2011): \enquote{Efficient tests under a weak convergence assumption,} \emph{Econometrica}, 79, 395--435.

\bibitem[\protect\citeauthoryear{Romano, Shaikh, and Wolf}{Romano et~al.}{2014}]{romano2014practical}
\textsc{Romano, J.~P., A.~M. Shaikh, and M.~Wolf} (2014): \enquote{A practical two-step method for testing moment inequalities,} \emph{Econometrica}, 82, 1979--2002.

\bibitem[\protect\citeauthoryear{Staiger and Stock}{Staiger and Stock}{1997}]{StaigerStock97}
\textsc{Staiger, D. and J.~H. Stock} (1997): \enquote{Instrumental Variables Regression with Weak Instruments,} \emph{Econometrica}, 65, 557--586.

\bibitem[\protect\citeauthoryear{Stock and Wright}{Stock and Wright}{2000}]{stock2000gmm}
\textsc{Stock, J.~H. and J.~H. Wright} (2000): \enquote{GMM with weak identification,} \emph{Econometrica}, 68, 1055--1096.

\bibitem[\protect\citeauthoryear{Van~de Sijpe and Windmeijer}{Van~de Sijpe and Windmeijer}{2023}]{van2023power}
\textsc{Van~de Sijpe, N. and F.~Windmeijer} (2023): \enquote{On the power of the conditional likelihood ratio and related tests for weak-instrument robust inference,} \emph{Journal of Econometrics}, 235, 82--104.

\end{thebibliography}

\newpage
\appendix

\section{Causal identification by TSLS}
\label{app:tsls_causal}

\subsection{Estimands other than TSLS}
\label{app:other_estimands}

The CU-GMM estimand $\beta_{CU2}$ uses the moments before residualization 
\begin{align*}
    (\beta_{CU2},\alpha')' &:= \argmin_{b\in \mathbb{R}, a\in \mathbb{R}^l} E\left[(\mathcal{Y}_i-\mathcal{X}_ib-W_i'a)R_i\right]'V_{g2}(b,a)^{+}E\left[(\mathcal{Y}_i-\mathcal{X}_ib-W_i'a)R_i\right]
\end{align*}
where $V_{g2}(b,a):=\text{Var}((\mathcal{Y}_i-\mathcal{X}_ib-W_i'a)R_i)$. $\beta_{CU}\neq \beta_{CU2}$ in general. 

The LIML estimand, using the weight matrix $V_{g,hom}(b)^{+}$
where $V_{g,hom}(b):=\text{Var}(\zeta_i-\eta_i b)\Sigma_Z$, is 
\begin{align*}
    \beta_{LIML} &:= \argmin_{b\in \mathbb{R}} E\left[(Y_i-X_ib)Z_i\right]'V_{g,hom}(b)^{+}E\left[(Y_i-X_ib)Z_i\right]. 
\end{align*}
Under \eqref{eq:iv_linear}, it equals $\beta_{LIML2}$ defined by 
\begin{align*}
    (\beta_{LIML2},\alpha')' &:= \argmin_{b\in \mathbb{R}, a\in \mathbb{R}^l} E\left[(\mathcal{Y}_i-\mathcal{X}_ib-W_i'a)R_i\right]'V_{g2,hom}(b)^{+}E\left[(\mathcal{Y}_i-\mathcal{X}_ib-W_i'a)R_i\right]
\end{align*}
where $V_{g2,hom}(b):=\text{Var}(\zeta_i-\eta_i b)E[R_iR_i']$.

\subsection{General causal identification result for TSLS}
\label{app:tsls_causal_threorem}

\begin{proposition}[Causal identification by TSLS]
\label{prop:tsls_id_general}
Suppose the observations
$\mathcal D_{in}=(\mathcal Y_{in},\mathcal X_{in},
\mathcal Z_{in}',W_{in}')'$, $i=1,\ldots,n$, are i.i.d. within
each row $n$. Assume \eqref{eq:iv_model}, \eqref{eq:iv_ra}, \eqref{eq:iv_linear} and the following:

 \begin{enumerate}
            \item[(i)] (Relevance) 
            $\pi_n'\Sigma_Z \pi_n > 0$, where $\pi_n$ is as defined in~\eqref{eq:iv_reduced_form};
            \item[(ii)] (Monotonicity) 
            $E[Z_i'\pi_n \mid \mathcal{X}_i=x, W_i,U_i]$ is almost surely monotone increasing in $x$, where $Z_i$ is the population regression residual of $\mathcal{Z}_i$ and equals $\mathcal{Z}_i-E[\mathcal{Z}_i\mid W_i]$ by \eqref{eq:iv_linear};
            \item[(iii)] (Regularity) 
            \begin{enumerate}
                \item[(a)] (Existence of second moments) $\sup_n E_n[\lVert \mathcal{D}_{in}\rVert^{2}]<\infty$;
                \item[(b)] (Integrability of marginal responses) The response 
                function 
                $\psi(\cdot,W_i,U_i)$ is absolutely continuous on each compact subinterval of the closed convex hull of the conditional support for $\mathcal{X}_i \mid (W_i',U_i')'$, and there exists some $x_0(W_i,U_i)$ in the convex hull such that 
                \begin{align*}
                    E\left[\left| Z_i'\pi_n \int_{x_0(W_i,U_i)}^{\mathcal{X}_i} \lvert \partial_x \psi(x,W_i,U_i)\rvert dx\right| \right]<\infty.
                \end{align*}
            \end{enumerate}
        \end{enumerate}
 Then the TSLS estimand $\beta$ defined in \eqref{eq:def_tsls_estimand} satisfies  
    \begin{align*}
        \beta \equiv \frac{\pi_{Y,n}'\Sigma_Z \pi_n}{\pi_n'\Sigma_Z \pi_n} = E \left[\int \omega(x,W_i,U_i)\cdot \partial_x \psi(x,W_i,U_i) dx\right]
    \end{align*}
    where 
    \begin{align*}
        \partial_x \psi(x,W_i,U_i) = \frac{\partial}{\partial x} E[\mathcal{Y}_i(x)|W_i,U_i],
    \end{align*}
    defined for almost every $x$ in the closed convex hull of the conditional support for $\mathcal{X}_i\mid (W_i',U_i')'$, 
    is the mean marginal causal effect of $\mathcal{X}_i$ conditional on $(W_i', U_i')'$, and the corresponding weight function $\omega(x,W_i,U_i)$
    satisfies
    \begin{align*}
        \omega(x,W_i,U_i) =       \frac{E[(Z_i'\pi_n)\mathbf{1}[\mathcal{X}_i\geq x]\mid W_i,U_i]}{\pi_n'\Sigma_Z \pi_n}
        \geq 0 \text{ a.s. for all } x, E\left[\int \omega(x,W_i,U_i)dx\right]   = 1. 
    \end{align*}    
   \end{proposition} 

\begin{proof}[Proof of Proposition~\ref{prop:tsls_id_general}]
Let $C_i=(W_i',U_i')'$ and let $N_\omega (x,C_i)=E[(Z_i'\pi_n)\mathbf{1}[\mathcal{X}_i\geq x]\mid C_i]$ denote the numerator of $\omega(x,C_i)$. With $m(x)= E[Z_i'\pi_n \mid \mathcal{X}_i=x, C_i]$, 
\begin{align*}
    N_\omega(x,C_i) = E[m(\mathcal{X}_i)\mathbf{1}[\mathcal{X}_i\geq x]\mid C_i] = \text{Cov}(m(\mathcal{X}_i), \mathbf{1}[\mathcal{X}_i\geq x]\mid C_i) \geq 0, 
\end{align*}
where the first equality follows from the law of iterated expectations, the second equality follows from $E[m(\mathcal{X}_i)\mid C_i]=E[Z_i'\pi_n\mid C_i]=0$ by \eqref{eq:iv_ra} and \eqref{eq:iv_linear}, and the inequality follows from (ii). 

Let $B_i(x)=\mathbf{1}[\mathcal{X}_i\geq x]-\mathbf{1}[0\geq x]$ so that $\mathcal{X}_i=\int B_i(x)dx$. By Cauchy-Schwarz and (iii)(a), $E[\int \lvert (Z_i'\pi_n)B_i(x)\rvert dx]=E[\lvert (Z_i'\pi_n)\mathcal{X}_i\rvert]<\infty$. Fubini's theorem and $E[Z_i'\pi_n\mid C_i]=0$, which results from \eqref{eq:iv_ra} and $\eqref{eq:iv_linear}$, therefore give
\begin{align*}       E[(Z_i'\pi_n)\mathcal{X}_i] 
        &= E\left[\int N_{\omega}(x, C_i) dx\right]. 
\end{align*}
And since $E[(Z_i'\pi_n)\mathcal{X}_i]=\pi_n'\Sigma_Z\pi_n$ by the definition of $\pi_n$ in \eqref{eq:iv_reduced_form}, 
    \begin{align*}
        E\left[\int \omega(x,W_i,U_i)dx\right]   = E\left[\int \frac{N_\omega(x,C_i)dx}{\pi_n'\Sigma_Z\pi_n}\right] = 1.
    \end{align*}
Meanwhile, absolute continuity and integrability imposed in (iii)(b) imply 
    \begin{align*}
        \psi(\mathcal{X}_i,C_i)-\psi(x_0(C_i),C_i) = \int\partial_x\psi(x,C_i)(\mathbf{1}[\mathcal{X}_i\geq x]-\mathbf{1}[x_0(C_i)\geq x]) dx
    \end{align*}
    for almost every $C_i$. Multiplying both sides by $Z_i'\pi_n$ and taking expectations yield 
    \begin{align*}       E[(Z_i'\pi_n)\mathcal{Y}_i] = E\left[\int \partial_x\psi(x,C_i)N_\omega(x,C_i)dx\right],
    \end{align*}
    again by Fubini's theorem and $E[Z_i'\pi_n\mid C_i]=0$. 
    
    The expression for $\beta$ then follows from 
    \begin{align*}
        \beta = \frac{E[(Z_i'\pi_n)\mathcal{Y}_i]}{E[(Z_i'\pi_n)\mathcal{X}_i]} = E\left[\int \partial_x\psi(x,C_i)\frac{N_\omega(x,C_i)}{\pi_n'\Sigma_Z\pi_n}dx\right] = E\left[\int \partial_x\psi(x,C_i) \omega(x,C_i) dx\right]. 
    \end{align*}
\end{proof}

\begin{proof}[Proof of Proposition~\ref{prop:tsls_id_late}]
    The proof is essentially the same as that for the general claim in Proposition~\ref{prop:tsls_id_general}. Fix $W_i=w$ and let $p_j=p(w,z_{jw})$, $m_j=E[\mathcal{Y}_i\mid \mathcal{Z}_i=z_{jw},W_i=w]=E[\mathcal{Y}_i(\mathcal{X}_i(z_{jw}))\mid W_i=w]$, with the second equality following from \eqref{eq:iv_model} and \eqref{eq:iv_ra}. Also let $C_{j}=\left\{\mathcal{X}_i(z_{jw})>\mathcal{X}_i(z_{(j-1)w})\right\}$, so that $\Delta_p(w,z_{jw})=p_j-p_{j-1}=\Prob(C_{j}\mid W_i=w)$. By binary treatment $\mathcal{X}_i\in \left\{0,1\right\}$ and the monotonicity assumption (ii), the individual outcome contrast across the two adjacent instrument values $z_{(j-1)w}$ and $z_{jw}$ equals $\mathbf{1}_{C_j}(\mathcal{Y}_i(1)-\mathcal{Y}_i(0))$. Taking expectations conditional on $W_i=w$ gives $m_j-m_{j-1}=\Delta_p(w,z_{jw})\text{LATE}(j,w)$ when $\Delta_p(w,z_{jw})>0$ and $m_j-m_{j-1}=0$ if $\Delta_p(w,z_{jw})=0$. Since 
    \begin{align*}
        E[\mathcal{Y}_i\mid \mathcal{Z}_i,W_i=w] &= m_1 + \sum\nolimits_{j=2}^{J_w} (m_j-m_{j-1})\mathbf{1}[\mathcal{Z}_i\in \left\{z_{jw},\dotsc,z_{J_w w}\right\}], 
    \end{align*}
    multiplying both sides by $Z_i'\pi_n$ and taking expectations conditional on $W_i=w$ gives 
    \begin{align*}
        E[(Z_i'\pi_n)\mathcal{Y}_i\mid W_i=w] = \sum\nolimits_{j=2}^{J_w} (m_j-m_{j-1})\overline{\Delta}_p(w,z_{jw}),
    \end{align*}
    as $E[(Z_i'\pi_n)m_1\mid W_i=w]=m_1E[(Z_i'\pi_n)\mid W_i=w]=m_1\cdot 0 =0$ by \eqref{eq:iv_linear}. By analogy, 
    \begin{align*}
        E[(Z_i'\pi_n)\mathcal{X}_i\mid W_i=w] = \sum\nolimits_{j=2}^{J_w} (p_j-p_{j-1})\overline{\Delta}_p(w,z_{jw}). 
    \end{align*}
    Further averaging over $W_i$ and taking the TSLS ratio 
    \begin{align*}
        \beta = \frac{E[(Z_i'\pi_n)\mathcal{Y}_i]}{E[(Z_i'\pi_n)\mathcal{X}_i]}
    \end{align*}
    yields the expression for $\beta$. In particular, each $\omega_{jw}\geq 0$ by (ii), and they sum to $1$ given that their numerators sum to their shared denominator $E[(Z_i'\pi_n)\mathcal{X}_i]=\pi_n'\Sigma_Z\pi_n$ based on the definition of $\pi_n$ in \eqref{eq:iv_reduced_form}. 
\end{proof}

\section{Nonrobust tests for TSLS inference}
\label{app:nonrobust_tests}

\subsection{Tests robust to treatment effect heterogeneity but not weak identification}
\label{app:tsls_trinity}
\label{app:tsls_wald}
\label{app:tsls_lm}
\label{app:tsls_lr}

Impose Assumption~\ref{assump:clt_split} from now on, so that the full-/split-sample CLTs in \eqref{eq:clt_full} and \eqref{eq:clt_split} and the consistency condition on the covariance estimator $\widehat{\Sigma}_n(\beta_0)$ all hold. Following the notation in Section~\ref{sec:setup} and letting $\Sigma_{n,XX}$ denote the lower-right $k\times k$ block of $\Sigma_{n}(\beta_0)$ that is independent of $\beta_0$, define the following conditions: 
\begin{align}    
    \text{(Strong identification in TSLS) }\quad &\frac{\lVert\mu_{X,n}\rVert^2}{\lambda_{\max}(\Sigma_{n,XX})} \to \infty\label{eq:strong_iv}\\    
    \text{(Strong signal in TSLS) }\quad &\frac{\left\lVert \Sigma_n(\beta_0)^{1/2}(
        \mu_{X,n}',
        \mu_{e,n}(\beta_0)')'\right\rVert}{\left\lVert \Sigma_n(\beta_0)^{1/2}H\Sigma_n(\beta_0)^{1/2}\right\rVert_F} \to \infty\label{eq:strong_signal_tsls} 
\end{align}

If we further make the standard assumptions that $\Sigma_{n,XX}\to \Sigma_{XX}\succ 0$, $\Sigma_{Z,n}\to \Sigma_Z\succ 0$, then the strong identification condition~\eqref{eq:strong_iv} is equivalent to $\lVert \sqrt{n}\pi_n\rVert\to \infty$, satisfied by the classic setting with a fixed first-stage coefficient $\pi_n=\pi\neq 0_k$. Similarly, if we assume further that $\Sigma_{n}(\beta_0)\to \Sigma(\beta_0)\succ 0$ and $\Sigma_{Z,n}\to \Sigma_Z\succ 0$, then the strong signal condition~\eqref{eq:strong_signal_tsls} is equivalent to $\sqrt{n}(\lVert \pi_n\rVert+ \lVert \pi_{Y,n}-\pi_n\beta_0\rVert)\to \infty$; under a homogeneous treatment effect $\pi_{Y,n}=\pi_n\beta$ and bounded alternatives $\beta-\beta_0=O(1)$, ~\eqref{eq:strong_signal_tsls} is also implied by $\lVert \sqrt{n}\pi_n\rVert\to \infty$. The strong-identification condition~\eqref{eq:strong_iv} implies the strong-signal  condition~\eqref{eq:strong_signal_tsls} as long as $\Sigma_n(\beta_0)\to \Sigma(\beta_0)\succ 0$. 

The TSLS-Wald test defined below has the correct asymptotic size under both a strong signal~\eqref{eq:strong_signal_tsls} and strong identification~\eqref{eq:strong_iv}, while the TSLS-LM and LR tests have the correct asymptotic size under a strong signal~\eqref{eq:strong_signal_tsls}. 

\subsubsection*{Misspecification-robust TSLS-Wald test}

The test is asymptotically equivalent to the UJIVE-Wald test in \citet{evdokimov2018inference} under strong identification and our set-up with a fixed number of random instruments.  

Let $r_{Y,n} := [(\mathbf{Z}'\mathbf{Z})^+]^{1/2}\mathbf{Z}'\mathbf{Y}$, $r_{X,n} := [(\mathbf{Z}'\mathbf{Z})^+]^{1/2}\mathbf{Z}'\mathbf{X}$ and 
\begin{align*}
    \widehat{\beta}_n =\frac{r_{Y,n}'r_{X,n}}{r_{X,n}'r_{X,n}}, \quad 
    \widehat{\text{Var}}_n(\widehat{\beta}_n) = \frac{4r_n(\widehat{\beta}_n)'H\widehat{\Sigma}_n(\widehat{\beta}_n)Hr_n(\widehat{\beta}_n)}{(r_{X,n}'r_{X,n})^2}. 
\end{align*}
Reject $H_0: \beta=\beta_0$ if and only if 
\begin{align*}
   \text{Wald}_\beta(\beta_0):=\frac{(\widehat{\beta}_n-\beta_0)^2}{\widehat{\text{Var}}_n(\widehat{\beta}_n)} = \frac{(r_n(\beta_0)'Hr_n(\beta_0))^2}{4\lVert \widehat{\Sigma}_n(\widehat{\beta}_n)^{1/2}Hr_n(\widehat{\beta}_n)\rVert^2} > \chi_{1,1-\alpha}^2. 
\end{align*}

The test is valid under both a strong signal~\eqref{eq:strong_signal_tsls} and strong identification~\eqref{eq:strong_iv} because, under these conditions, 
\begin{align*}
    &\frac{r_n(\beta_0)'Hr_n(\beta_0)}{\left(4\lVert\Sigma_n(\beta_0)^{1/2}H\mu_n(\beta_0)\rVert^2+2\text{tr}\left(\Sigma_n(\beta_0)H\Sigma_n(\beta_0)H\right)\right)^{1/2}}\\
    \overset{d}{\to} &\mathcal{N}\left( \lim_{n\to\infty} \frac{\mu_n(\beta_0)'H\mu_n(\beta_0)}{\left(4\lVert\Sigma_n(\beta_0)^{1/2}H\mu_n(\beta_0)\rVert^2+2\text{tr}\left(\Sigma_n(\beta_0)H\Sigma_n(\beta_0)H\right)\right)^{1/2}}, 1\right),\\
    &\frac{4\lVert \widehat{\Sigma}_n(\widehat{\beta}_n)^{1/2}Hr_n(\widehat{\beta}_n)\rVert^2}{4\lVert\Sigma_n(\beta_0)^{1/2}H\mu_n(\beta_0)\rVert^2+2\text{tr}\left(\Sigma_n(\beta_0)H\Sigma_n(\beta_0)H\right)} \overset{p}{\to} 1. 
\end{align*}

\subsubsection*{Misspecification-robust TSLS-LM test}

A misspecification-robust TSLS-LM test rejects $H_0: \beta=\beta_0$ if and only if 
\begin{align*}
   \frac{(r_n(\beta_0)'Hr_n(\beta_0))^2}{4\lVert \widehat{\Sigma}_n(\beta_0)^{1/2}Hr_n(\beta_0)\rVert^2} > \chi_{1,1-\alpha}^2.
\end{align*}
Under our set-up with a fixed number of random instruments, it is equivalent to a version of UJIVE-LM that remains valid under weak identification only if the number of instruments diverges $k\to\infty$. 

Centering the score, i.e., defining the test statistic as 
\begin{align*}
   \text{LM}(\beta_0):= \frac{(r_n(\beta_0)'Hr_n(\beta_0)-\text{tr}(\widehat{\Sigma}_n(\beta_0)H))^2}{4\lVert \widehat{\Sigma}_n(\beta_0)^{1/2}Hr_n(\beta_0)\rVert^2}
\end{align*}
changes its asymptotic distribution under weak identification only, after which the critical value $\chi_{1,1-\alpha}^2$ remains invalid. We center the statistics in our simulations. 

\subsubsection*{Misspecification-robust LR test} 
Again let $r_{Y,n} := [(\mathbf{Z}'\mathbf{Z})^+]^{1/2}\mathbf{Z}'\mathbf{Y}$, $r_{X,n} := [(\mathbf{Z}'\mathbf{Z})^+]^{1/2}\mathbf{Z}'\mathbf{X}$. 
The asymptotic variance of $(r_{Y,n}',r_{X,n}')'$ is consistently estimated by $\widehat{\Omega}_n=\widehat{\Sigma}_n(0)$. 
The LR statistic for \eqref{eq:def_tsls_estimand} is defined by $LR(\beta_0) = 2\left(\sup\nolimits_b L^*(b) - L^*(\beta_0)\right)$ where 
\begin{align}
\label{eq:iv_lr}
     &L^*(b) = \sup\limits_{\mu_Y, \mu_X} L(\mu_Y, \mu_X) \quad \text{s.t. } (\mu_Y - b\mu_X)'\mu_X = 0, \quad \mu_X\neq 0_k
\end{align}
with
\begin{align*}
    L(\mu_Y, \mu_X) = - \frac{1}{2}\begin{pmatrix}
        r_{Y,n}-\mu_{Y}\\
        r_{X,n}-\mu_{X}
    \end{pmatrix}'\widehat{\Omega}_n^{-1}\begin{pmatrix}
        r_{Y,n}-\mu_{Y}\\
        r_{X,n}-\mu_{X}
    \end{pmatrix}. 
\end{align*}

Let $\bar{\mu}_Y, \bar{\mu}_X$ denote the solution to $\sup\nolimits_{\mu_Y, \mu_X} L(\mu_Y, \mu_X)$, and let $\beta^*$ maximize $L^*(b)$. Then $\sup\nolimits_{b} L^*(b)=L(\bar{\mu}_Y, \bar{\mu}_X)$: let $\mu_Y^*(b), \mu_X^*(b)$ denote a solution to \eqref{eq:iv_lr} for a given $b$. Then, by definition of $\bar{\mu}_Y, \bar{\mu}_X$, $L(\mu_Y^*(\beta^*), \mu_X^*(\beta^*))\leq L(\bar{\mu}_Y, \bar{\mu}_X)$. But also, by definition of $\beta^*$, $L(\mu_Y^*(\beta^*), \mu_X^*(\beta^*))\geq 
    L(\mu_Y^*(\bar{\beta}), \mu_X^*(\bar{\beta}))
    \geq L(\bar{\mu}_Y, \bar{\mu}_X)$ where $\bar{\beta}\equiv \frac{\bar{\mu}_Y'\bar{\mu}_X}{\bar{\mu}_X'\bar{\mu}_X}$. But $(\bar{\mu}_Y', \bar{\mu}_X')'=(r_{Y,n}', r_{X,n}')'$. 
    It follows that 
\begin{align*}
    LR(\beta_0) &= \inf\nolimits_{\mu_Y,\mu_X}\left\lVert \widehat{\Omega}_n^{-1/2}\begin{pmatrix}
        r_{Y,n}-\mu_Y\\
        r_{X,n}-\mu_X
    \end{pmatrix}\right\rVert^2 \text{ s.t. } (\mu_Y - \beta_0\mu_X)'\mu_X = 0, \quad \mu_X\neq 0_k\\
    &= \inf\nolimits_{\mu'H\mu=0, \mu_{(k+1):(2k)}\neq 0_k}\left\lVert \widehat{\Sigma}_n(\beta_0)^{-1/2}(
        r_n(\beta_0)-\mu)\right\rVert^2 
\end{align*}
Under a strong signal \eqref{eq:strong_signal}, a valid level-$\alpha$ critical value is $\chi_{1,1-\alpha}^2$. As expected, when $k \geq 2$,
the closure of the null under relevance $\mu_X\neq 0_k$ is the quadratic null $\mu'H\mu=0$, so that $LR(\beta_0)$ is asymptotically equivalent to the LR test statistic for the quadratic limit problem in \eqref{eq:benchmark}, namely, 
\begin{align*}
    LR_\theta(\beta_0) &:= \max\nolimits_{\dot{\mu}} \left(-\lVert \Sigma^{-1/2}(r-\dot{\mu})\rVert^2\right) -  \max\nolimits_{\dot{\mu}'H\dot{\mu}=0} \left(-\lVert \Sigma^{-1/2}(r-\dot{\mu})\rVert^2\right)\\
    &= \min\nolimits_{\dot{\mu}'H\dot{\mu}=0}\lVert \Sigma^{-1/2}(r-\dot{\mu})\rVert^2
\end{align*}
when $\mu, r, \Sigma$ are replaced by $\mu_n(\beta_0), r_n(\beta_0), \widehat{\Sigma}_n(\beta_0)$. 

\subsection{Tests robust to weak identification but not treatment effect heterogeneity}
\label{app:nonrobust_hette}
\label{app:qclr}
\label{app:ar}

The tests below are asymptotically valid under arbitrary identification strength \emph{and} 
\begin{align}
\text{(Proportionality of reduced-form coefficients)} \quad &\pi_{Y,n}=b \pi_n \text{ for some } b\in \mathbb{R}
\end{align}
which is generally violated under heterogeneous treatment effects when $k\geq 2$, i.e., there is more than one instrument. 

\subsubsection*{Quasi-CLR test}

This is the heteroskedasticity-robust quasi-CLR test proposed by Kleibergen (2005), as presented in I. Andrews (2016). It is asymptotically valid when \eqref{eq:gmm_mmt_cond_null} holds, e.g., under a homogeneous treatment effect. 

Let 
\begin{align*}
    S_n(\beta_0) &= g_n(\beta_0)'g_n(\beta_0),\\
    K_n(\beta_0) &= g_n(\beta_0)'D_n(\beta_0)\cdot \left(D_n(\beta_0)'D_n(\beta_0)\right)^{-1}\cdot D_n(\beta_0)'g_n(\beta_0),\\
    FS_n(\beta_0) &= D_n(\beta_0)'\cdot \widehat{\Sigma}_D(\beta_0)^{-1}\cdot D_n(\beta_0)
\end{align*}
where 
\begin{align*}
    g_n(\beta_0) &= \widehat{\Omega}_{ff}^{-1/2}\cdot \frac{1}{\sqrt{n}}\mathbf{Z}'\mathbf{e}(\beta_0),\quad \mathbf{e}_i(\beta_0)=\mathbf{Y}_i-\mathbf{X}_i\beta_0\\
    D_n(\beta_0) &= \widehat{\Omega}_{ff}^{-1/2}\cdot \left(\frac{1}{\sqrt{n}}\mathbf{Z}'\mathbf{X} - \widehat{\Omega}_{\beta f}(\beta_0)\widehat{\Omega}_{ff}(\beta_0)^{-1}\cdot \frac{1}{\sqrt{n}}\mathbf{Z}'\mathbf{e}(\beta_0)\right)\\
    \widehat{\Omega}_{ff}(\beta_0) &= \frac{1}{n} \sum_{i=1}^n \mathbf{e}_i(\beta_0)^2 \mathbf{Z}_i\mathbf{Z}_i'\to_p \Omega_{ff}(\beta_0) := E[e_i(\beta_0)^2 Z_iZ_i'], \quad e_i(\beta_0)=Y_i-X_i\beta_0\\
    \widehat{\Omega}_{\beta f}(\beta_0) &= \frac{1}{n} \sum_{i=1}^n \mathbf{e}_i(\beta_0)\widehat{\eta}_i \mathbf{Z}_i\mathbf{Z}_i'\to_p \Omega_{\beta f}(\beta_0):=E[e_i(\beta_0)\eta_i Z_iZ_i']\\
    \widehat{\Omega}_{\beta\beta} &= \frac{1}{n} \sum_{i=1}^n \widehat{\eta}_i^2 \mathbf{Z}_i\mathbf{Z}_i'\to_p \Omega_{\beta\beta}:=E[\eta_i^2 Z_iZ_i']\\
     \widehat{\Sigma}(\beta_0) &= \begin{pmatrix}
         I_k & 0_k\\
         0_k & \widehat{\Sigma}_{D}(\beta_0)
     \end{pmatrix},\\
     \widehat{\Sigma}_{D}(\beta_0) &= \widehat{\Omega}_{ff}^{-1/2}(\beta_0) \left(\widehat{\Omega}_{\beta\beta}-\widehat{\Omega}_{\beta f}(\beta_0)\widehat{\Omega}_{ff}(\beta_0)^{-1} \widehat{\Omega}_{\beta f}(\beta_0)'\right)\widehat{\Omega}_{ff}^{-1/2}(\beta_0). 
\end{align*}
Note that the current quasi-CLR test is valid under $\pi_Y=\pi\beta_0$ by the asymptotic result 
\begin{align*}
    \begin{pmatrix}
        g_n(\beta_0)\\
        D_n(\beta_0) 
    \end{pmatrix} - \begin{pmatrix}
        \mu_{gn}(\beta_0)\\
        \mu_{\nabla n}(\beta_0)
    \end{pmatrix} \to_{d} \mathcal{N}\left(
        0_{2k}, \Sigma(\beta_0)\right),
\end{align*}
where 
\begin{align*}
 \Sigma(\beta_0) &:= \begin{pmatrix}
         I_k & 0_k\\
         0_k & \Sigma_{D}(\beta_0)
     \end{pmatrix},\\ 
     \Sigma_{D}(\beta_0) &:= \Omega_{ff}^{-1/2}(\beta_0) \left(\Omega_{\beta\beta}-\Omega_{\beta f}(\beta_0)\Omega_{ff}(\beta_0)^{-1} \Omega_{\beta f}(\beta_0)'\right)\Omega_{ff}^{-1/2}(\beta_0),\\
\begin{pmatrix}
        \mu_{gn}(\beta_0)\\
        \mu_{\nabla n}(\beta_0) 
    \end{pmatrix} &:= \begin{pmatrix}
        \Omega_{ff}^{-1/2}(\beta_0)\Sigma_Z\cdot \sqrt{n}(\pi_{Y,n}-\beta_0\pi_n)\\
        \Omega_{ff}^{-1/2}(\beta_0) \left(\Sigma_Z \sqrt{n}\pi_n - \Omega_{\beta f}(\beta_0)\Omega_{ff}(\beta_0)^{-1}\Sigma_Z\cdot \sqrt{n}(\pi_{Y,n}-\pi_n\beta_0)\right) 
    \end{pmatrix},
\end{align*}
with $\Sigma_Z:= E[Z_iZ_i']$ as before. The stated convergence holds only when the limits of $\mu_{gn}(\beta_0)$ and $\mu_{\nabla n}(\beta_0)$ are both finite. Hence, we focus on comparing its performance with that of the other tests only when identification is weak.

Reject $H_0:\beta=\beta_0$ if and only if $CLR(\beta_0) > c_\alpha^{CLR}(\beta_0)$ where 
\begin{align*}
CLR(\beta_0)
    &= \frac{1}{2}\Bigl[S_n(\beta_0)-FS_n(\beta_0)\\
    &\qquad{}+\sqrt{
        \bigl(S_n(\beta_0)-FS_n(\beta_0)\bigr)^2
        +4K_n(\beta_0)FS_n(\beta_0)
    }\Bigr],\\[4pt]
c_\alpha^{CLR}(\beta_0)
    &= Q_{1-\alpha}\!\biggl(
        \frac{1}{2}\Bigl[
        \Delta_{K0}+\Delta_{J0}-FS_n(\beta_0)\\
    &\qquad\qquad\quad{}+\sqrt{
        \bigl(\Delta_{K0}+\Delta_{J0}-FS_n(\beta_0)\bigr)^2
        +4\Delta_{K0}FS_n(\beta_0)
    }\Bigr]
    \,\Bigm|\,FS_n(\beta_0),H_0\biggr),\\[4pt]
    &\Delta_{K0}\sim\chi_1^2,\quad
    \Delta_{J0}\sim\chi_{k-1}^2,\quad
    \Delta_{K0}\perp\Delta_{J0}.
\end{align*}
As discussed in \Cref{rem:ss_nuisance_feature}, $FS_n(\beta_0)$ can be considered a random nuisance feature $g(\mu,W_T)$ under the two-step framework introduced in \Cref{sec:proposal_summary}, with 
$W_T=(S_n(\beta_0)-K_n(\beta_0),K_n(\beta_0),\Sigma_D(\beta_0)^{-1/2}(D_n(\beta_0)-\mu_{\nabla n}(\beta_0)))$, whose components are distributed independently as $\chi_{k-1}^2$, $\chi_1^2$ and $\mathcal{N}(0_k,I_k)$ at each $n$ in the benchmark problem \eqref{eq:benchmark} under the null with Gaussianity. We display this characterization for clarity: 
\begin{align*}    
\text{(Nuisance feature in quasi-CLR)} \quad &g(\mu,W_T) = FS_n(\beta_0)=D_n(\beta_0)' \Sigma_D(\beta_0)^{-1}D_n(\beta_0).
\end{align*}
The CLC test proposed in \citet{andrews2016conditional} considers a more general random $g(\mu,W_T)=a(D_n(\beta_0))$. 

\subsubsection*{Anderson-Rubin test}

The generalized Anderson-Rubin test in Stock and Wright (2000) rejects $H_0: \beta=\beta_0$ if and only if $AR(\beta_0) := g_n(\beta_0)'g_n(\beta_0)>\chi_{k,1-\alpha}^2$.

\section{Asymptotic properties of the TSLS score}
\label{app:iv_asymptotics}
\label{app:iv_score_clt}
\label{app:iv_Sigma_hat}

\begin{proposition}[CLT for TSLS-IV]\label{prop:clt_full}
    Fix $b\in\mathbb R$. Suppose the following conditions hold for $\mathcal{D}_{in}=(\mathcal{Y}_{in}, \mathcal{X}_{in}, \mathcal{Z}_{in}', W_{in}')'$ with independence over $i$: 
    \begin{enumerate}
        \item[(i)] There exists some $\kappa>0$ such that $\sup_n E_n[\lVert \mathcal{D}_{in}\rVert^{4+\kappa}]<\infty$; 
        \item[(ii)] $\liminf_{n} \min\{\lambda_{\min}(E_n[W_{in}W_{in}']), \lambda_{\min}(\Sigma_{Z,n})\}>0$, with $\lambda_{\min}(\cdot)$ returning the minimum eigenvalue of its argument; 
        \item[(iii)] Let $\Sigma_n(b):=E_n[\phi_{in}(b)\phi_{in}(b)']$ where \begin{align*}
    \phi_{in}(b) = \begin{pmatrix}
        L_{\Sigma_{Z,n}^{1/2}}(Z_{in}Z_{in}'-\Sigma_{Z,n}) (\pi_{Y,n}-\pi_n b) + \Sigma_{Z,n}^{-1/2}Z_{in}(\zeta_{in}-b\eta_{in})\\
        L_{\Sigma_{Z,n}^{1/2}}(Z_{in}Z_{in}'-\Sigma_{Z,n}) \pi_n + \Sigma_{Z,n}^{-1/2}Z_{in}\eta_{in}
    \end{pmatrix}
\end{align*}
is the influence function, with $L_{\Sigma_{Z,n}^{1/2}}(Z_{in}Z_{in}'-\Sigma_{Z,n})$ defined as the derivative of $\Sigma_{Z,n}^{1/2}$ with respect to $\Sigma_{Z,n}$ at perturbation $Z_{in}Z_{in}'-\Sigma_{Z,n}$, i.e., the solution for $L$ in $\Sigma_{Z,n}^{1/2}L+L\Sigma_{Z,n}^{1/2}=Z_{in}Z_{in}'-\Sigma_{Z,n}$. Require 
$n^{\kappa/(4+\kappa)}\lambda_{\min}(\Sigma_n(b))\to \infty$. 
    \end{enumerate}   
    Then \eqref{eq:clt_full} holds with the stated definition for $\Sigma_n(b)$ in (iii).
\end{proposition}

\begin{proof}[Proof of Proposition \ref{prop:clt_full}]
    Suppress $b$ from $r_n(b)$, $\mu_n(b)$, $\phi_{in}(b)$, $\Sigma_n(b)$, and suppress $n$ from $Z_{in}$, $\zeta_{in}$, $\eta_{in}$, $\Sigma_{Z,n}$, $\widehat{\Sigma}_{Z,n}:=\mathbf{Z}'\mathbf{Z}/n$,  $\pi_{Y,n}$, $\pi_n$ for simplicity. Then, with $\pi_e:=\pi_Y-\pi b$ and $\varepsilon_i:=\zeta_i-\eta_i b$, 
    \begin{align*}
        r_n &= \mu_n + \begin{pmatrix}
            \left(\widehat{\Sigma}_Z^{1/2}-\Sigma_Z^{1/2}\right)\cdot \sqrt{n}\pi_e\\
             \left(\widehat{\Sigma}_Z^{1/2}-\Sigma_Z^{1/2}\right)\cdot \sqrt{n}\pi
        \end{pmatrix} + \begin{pmatrix}
            \widehat{\Sigma}_Z^{-1/2}\cdot \frac{1}{\sqrt{n}}\mathbf{Z}'\varepsilon\\
            \widehat{\Sigma}_Z^{-1/2}\cdot \frac{1}{\sqrt{n}}\mathbf{Z}'\eta
        \end{pmatrix} 
        = \mu_n+\frac{1}{\sqrt{n}}\sum_{i=1}^n \phi_{in} + O_p(n^{-1/2}), 
    \end{align*}
    where the second equality follows from 
    $\frac{1}{\sqrt{n}}\mathbf{Z}'\varepsilon=\frac{1}{\sqrt{n}}\sum_{i=1}^n Z_{i}\varepsilon_i+O_p(n^{-1/2})$, $\frac{1}{\sqrt{n}}\mathbf{Z}'\eta=\frac{1}{\sqrt{n}}\sum_{i=1}^n Z_{i}\eta_i+O_p(n^{-1/2})$, $\frac{1}{\sqrt{n}}Z'\varepsilon, \frac{1}{\sqrt{n}}Z'\eta=O_p(1)$, $\sqrt{n}\pi_e, \sqrt{n}\pi = O(\sqrt{n})$
    and 
    \begin{align*}
    \widehat{\Sigma}_Z-\Sigma_Z &= \frac{1}{n}\sum_{i=1}^n (Z_iZ_i'-\Sigma_Z)+O_p(n^{-1}),\\        \widehat{\Sigma}_Z^{1/2} - \Sigma_Z^{1/2} &= L_{\Sigma_{Z}^{1/2}}\left(\widehat{\Sigma}_Z-\Sigma_Z\right) +O_p\left(\lVert \widehat{\Sigma}_Z-\Sigma_Z\rVert^2\right),\\
        \widehat{\Sigma}_Z^{-1/2} - \Sigma_Z^{-1/2} &= -\widehat{\Sigma}_Z^{-1/2}(\widehat{\Sigma}_Z^{1/2}-\Sigma_Z^{1/2})\Sigma_Z^{-1/2}=O_p(\lVert\widehat{\Sigma}_Z^{1/2} - \Sigma_Z^{1/2}\rVert)=O_p(n^{-1/2}).
    \end{align*}

    (ii) implies $\lVert\phi_{in}\rVert\leq C(1+\lVert\mathcal{D}_{in}\rVert^2)$ and hence $E_n[\lVert\phi_{in}\rVert^{2+\kappa/2}]\leq C(1+E_n[\lVert\mathcal{D}_{in}\rVert^{4+\kappa}])$ is uniformly bounded by (i). 
    Let $\psi_{in}:=\Sigma_n^{-1/2}\phi_{in}$, with independence over $i$, mean zero and unit variance. 

For any nonrandom unit vector $a$, the Lyapunov ratio for $\psi_{in}$ is 
\begin{align*}
    \frac{nE_n[\lvert a'\psi_{in}\rvert^{2+\kappa/2}]}{n^{1+\kappa/4}} \leq (n^{\kappa/(4+\kappa)}  
    \lambda_{\min}(\Sigma_n))^{-(1+\kappa/4)}E_n[\lVert \phi_{in}\rVert^{2+\kappa/2}] \to 0. 
\end{align*}
Cramér--Wold and a triangular-array CLT then imply $\frac{1}{\sqrt{n}}\sum_{i=1}^n \psi_{in}\overset{d}{\to} \mathcal{N}(0_p,I_p)$. 

Finally, since (iii) implies $n\lambda_{\min}(\Sigma_n)\to\infty$, 
\begin{align*}    \lVert\Sigma_n^{-1/2}(r_n-\mu_n)-\frac{1}{\sqrt{n}}\sum_{i=1}^n \psi_{in}\rVert =O_p((n\lambda_{\min}(\Sigma_n))^{-1/2})=o_p(1), 
\end{align*}
finishing the proof of \eqref{eq:clt_full}.
\end{proof}

\begin{assumption}[Premise for the split-sample CLT for TSLS-IV]
\label{assump:clt_split}
    Impose the premises of Proposition~\ref{prop:clt_full}, but require instead that $(\min\{n_1,n_2\})^{\kappa/(4+\kappa)}\lambda_{\min}(\Sigma_n(b))\to \infty$ in (iii).
\end{assumption}

\begin{proposition}[Estimation of $\Sigma_n(b)$]
\label{prop:Sigma_hat}
For a fixed $b$, let $\widehat{\Sigma}_n(b) = \frac{1}{n}\sum_{i=1}^n \widehat{\phi}_{in}(b)\widehat{\phi}_{in}(b)'$, where 
\begin{align}
\label{eq:Sigma_hat}
    &\widehat{\phi}_{in}(b) = \begin{pmatrix}
        L_{\widehat{\Sigma}_Z^{1/2}}(\mathbf{Z}_i\mathbf{Z}_i'-\widehat{\Sigma}_Z) \widehat{\pi}_{e,n}(b) + (\widehat{\Sigma}_Z^+)^{1/2}\mathbf{Z}_i(\widehat{\zeta}_{in}-b\widehat{\eta}_{in})\nonumber\\
        L_{\widehat{\Sigma}_Z^{1/2}}(\mathbf{Z}_i\mathbf{Z}_i'-\widehat{\Sigma}_Z) \widehat{\pi}_n + (\widehat{\Sigma}_Z^+)^{1/2}\mathbf{Z}_i\widehat{\eta}_{in}
    \end{pmatrix},\nonumber\\
    &\widehat{\pi}_n = (\mathbf{Z}'\mathbf{Z})^{+}\mathbf{Z}'\mathbf{X}, \quad
    \widehat{\pi}_{Y,n} = (\mathbf{Z}'\mathbf{Z})^{+}\mathbf{Z}'\mathbf{Y}, \quad
    \widehat{\pi}_{e,n}(b) = \widehat{\pi}_{Y,n}-b\widehat{\pi}_n,\nonumber\\
    &\widehat{\zeta}_{in} = \mathbf{Y}_i - \mathbf{Z}_i'\widehat{\pi}_{Y,n}, \quad \widehat{\eta}_{in} = \mathbf{X}_i - \mathbf{Z}_i'\widehat{\pi}_n. 
\end{align}
    Under the premise of Proposition~\ref{prop:clt_full}, $\lVert \Sigma_n(b)^{-1/2}(\widehat{\Sigma}_n(b)-\Sigma_n(b))\Sigma_n(b)^{-1/2}\rVert_F=o_p(1)$. 
\end{proposition}

\begin{proof}[Proof of Proposition~\ref{prop:Sigma_hat}]
    Suppress the fixed $b$ from the notation. Let $\psi_{in}=\Sigma_n^{-1/2}\phi_{in}$ as in the proof of Proposition~\ref{prop:clt_full}; $\psi_{in}$ are independent over $i$ with $E_n[\psi_{in}]=0_p$ and $E_n[\psi_{in}\psi_{in}']=I_p$. Let $\widehat{\psi}_{in}=\Sigma_n^{-1/2}\widehat{\phi}_{in}$, $d_{in}=\widehat{\psi}_{in}-\psi_{in}$. Decompose 
    \begin{align*}
        &\Sigma_n(b)^{-1/2}(\widehat{\Sigma}_n(b)-\Sigma_n(b))\Sigma_n(b)^{-1/2}\\ = &\frac{1}{n}\sum_{i=1}^n (\widehat{\psi}_{in}\widehat{\psi}_{in}' -\psi_{in}\psi_{in}') + \left(\frac{1}{n}\sum_{i=1}^n \psi_{in}\psi_{in}' - I_p\right)\\
        =: &A+B.
    \end{align*}
    First, take any $t>0$ and let 
    \begin{align*}
        T_{in} = \psi_{in}\psi_{in}'\mathbf{1}[\lVert\psi_{in}\rVert^2\leq tn], \quad R_{in} = \psi_{in}\psi_{in}' - T_{in},
    \end{align*}
    then further decompose 
    \begin{align*}
        B = \frac{1}{n}\sum_{i=1}^n (T_{in}-E_n[T_{in}]) + \frac{1}{n}\sum_{i=1}^n \left(R_{in}-E_n[R_{in}]\right)
        =: B_1 + B_2
    \end{align*}
    where 
    \begin{align*}
        E_n[\lVert B_1\rVert_F^2] &\leq \frac{1}{n}E_n[\lVert \psi_{in}\psi_{in}'\rVert_F^2\mathbf{1}[\lVert \psi_{in}\rVert_F^2\leq tn]]\\
        &= \frac{1}{n} E_n[\lVert \psi_{in}\rVert^4\mathbf{1}[\lVert \psi_{in}\rVert_F^2\leq tn]]\\
        &\leq \frac{1}{n}tn E_n[\lVert \psi_{in}\rVert^2] = \frac{1}{n}\cdot tn\cdot \text{tr}(I_p)= tp
    \end{align*}
    and 
    \begin{align*}
        E_n[\lVert B_2\rVert_F] &\leq 2E_n[\lVert R_{in}\rVert_F]\\
        &\leq 2(tn)^{-\kappa/4}E_n[\lVert \psi_{in}\rVert^{2(1+\kappa/4)}]\\
        &\leq 2t^{-\kappa/4}\cdot \frac{E_n[\lVert \phi_{in}\rVert^{2(1+\kappa/4)}]}{\left(n^{\kappa/(4+\kappa)}\lambda_{\min}(\Sigma_n)\right)^{1+\kappa/4}}\\
        &= o(1)
    \end{align*}
    where the first inequality follows from the triangle inequality and Jensen's inequality and the equality uses all of  Proposition~\ref{prop:clt_full}(i)(ii)(iii). Letting $t\to 0$ and applying Markov's inequality, we obtain $B=o_p(1)$. 
    
    On the other hand, the construction of $\widehat{\phi}_{in}$ implies 
    \begin{align*}
        \lVert \widehat{\phi}_{in}-\phi_{in}\rVert &\leq C\left\lVert \frac{1}{n}\sum_{i=1}^n \mathcal{D}_{in}\mathcal{D}_{in}' - E_n[\mathcal{D}_{in}\mathcal{D}_{in}']\right\rVert_F \left(1+\lVert \mathcal{D}_{in}\rVert^2\right)\\
        &= O_p(n^{-1/2})(1+O_p(1)) = O_p(n^{-1/2}), 
    \end{align*}
    where the first equality follows from Proposition~\ref{prop:clt_full}(i). Further, 
    \begin{align*}
        \frac{1}{n}\sum_{i=1}^n \lVert d_{in}\rVert^2 &\leq \frac{1}{\lambda_{\min}(\Sigma_n)}\frac{1}{n}\sum_{i=1}^n  \lVert \widehat{\phi}_{in}-\phi_{in}\rVert^2 = O_p((n\lambda_{\min}(\Sigma_n))^{-1}\cdot n\cdot (n^{-1/2})^2) = o_p(1) 
    \end{align*}
    by (iii) of Proposition~\ref{prop:clt_full}. 
    Hence, 
    \begin{align*}
        \lVert A\rVert_F &\leq \frac{2}{n}\sum_{i=1}^n \lVert\psi_{in}\rVert \lVert d_{in}\rVert +  \frac{1}{n}\sum_{i=1}^n \lVert d_{in}\rVert^2\\
        &\leq 2\left(\frac{1}{n}\sum_{i=1}^n \lVert \psi_{in}\rVert^2\right)^{1/2}\cdot \left(\frac{1}{n}\sum_{i=1}^n \lVert d_{in}\rVert^2\right)^{1/2} + \frac{1}{n}\sum_{i=1}^n \lVert d_{in}\rVert^2\\
        &= 2(\text{tr}\left(B+I_p\right))^{1/2}o_p(1)+o_p(1)\\
        &= 2(p+o_p(1))^{1/2}o_p(1)+o_p(1)\\
        &= o_p(1), 
    \end{align*}
    where the second last equality uses $B=o_p(1)$  proven above. Therefore, $\lVert A+B\rVert_F=o_p(1)$ completes the proof. 
\end{proof}

\section{The split-sample test}
\label{app:ss}

\subsection{Proofs for test validity}
\label{app:ss_proofs}

Lemma~\ref{lem:two-step} states the principle underlying the procedure introduced in \Cref{sec:ss}. 

\begin{lemma}[A valid two-step test]
\label{lem:two-step}
Let the data comprise a ``feature fold'' and an
``inference fold,'' and consider a test of $H_0$. Suppose there is an event
$\Gevent$ such that $\Prob(\Gevent)\ge 1-\varepsilon_1$ under $H_0$, and a rejection rule on the inference fold
such that under $H_0$, 
\begin{equation}
\label{eq:cond_inference}
  \Prob\bigl(\text{reject}\cap \mathcal{G}\bigm|\text{feature fold}\bigr)\le\varepsilon_2 \text{ almost surely.}
\end{equation}
Then the test has size at most $\varepsilon_1+\varepsilon_2$.
\end{lemma}

\begin{proof}[Proof of \Cref{lem:two-step}]
Under $H_0$,
\[
  \Prob(\text{reject})
  \le \Prob(\Gevent^c) + \Prob(\text{reject},\Gevent)
  \le \varepsilon_1 + \E\!\bigl[\Prob(\text{reject}\cap \Gevent \mid\text{feature fold})\bigr]
  \le \varepsilon_1+\varepsilon_2,
\]
where the middle inequality conditions on the feature fold and the last uses \eqref{eq:cond_inference}.
\end{proof}

As made clear by its proof, the content of the lemma is entirely in how $\Gevent$ and the
inference-fold rule are instantiated; the lemma follows from the union bound and
uses no independence of the two folds. 

\begin{proof}[Proof of Theorem~\ref{thm:ss_validity}]
Since 
\begin{equation*}
    \widehat{\theta}^{SS}-\theta = \underbrace{2\mu'H\Sigma_2^{1/2}W^{(2)}}_{\text{feature }g(\mu, W^{(2)}) }+q(W^{(2)}), 
\end{equation*}
apply Lemma~\ref{lem:two-step} with feature fold $=r^{(1)}=\mu+\Sigma_1^{1/2}W^{(1)}$, inference fold
$=W^{(2)}$, and $\Gevent=\{g(\mu, W^{(2)})\in\Efold_{0,\varepsilon_1}(W^{(2)})\}$. $\Prob(\Gevent\mid \mu)\ge 1-\varepsilon_1$ since, for every $w$, $g(\mu,w)\in N_g(w,\theta_0):= \left\{g(\dot{\mu}, w): \dot{\mu}'H\dot{\mu} =\theta_0\right\}$ and 
\begin{align*}
    &\Prob_\mu\left(g(\mu,W^{(2)})\in \Efold_{\varepsilon_1}(r^{(1)},W^{(2)})\mid W^{(2)}=w\right)\\
= &\Prob_\mu \left(Q_{\frac{\varepsilon_1}{2}}(W^{(1)\prime}A_{12}w)\leq W^{(1)\prime}A_{12}w\leq Q_{1-\frac{\varepsilon_1}{2}}(W^{(1)\prime}A_{12}w)\right)\\
\geq &1-\varepsilon_1/2-\varepsilon_1/2\\
= &1-\varepsilon_1. 
\end{align*}
Fix $r^{(1)}$ at its realized value. Since 
\begin{align*}
        \Delta(W^{(2)})
     = \sup \nolimits_{\dot{g}(W^{(2)})\in \Efold_{0,\varepsilon_1}\left(W^{(2)}\right)} \lvert \dot{g}(W^{(2)})+q(W^{(2)})\rvert 
\end{align*}
on the event $\Gevent$, under $\theta=\theta_0$, 
\begin{equation*}  
\lvert\widehat{\theta}^{SS}-\theta_0\rvert = \lvert g(\mu,W^{(2)})+q(W^{(2)})\rvert \leq \Delta(W^{(2)}).
\end{equation*}
It then follows that \eqref{eq:cond_inference} holds: 
\begin{align}
\label{eq:cond_inference_pf_asym}
\Prob_\mu\bigl(\text{reject}\cap \Gevent\bigm| \text{feature fold}\bigr) =& \Prob_{\mu}\bigl(\{\lvert\widehat{\theta}^{SS}-\theta_0\rvert>c_\alpha\}\cap \Gevent \bigm|r^{(1)}\bigr)\nonumber\\
  \le &\Prob_{\mu}\bigl(\Delta(W^{(2)})>c_\alpha \bigm|r^{(1)}\bigr)\leq \varepsilon_2,
\end{align}
where the last inequality follows from the definition of  $c_\alpha$ as the upper $\varepsilon_2$-quantile of
$\Delta(W^{(2)})$ over the law of $W^{(2)}$ given $r^{(1)}$. 
Lemma~\ref{lem:two-step} gives size at most $\varepsilon_1+\varepsilon_2=\alpha$.
\end{proof}

\begin{proof}[Proof of Corollary~\ref{cor:ss_validity_iv}]
We prove the asymptotic equivalence of the rejection probabilities of $\Phi_{\alpha}^{SS}(\varepsilon_{1n},0)$  and $\Phi_{\alpha,n}^{SS}(\varepsilon_{1n},\beta_0)$ under a sequence of $\varepsilon_{1n}\to \varepsilon_1\in [0,\alpha]$ and local alternatives 
$\frac{\mu'H\mu-\theta_0}{\lVert \Sigma^{1/2}H\mu\rVert}\to \delta\in \mathbb{R}$.  
The claim then follows from $E_n[\Phi_\alpha^{SS}(\varepsilon_{1n},0)]\leq \alpha$ at each $n$ under the exact null $\mu'H\mu=\theta_0$ with 
$\mu=\mu_n(\beta_0)$, $H=\frac{1}{2}\begin{psmallmatrix}
    0_k & I_k\\
    I_k & 0_k
\end{psmallmatrix}$ and $\theta_0=0$ by Theorem~\ref{thm:ss_validity}. 

    Let $\Sigma_{jn}=(n/n_j)\Sigma_n(\beta_0)$,  $\widetilde{W}_{jn}=\Sigma_{jn}^{-1/2}(r_{n}^{(j)}(\beta_0)-\mu_n(\beta_0))\overset{d}{\to} W_j$ where $W_j$ with $W_1\perp W_2$ is as defined in the benchmark problem under Gaussianity \eqref{eq:benchmark_gaussian_split} and is independent of the sample for each $n$, $D_{\Sigma,n}=\Sigma_n(\beta_0)^{-1/2}(\widehat{\Sigma}_n(\beta_0)-\Sigma_n(\beta_0))\Sigma_n(\beta_0)^{-1/2}=o_p(1)$, $T_n=(I_p+D_{\Sigma,n})^{1/2}=I_p+o_p(1)$, $b_n=2\Sigma_{2n}^{1/2}H\mu_n(\beta_0)$, $A_{2n}=\Sigma_{2n}^{1/2}H\Sigma_{2n}^{1/2}$, $A_{12n}=\Sigma_{1n}^{1/2}H\Sigma_{2n}^{1/2}$, $z_{n}=\mathcal{Z}_{1-\varepsilon_{1n}/2}$ and $N_n=\lVert b_n\rVert+\lVert A_{2n}\rVert_F+z_{n}\lVert 2A_{12n}\rVert_F$. 
    
    Further, let 
    \begin{align*}
        S_n^{(2)} &= \left|r_n^{(2)}(\beta_0)'Hr_n^{(2)}(\beta_0) - \text{tr}(T_nA_{2n}T_n)\right|,\\
        S^{(2)} &= \left|r^{(2)'}Hr^{(2)} - \text{tr}(A_{2n})\right|, \text{ where } r^{(j)} = \mu_n(\beta_0) + \Sigma_{jn}^{1/2}W_j,\\
        \widehat{\Delta}_n(w) &= \left\lvert        (b_n+2A_{12n}'\widetilde{W}_{1n})'T_n w+w'T_nA_{2n}T_nw-\text{tr}(T_nA_{2n}T_n)\right\rvert + z_n\lVert 2T_nA_{12n}T_n w\rVert,\\
        \Delta(w) &= \left\lvert        (b_n+2A_{12n}'W_{1})' w+w'A_{2n}w-\text{tr}(A_{2n})\right\rvert + z_n\lVert 2A_{12n} w\rVert,\\
        c_{\alpha,n} &= Q_{1-(\alpha-\varepsilon_{1n})}\left(\widehat{\Delta}_n(W_2)\mid \widetilde{W}_{1n},T_{n}\right),\\
        c_{\alpha} &= Q_{1-(\alpha-\varepsilon_{1n})}\left(\Delta(W_2)\mid W_{1}\right), 
    \end{align*}
    so that $\Phi_{\alpha,n}^{SS}(\varepsilon_{1n},\beta_0)=\mathbf{1}[S_n^{(2)}>c_{\alpha,n}]$ and $\Phi_{\alpha}^{SS}(\varepsilon_{1n},0)=\mathbf{1}[S^{(2)}>c_{\alpha}]$. Take a further subsequence from any subsequence of $(n)$ that satisfies $(b_n,A_{2n},z_nA_{12n})/N_n\to (\overline{b},\overline{A}_2,\overline{A}_{12})$ where $\lVert \overline{b}\rVert+\lVert \overline{A}_{2}\rVert_F+\lVert 2\overline{A}_{12}\rVert_F=1$ and $n_2/n\to s_2\in [0,1]$. 
    
    First suppose $\varepsilon_1\in [0,\alpha)$. By the continuous mapping theorem,  $(\widetilde{W}_{1n},\widetilde{W}_{2n},T_n)\overset{d}{\to} (W_1,W_2,I_p)$ implies that both of 
    \begin{align*}
        \frac{1}{N_n}  \begin{pmatrix}
          S_n^{(2)}\\
          c_{\alpha,n}
        \end{pmatrix}, \frac{1}{N_n}  \begin{pmatrix}
          S^{(2)}\\
          c_\alpha
        \end{pmatrix}
    \end{align*}
     converge in distribution to $(\overline{S}, \overline{c})'$, where 
    \begin{align*}
        \overline{S} &= \left\lvert \frac{\delta}{2}\sqrt{s_2}\lVert\overline{b}\rVert+\overline{b}'W_2+W_2'\overline{A}_2W_2-\text{tr}(\overline{A}_2) \right\rvert,\\
        \overline{\Delta}(w;W_1) &=\left\lvert         \left(\overline{b}+\frac{2}{\mathcal{Z}_{1-\varepsilon_1/2}}\overline{A}_{12}'W_{1}\right)' w+w'\overline{A}_{2}w-\text{tr}(\overline{A}_{2})\right\rvert + \lVert 2\overline{A}_{12} w\rVert,\\
        \overline{c} &= Q_{1-(\alpha-\varepsilon_1)}(\overline{\Delta}(W_2;W_1)\mid W_1)
    \end{align*} 
    with the convention $1/\mathcal{Z}_1=0$. This is because for each $W_1$, the continuity of $\overline{\Delta}(w;W_1)\mid W_1$ in $w$ and the support $\mathbb{R}^p$ of   
    $W_2\sim \mathcal{N}(0_p,I_p)$ imply that the conditional distribution of  $\overline{\Delta}(W_2;W_1)\mid W_1$ has a continuous quantile function on $(0,1)$. If 
    either $\overline{b}\neq0_p$ or $\overline{A}_2\neq 0_{p\times p}$, $\overline{S}$ has no atoms conditional on $W_1$; if $\overline{b}=0_p$ and $\overline{A}_2=0_{p\times p}$, then $\overline{S}=0$ while $\lVert 2\overline{A}_{12}\rVert_F=1$ implies $\overline{A}_{12}\neq 0_{p\times p}$, so that $\overline{c}>0$. Either way, $\text{Pr}(\overline{S}=\overline{c})=0$, allowing us to conclude that the difference between the rejection probabilities of $\Phi_\alpha^{SS}$ and $\Phi_{\alpha,n}^{SS}$  converges to zero along the further subsequence
    and therefore along $(n)$. 

    If $\varepsilon_1=\alpha$, then $\overline{c}= +\infty$ while $\overline{S}$ is finite. Therefore, both rejection probabilities converge to $0$. 
\end{proof}

\begin{proof}[Proof of \Cref{thm:ss_validity} with asymmetric critical values $c_\alpha^-,c_\alpha^+$]
    Instead of \eqref{eq:cond_inference_pf_asym}, \eqref{eq:cond_inference} follows from 
   \begin{align*}
\Prob_\mu\bigl(\text{reject}\cap \Gevent\bigm| \text{feature fold} \bigr) =& \Prob_{\mu}\bigl(\{\widehat{\theta}^{SS}-\theta_0\not\in  [c_\alpha^-, c_\alpha^+]\}\cap \mathcal{G}\bigm|r^{(1)}\bigr)\\
  \le &\Prob_{\mu}\bigl(\Delta^-(W^{(2)})<c_\alpha^- \text{ or }\Delta^+(W^{(2)})>c_\alpha^+\bigm|r^{(1)}\bigr)\\
  \leq & \varepsilon_{2,1}+\varepsilon_{2,2}= \varepsilon_2. 
\end{align*}
The rest of the proof still applies. 
\end{proof}

\subsection{Expressions for $L_g^0(w), U_g^0(w)$}
\label{app:ss_first_step_set}

This appendix gives closed-form expressions for the null set at each given value of $W^{(2)}=w$, $N_\mu(\theta_0, w):=\{2\dot{\mu}'H\Sigma_2^{1/2}w: \dot{\mu}'H\dot{\mu} =\theta_0\}$, provided that it is nonempty, followed by the implied expressions for $L_g^0(w), U_g^0(w)$ in \emph{Step 1} of the split-sample procedure. $\Lambda_1\geq \dotsc\geq \Lambda_q$ denote the diagonal entries of $\Lambda$, which are nonzero by definition. 

\begin{align*}
         &N_\mu(\theta_0, w)\\
        =&\left\{2\dot{\mu}'H\Sigma_2^{1/2}w: \dot{\mu}'H\dot{\mu} =\theta_0\right\}\\
        =&\begin{cases}
        \left\{0\right\} & H\Sigma_2^{1/2}w = 0_p\\
        \left\{\pm 2\sqrt{\theta_0\cdot w'A_2w}\right\} & (\theta_0\geq 0, \Lambda_{q}>0, q=1)\\
        &\text{ or }(\theta_0\leq 0, \Lambda_{1}<0, q=1)\\
        \left[- 2\sqrt{\theta_0\cdot w'A_2w}, 2\sqrt{\theta_0\cdot w'A_2w}\right] & (\theta_0\geq 0, \Lambda_{q}>0, q>1)\\
        &\text{ or }(\theta_0\leq 0, \Lambda_{1}<0, q>1)\\
        \mathbb{R}\backslash(- 2\sqrt{\theta_0\cdot w'A_2w}, 2\sqrt{\theta_0\cdot w'A_2w}) & \Lambda_1 >0> \Lambda_2, \theta_0>0, w'A_2w>0\\
        &\text{ or }\Lambda_{q}< 0< \Lambda_{q-1}, \theta_0<0, w'A_2w<0\\
        \mathbb{R}\backslash \left\{0\right\} 
        & \Lambda_1 >0> \Lambda_2, \theta_0>0, w'A_2w=0, H\Sigma_2^{1/2}w\neq 0_p\\
        &\text{ or }\Lambda_q <0< \Lambda_{q-1}, \theta_0<0, w'A_2w=0, H\Sigma_2^{1/2}w\neq 0_p\\
        \mathbb{R} & \text{otherwise.}
    \end{cases}
\end{align*}
Further, with $[L_g(w),U_g(w)]:= \widehat{\mathcal{E}}_{\varepsilon_1}(r^{(1)},w)$, 
\begin{align*}
&L_g^0(w) = \\
    &\begin{cases}
        0 & H\Sigma_2^{1/2}w=0_p\\
        -2\sqrt{\theta_0\cdot w'A_2w} & L_g(w)\leq -2\sqrt{\theta_0\cdot w'A_2w}\leq U_g(w), (\theta_0\geq 0, \Lambda_{q}>0, q=1)\\
        &\text{ or }(\theta_0\leq 0, \Lambda_{1}<0, q=1)\\
         2\sqrt{\theta_0\cdot w'A_2w} &  -2\sqrt{\theta_0\cdot w'A_2w}<L_g(w)\leq 2\sqrt{\theta_0\cdot w'A_2w}\leq U_g(w), \\
         &(\theta_0\geq 0, \Lambda_{q}>0, q=1)
        \text{ or }(\theta_0\leq 0, \Lambda_{1}<0, q=1)\\
        \max\left\{L_g(w),  -2\sqrt{\theta_0\cdot w'A_2w}\right\}
        &(\theta_0\geq 0, \Lambda_{q}>0, q>1)\\
        &\text{ or }(\theta_0\leq 0, \Lambda_{1}<0, q>1)\\
        L_g(w) &L_g(w)\leq -2\sqrt{\theta_0\cdot w'A_2w} \text{ or } L_g(w)\geq 2\sqrt{\theta_0\cdot w'A_2w}, \\
        &\Lambda_1 >0> \Lambda_2, \theta_0>0, w'A_2 w>0\\
        &\text{ or }\Lambda_{q}< 0< \Lambda_{q-1}, \theta_0<0, w'A_2 w<0\\
        2\sqrt{\theta_0\cdot w'A_2w} 
        & -2\sqrt{\theta_0\cdot w'A_2w} <L_g(w)< 2\sqrt{\theta_0\cdot w'A_2w}, \\
        &\Lambda_1 >0> \Lambda_2, \theta_0>0, w'A_2w>0\\
        &\text{ or }\Lambda_{q}< 0< \Lambda_{q-1}, \theta_0<0, w'A_2w<0\\
        L_g(w) &\text{otherwise}
    \end{cases}
\end{align*}

\begin{align*}
&U_g^0(w)\\
= 
    &\begin{cases}
        0 & H\Sigma_2^{1/2}w=0_p\\
        2\sqrt{\theta_0\cdot w'A_2w} & L_g(w)\leq 2\sqrt{\theta_0\cdot w'A_2w}\leq U_g(w), (\theta_0\geq 0, \Lambda_{q}>0, q=1)\\
        &\text{ or }(\theta_0\leq 0, \Lambda_{1}<0, q=1)\\
         -2\sqrt{\theta_0\cdot w'A_2w} &  L_g(w)\leq -2\sqrt{\theta_0\cdot w'A_2w}\leq U_g(w)< 2\sqrt{\theta_0\cdot w'A_2w}, \\
        &(\theta_0\geq 0, \Lambda_{q}>0, q=1)
        \text{ or }(\theta_0\leq 0, \Lambda_{1}<0, q=1)\\
        \min\left\{U_g(w),  2\sqrt{\theta_0\cdot w'A_2w}\right\}
        &(\theta_0\geq 0, \Lambda_{q}>0, q>1)\\
        &\text{ or }(\theta_0\leq 0, \Lambda_{1}<0, q>1)\\
        U_g(w) &U_g(w)\leq -2\sqrt{\theta_0\cdot w'A_2w} \text{ or } U_g(w)\geq 2\sqrt{\theta_0\cdot w'A_2w}, \\
        &\Lambda_1 >0> \Lambda_2, \theta_0>0, w'A_2w>0\\
        &\text{ or }\Lambda_{q}< 0< \Lambda_{q-1}, \theta_0<0, w'A_2w<0\\
        -2\sqrt{\theta_0\cdot w'A_2w} 
        & -2\sqrt{\theta_0\cdot w'A_2w} <U_g(w)< 2\sqrt{\theta_0\cdot w'A_2w}, \\
        &\Lambda_1 >0> \Lambda_2, \theta_0>0, w'A_2w>0\\
        &\text{ or }\Lambda_{q}< 0< \Lambda_{q-1}, \theta_0<0, w'A_2w<0\\
        U_g(w) &\text{otherwise.}
    \end{cases}
\end{align*}

\subsection{Optimal split ratio}
\label{app:ss_optimal_split}

\begin{figure}[htbp]
\centering
\begin{subfigure}{0.48\textwidth}
    \centering
    \includegraphics[width=\linewidth]{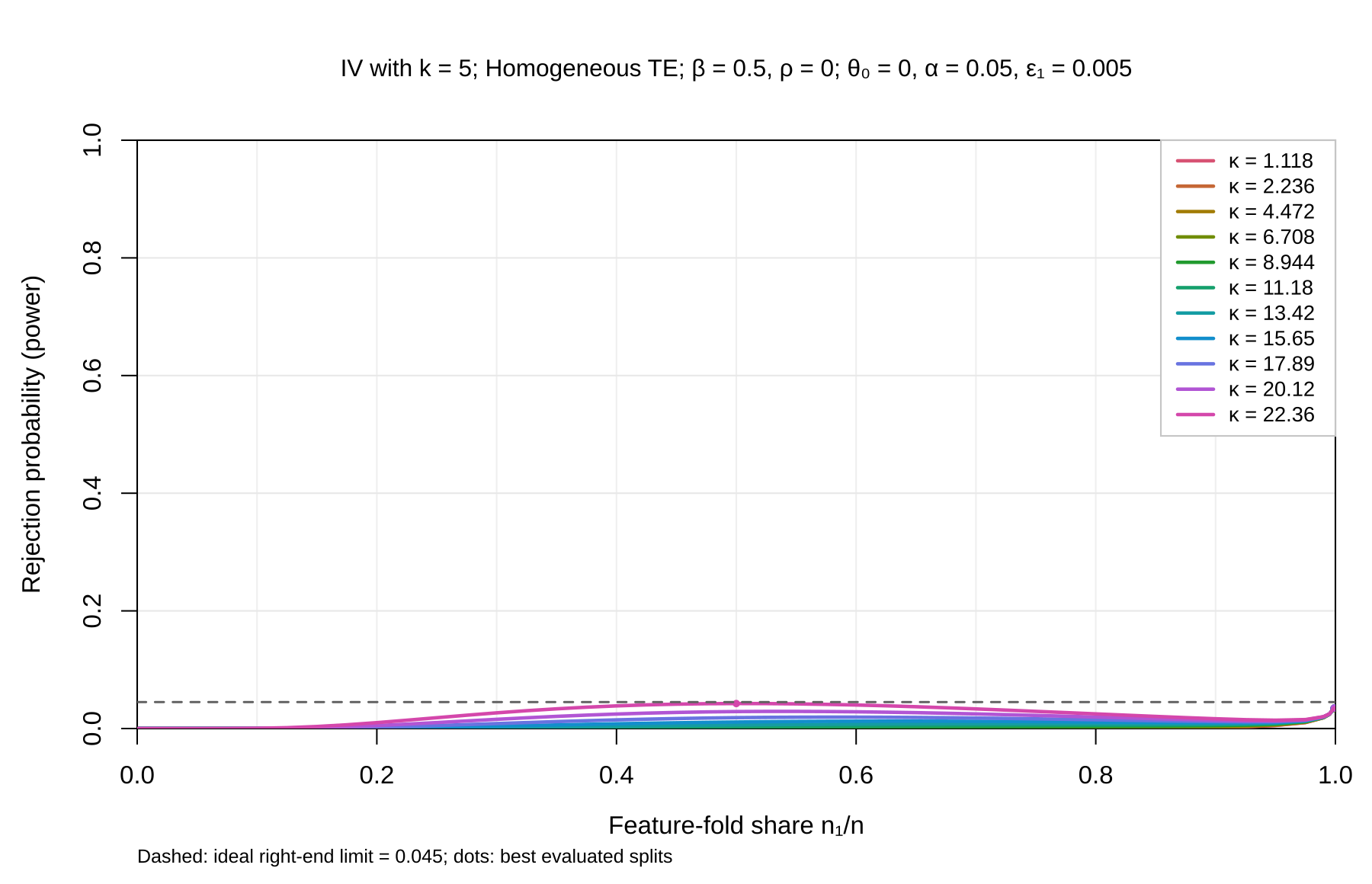}
\end{subfigure}
\hfill
\begin{subfigure}{0.48\textwidth}
    \centering
    \includegraphics[width=\linewidth]{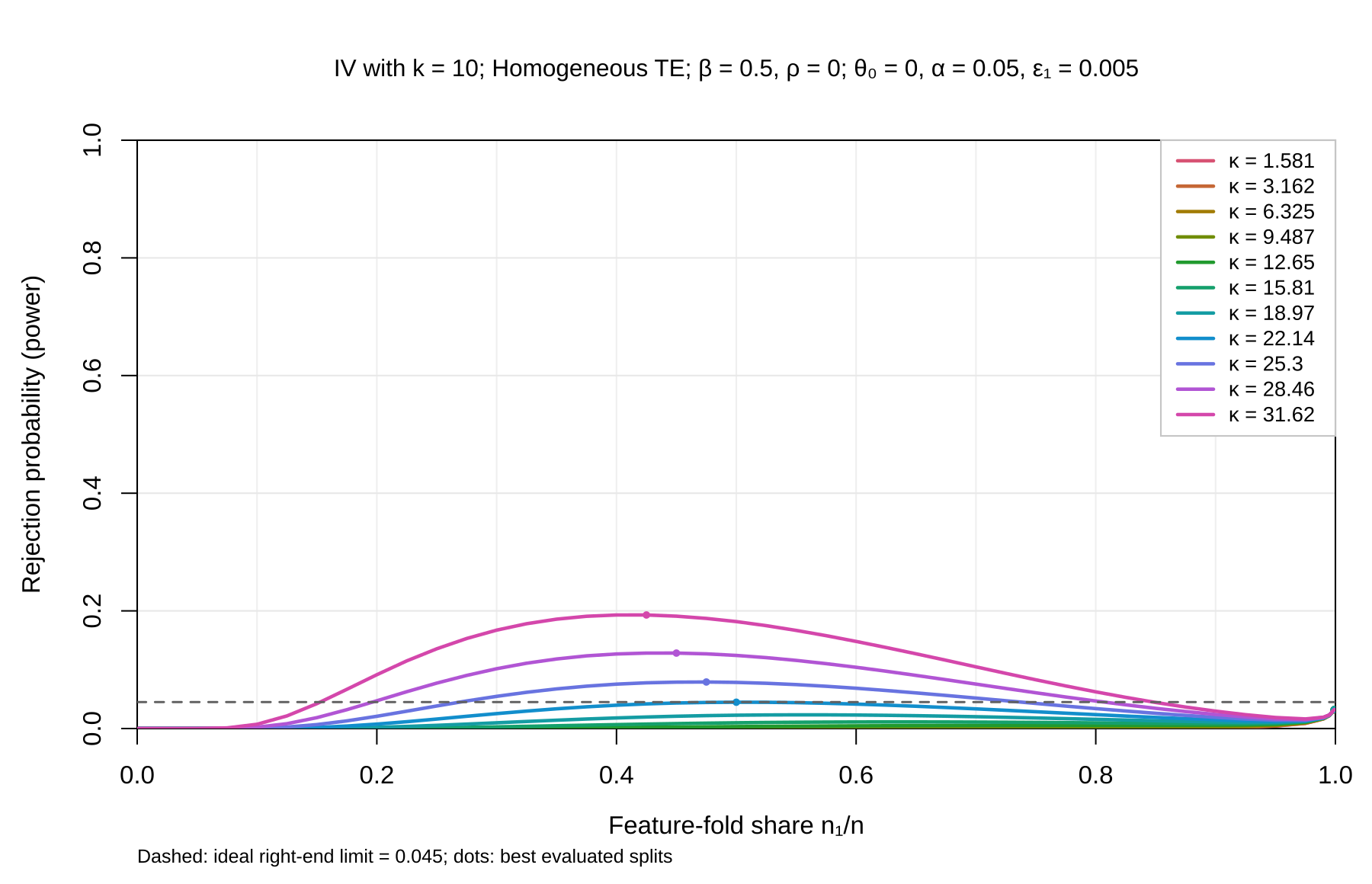}
\end{subfigure}
\medskip
\begin{subfigure}{0.48\textwidth}
    \centering
    \includegraphics[width=\linewidth]{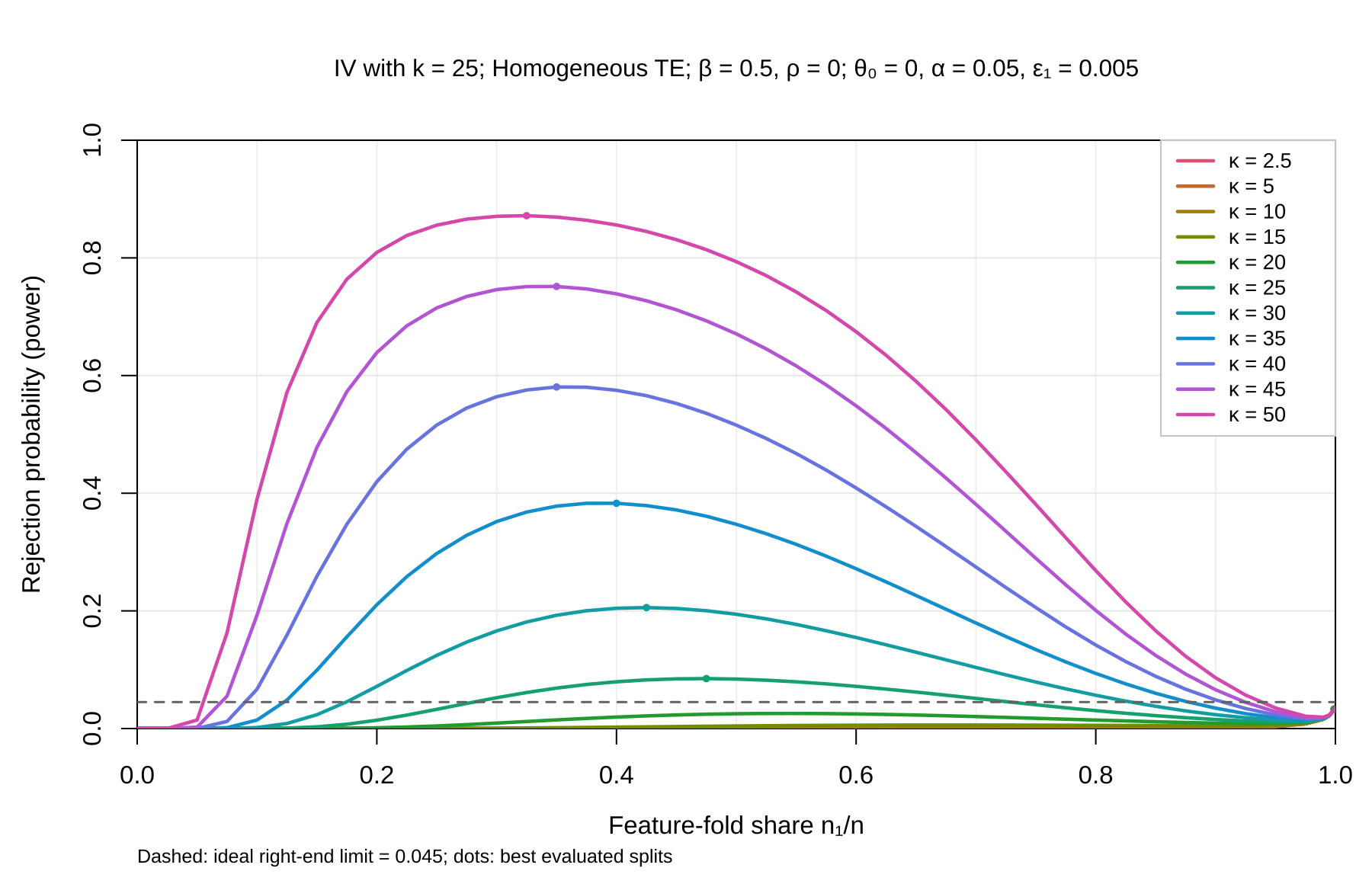}
\end{subfigure}
\hfill
\begin{subfigure}{0.48\textwidth}
    \centering
    \includegraphics[width=\linewidth]{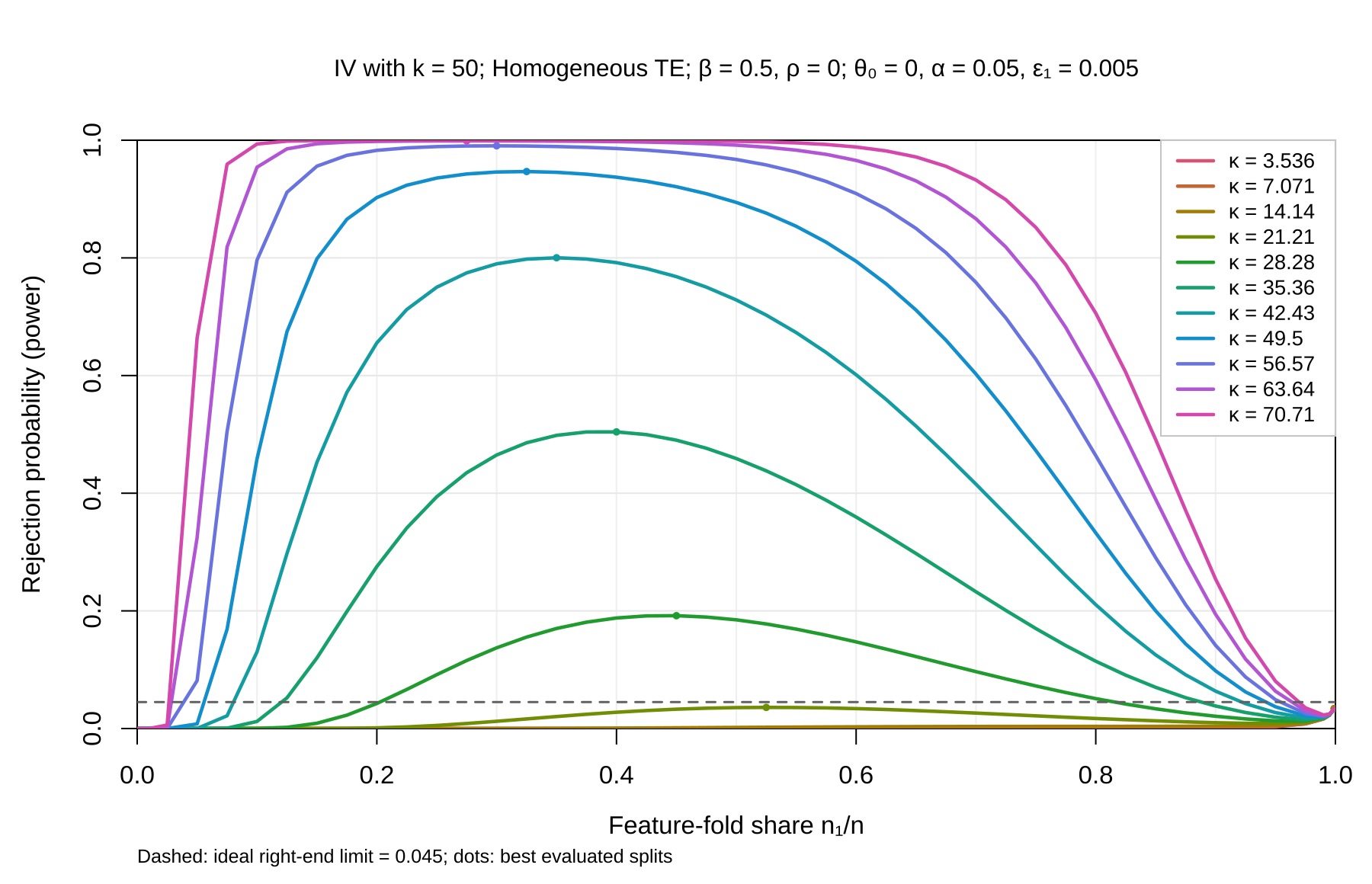}
\end{subfigure}
\caption{Power of tests as $n_1/n$ varies in the TSLS-IV application under homogeneous treatment effects}
\label{fig:opt_split_tsls_homte}
\medskip
\begin{minipage}{0.95\linewidth}
\footnotesize
\end{minipage}
\end{figure}

This appendix proves Proposition~\ref{prop:ss_wald_equivalence} and uses \Cref{fig:opt_split_tsls_homte} to illustrate the optimal split ratio in the TSLS-IV model with homogeneous treatment effects at a fixed null $\beta_0$, a fixed alternative $\beta$ and a fixed calibration level $\varepsilon_1>0$.

\begin{proof}[Proof of Proposition \ref{prop:ss_wald_equivalence}]
Let $G:=2\Sigma^{1/2}H\mu$,
$W_2=(s_2^{-1}\Sigma)^{-1/2}(r^{(2)}-\mu)$,
$A:=\Sigma^{1/2}H\Sigma^{1/2}$ and
$\varepsilon_2=\alpha-\varepsilon_1$. Conditions in \eqref{eq:cond_ss_wald_equivalence} imply 
\begin{align}
\label{eq:split_score_decomp_siv}
    \frac{\widehat{\theta}^{SS}-\theta_0}
         {s_2^{-1/2}
        \lVert G\rVert}
    &= \frac{\mu'H\mu-\theta_0}{s_2^{-1/2}
        \lVert G\rVert}+
    \frac{
        s_2^{-1/2}
        G'W_2
        +s_2^{-1}
        (W_2'AW_2-\text{tr}(A))
    }{
        s_2^{-1/2}
        \lVert G\rVert
    }\nonumber\\
    &=\delta/2+\frac{G'W_2}{\lVert G\rVert}+o_p(1), \text{ where } \frac{G'W_2}{\lVert G\rVert} \sim \mathcal{N}(0,1). 
    \end{align}
    Meanwhile
    \begin{align*}
    &\frac{c_\alpha^{SS}}{\lVert G\rVert}\\
    \leq &Q_{1-\varepsilon_2}\Bigg(
    \frac{
            2s_2^{-\frac{1}{2}}
            \left|r^{(1)'}H\Sigma^{1/2}W_2\right|
        }{\lVert G\rVert}
    +\frac{s_2^{-1}
        \left|W_2'AW_2-\text{tr}(A)\right|
    }{\lVert G\rVert} +2\mathcal{Z}_{1-\varepsilon_1/2}
      (s_1s_2)^{-\frac{1}{2}}
      \frac{\lVert AW_2\rVert}{\lVert G\rVert}
    \;\Bigg|\;r^{(1)}\Bigg). 
\end{align*}
Under $\mathcal{Z}_{1-\varepsilon_1/2}s_1^{-1/2}
    \frac{\lVert A\rVert_F}{\lVert G\rVert}\to 0$ and $s_2\to 1$, 
\begin{align*}
    \frac{
        s_2^{-1}
        \left|W_2'AW_2-\text{tr}(A)\right|
    }{\lVert G\rVert}
    &=o_p(1),\quad 
    \mathcal{Z}_{1-\varepsilon_1/2}
    (s_1s_2)^{-1/2}
    \frac{\lVert AW_2\rVert}{\lVert G\rVert}
    =o_p(1). 
\end{align*}
These convergences also hold conditionally on $r^{(1)}$, since
$W_2$ is independent of $r^{(1)}$. Also, for each realized $r_1$,
\begin{align*}
    \frac{
        2s_2^{-1/2}
        r^{(1)'}H\Sigma^{1/2}W_2
    }{\lVert G\rVert}
    \;\Bigg|\;r^{(1)}
    \sim
    \mathcal{N}\left(
        0,\,
            s_2^{-1}
            \frac{r^{(1)'}H\Sigma Hr^{(1)}}
                 {\mu'H\Sigma H\mu}
    \right),
\end{align*}
where $\frac{r^{(1)'}H\Sigma Hr^{(1)}}{\mu'H\Sigma H\mu}
    = 1+o_p(1)$ given that $E_\mu\left[\lVert \Sigma^{1/2}H(r^{(1)}-\mu)\rVert^2\right]=s_1^{-1}\lVert A \rVert_F^2=o(\lVert G\rVert^2)$.
Thus the conditional distribution converges
in probability to $N(0,1)$. And since $\varepsilon_2\to\alpha$, 
the preceding upper bound gives
\begin{align}
    \label{eq:critval_ub_siv}
    \frac{c_\alpha^{SS}}{\lVert G\rVert} \leq \mathcal{Z}_{1-\alpha/2}+o_p(1). 
\end{align}

To obtain the reverse inequality $\frac{c_\alpha}{\lVert G\rVert} \geq \mathcal{Z}_{1-\alpha/2}+o_p(1)$, let $d_G:=G/\lVert G\rVert$ and $\mu_0:=\mu+\lambda \Sigma^{1/2}d_G$, where $\lambda=O(1)$ is the bounded root that solves $\frac{\mu'H\mu-\theta_0}{\lVert G \rVert}+\lambda+\frac{d_G'Ad_G}{\lVert G\rVert}\lambda^2=0$, so that $\mu_0'H\mu_0=\theta_0$ and \eqref{eq:cond_ss_wald_equivalence} holds for $\mu_0$. Write
$r_{02}=\mu_0+s_2^{-1/2}\Sigma^{1/2}W_2$.
Define $\mathcal{G}_0$ as the event that $s_2^{-1/2}2\mu_0'H\Sigma^{1/2}W_2\in \widehat{\mathcal{E}}_{0,\varepsilon_1}$, with $\mu_0$ being the true mean satisfying $\mu_0'H\mu_0 = \theta_0$. 
Then
\begin{align*}
    \Prob_{\mu_0}(\mathcal G_0^c)\leq\varepsilon_1\to0,
    \qquad
    \Prob_{\mu_0}(\mathcal G_0^c\mid r^{(1)})
    =o_{p}(1).
\end{align*}
On $\mathcal G_0$, $|\widehat\theta^{SS}-\theta_0|
    \leq\Delta(W_2;\theta_0)$, 
so that for each fixed $z>0$, with $G_0=2\Sigma^{1/2}H\mu_0$, 
\begin{align*}
    \Prob_{\mu_0}\left(
        \frac{\Delta(W_2;\theta_0)}{\lVert G_0\rVert}\leq z
        \;\middle|\;r^{(1)}
    \right)
    \leq
    \Prob_{\mu_0}\left(
        \frac{|\widehat\theta^{SS}-\theta_0|}
             {\lVert G_0\rVert}\leq z
    \right)
    +\Prob_{\mu_0}(\mathcal G_0^c\mid r^{(1)}) =2\Phi(z)-1+o_{p}(1), 
\end{align*}
where the first inequality uses independence of the two folds,
and the last equality follows from \eqref{eq:split_score_decomp_siv} but at $\mu_0$ instead of $\mu$.
Since $\varepsilon_2=\alpha-\varepsilon_1\to\alpha$ and
the CDF of $|\mathcal{N}(0,1)|$ is continuous and strictly increasing at
$\mathcal Z_{1-\alpha/2}$, the definition of $c_\alpha^{SS}$ gives
\begin{align}
\label{eq:critval_lb_mu0}
    \frac{c_\alpha^{SS}}{\lVert G_0\rVert}
    \geq\mathcal Z_{1-\alpha/2}-o_p(1)
\end{align}
when $\mu_0$ is the true mean. Since the total-variation distance between $N(\mu_0,s_1^{-1}\Sigma)$ and $N(\mu,s_1^{-1}\Sigma)$ is bounded above by $\frac{1}{2}\left\|(s_1^{-1}\Sigma)^{-1/2}(\mu_0-\mu)\right\|=\frac{|\lambda|}{2}\sqrt{s_1}
    \to 0$ and $\frac{\lVert G_0\rVert}{\lVert G \rVert} = \frac{\lVert G+2\lambda Ad_G\rVert}{\lVert G \rVert}\to 1$, \eqref{eq:critval_lb_mu0} implies 
\begin{align} 
\label{eq:critval_lb_siv}
\frac{c_\alpha(\theta_0)}{\lVert G \rVert}
    \geq\mathcal Z_{1-\alpha/2}-o_p(1).    
\end{align}
\eqref{eq:critval_ub_siv}, \eqref{eq:critval_lb_siv} and \eqref{eq:split_score_decomp_siv} together imply 
\begin{align}    \label{eq:ss_siv_gaussian_drift_equivalence}
    \frac{c_\alpha(\theta_0)}{s_2^{-1/2}\lVert G \rVert}
    =\mathcal Z_{1-\alpha/2}+o_p(1), \quad
    \Phi_\alpha^{SS}(\varepsilon_1,\theta_0) = \mathbf{1}[\lvert\mathcal{N}(\delta/2,1)\rvert >\mathcal{Z}_{1-\alpha/2}]+ o_p(1) 
\end{align}
under \eqref{eq:cond_ss_wald_equivalence}. 

On the other hand, the full-sample Wald test uses the test statistic 
\begin{align*}   
\frac{\widehat{\theta}-\theta_0}{2\lVert\Sigma^{1/2}Hr\rVert}=\frac{(\theta-\theta_0)+G'W+W'AW-\text{tr}(A)}{\lVert G+2AW\rVert} \text{ where } W=\Sigma^{-1/2}(r-\mu)
\end{align*}
and the critical value $\mathcal{Z}_{1-\alpha/2}$. Under the coupling in~\eqref{eq:benchmark_gaussian_split} and $\lVert A\rVert_F/\lVert G\rVert \to 0$ implied by \eqref{eq:cond_ss_wald_equivalence}, 
\begin{align*}
    \frac{\widehat{\theta}-\widehat{\theta}^{SS}}{\lVert G\rVert} = \frac{G'}{\lVert G\rVert}\left(\sqrt{s_1}W^{(1)}-\frac{s_1}{\sqrt{s_2}}W^{(2)}\right) + O_p\left(\frac{\lVert A\rVert_F}{\lVert G\rVert}\right) &=o_p(1),\\
    \frac{2\lVert\Sigma^{1/2}Hr\rVert}{\lVert G\rVert} =\frac{\lVert G+2AW\rVert}{\lVert G\rVert} &= 1+o_p(1).
\end{align*}
The proof is therefore finished by  
\begin{align*}
     \frac{\widehat{\theta}-\theta_0}         {2\lVert\Sigma^{1/2}Hr\rVert}-  \frac{\widehat{\theta}^{SS}-\theta_0}
         {s_2^{-1/2}
        \lVert G\rVert} = \frac{\widehat{\theta}-\widehat{\theta}^{SS}}{\lVert G\rVert} + o_p(1) = o_p(1)
\end{align*}
where $\text{Wald}_\theta(\theta_0)=\left(\frac{\widehat{\theta}-\theta_0}{2\lVert\Sigma^{1/2}Hr\rVert}\right)^2$ in~\eqref{eq:def_wald}.
\end{proof}

\section{The convex ordering test}
\label{app:co}

\begin{example}[Optimization failure leads the BB score test to reject the null incorrectly]
\label{eg:bb_opt_failure}
    Let $p=m=8$, $\theta_0=13.4$, $\lambda=(1,0.015,-0.015, 10^{-7}(1,2,3,-2.5,-3.5)')'$, $\eta=(13.385,1,0_6')'$, $\mu_j=\sqrt{\eta_j}$ for $1\leq j\leq 8$ and $H=\text{diag}(\lambda_l)$, so that the null $\mu'H\mu=\lambda'\eta=\theta_0$ holds. Let $r\sim \mathcal{N}(\mu,\Sigma)$ with $\Sigma=I_p$. Consider the following realization 
    \begin{align*}
 r\approx{}&(0.2740169366,\;1.2367635659,\;1.2149811760,\;-1.4692521766,\\
            &-0.4515688774,\;-0.5651862669,\;-0.8133311108,\;-0.2283151855)'.
    \end{align*}
    Let the $100(1-\varepsilon_1)\%$ first-step nuisance set $\mathcal{E}_{\varepsilon_1}(r)=\prod_{j=1}^m [L_j,U_j]$ be constructed as in \eqref{eq:cs_eta_box} with $\delta=\varepsilon_1=\alpha/10=0.005$. Let $\eta_{A,j}:=L_j\mathbf{1}[\lambda_j<0]+U_j\mathbf{1}[\lambda_j>0]$ for all $1\leq j\leq 8$, $j\neq 2$ and let $\eta_{A,2}:=\frac{\theta_0-\sum_{j\neq 2}\lambda_j\eta_{A,j}}{\lambda_2}$, which, for our specific realization of $r$, belongs to $[L_2,U_2]$. Since $g_j(\eta_A)>0$ for all $j\neq 2$ such that $\eta_{A,j}=U_j$ and $g_j(\eta_A)<0$ for all $j\neq 2$ such that $\eta_{A,j}=L_j$ where $g_j(x):=D_{e_j-(\lambda_j/\lambda_2)e_2}Q_{1-(\alpha-\varepsilon_1)}(S_0^*(x))$, $\eta_{A}$ is a strict local maximum. Consider the segment of the path $P(t):=\left\{\dot{\eta}=\eta_A+td:t\geq 0\right\}$, where $d:= (0,1,1,0_5')'$, intersecting $\mathcal{E}_{\varepsilon_1}(r)\cap N_\eta(\theta_0)$. Let $\eta_s:=\eta_A+0.01d\in \mathcal{E}_{\varepsilon_1}(r)\cap N_\eta(\theta_0)$ along the path segment be the starting point of the optimization of $Q_{1-(\alpha-\varepsilon_1)}(S_0^*(\dot{\eta}))$ over $\mathcal{E}_{\varepsilon_1}(r)\cap N_\eta(\theta_0)$.     
    As Figure \ref{fig:BB_opt_failure} shows, $Q_{1-(\alpha-\varepsilon_1)}(S_0^*(\eta_A+td))$ decreases and then increases with $t$ along this path segment, eventually reaching another feasible point $\eta_B:=\eta_A+t_{\max}d$ with $t_{\max}:=\min\left\{U_2-\eta_{A,2}, U_3-\eta_{A,3}\right\}$ where $Q_{1-(\alpha-\varepsilon_1)}(S_0^*(\eta_B))>Q_{1-(\alpha-\varepsilon_1)}(S_0^*(\eta_A))$. However, the optimization algorithm (SLSQP) starting at $\eta_s$ reports successful convergence to $\eta_A$. For this realization, $Q_{1-(\alpha-\varepsilon_1)}(S_0^*(\eta_A))<T(\theta_0)<Q_{1-(\alpha-\varepsilon_1)}(S_0^*(\eta_B))$, so that the Berger-Boos score test based on the incorrect optimizer $\eta_A$ wrongly rejects $H_0$, whereas the test based on the true value of $c_\alpha^{BB}(r;\theta_0)$ does not reject. 
    \begin{figure}
    \centering
    \includegraphics[width=\linewidth]{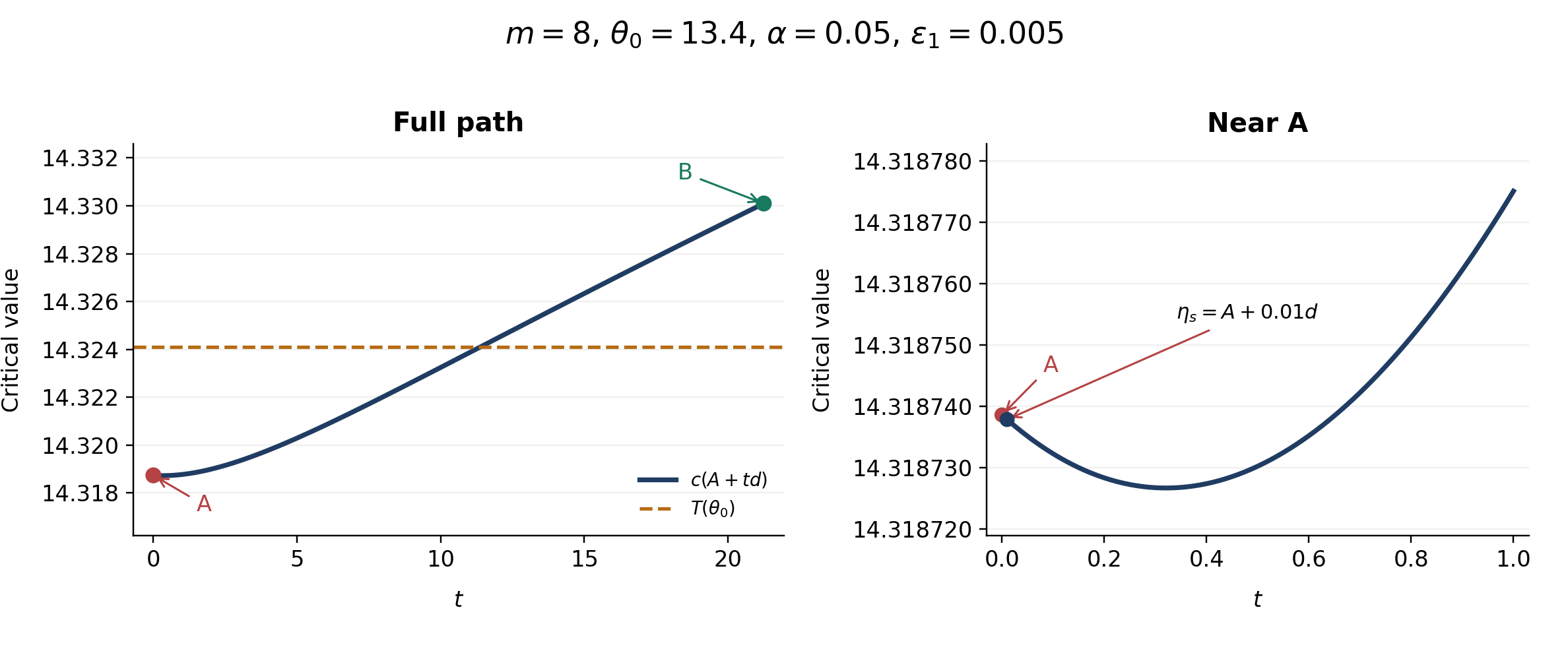}
    \caption{Optimization failure in the BB score test}
    \label{fig:BB_opt_failure}
\end{figure}
\end{example}

\subsection{Proofs for test validity}

\begin{proof}[Proof of Theorem~\ref{thm:co_validity}]
As outlined in Remark~\ref{rem:co_pf_strategy}, it suffices to prove that, with $Y(\dot{\eta})=(Y_1(\dot{\eta}_1),\dotsc, Y_m(\dot{\eta}_m))'$, $\psi(x)=(|x|-a)_+$ for arbitrary $a\in \mathbb{R}$ and $S_s^*(\dot{\eta})$ denoting the \emph{signed} score statistic at any $\dot{\eta}\in N_{\eta}(\theta_0)$
    , $E_{Y(\dot{\eta})}[\psi(S_s^*(\dot{\eta}))] \leq E_{Y(\eta^*)}[\psi(S_s^*(\eta^*))]$
for all $\dot{\eta}\in \mathcal{E}_{\varepsilon_1}(r)\cap N_\eta(\theta_0)$, from which
\begin{align*}
    c_{\alpha}^{CO}(r;\theta_0)=\sup_{\dot{\eta}\in N_\eta(\theta_0)\cap \mathcal{E}_{\varepsilon_1}(r)} \text{CVaR}_{1-(\alpha-\varepsilon_1)}(S_0^*(\dot{\eta})) = \text{CVaR}_{1-(\alpha-\varepsilon_1)}(S_0^*(\eta^*)) 
\end{align*}
follows by taking the infimum over $a$ in the CVaR representation~\eqref{eq:def_cvar}, since $S_0^*(\dot{\eta})=\lvert S_s^*(\dot{\eta})\rvert$ and $x\to (\lvert x\rvert -a)_+$ is convex for every $a$. 

Let $z_j:= \lambda_j \dot{\eta}_j$. It then suffices to prove that for any $a\in \mathbb{R}$, 
\begin{align*}
    \frac{\partial}{\partial z_j}E_{Y(\dot{\eta})}[\psi(S_s^*(\dot{\eta}))] &=: E_{Y(\dot{\eta})}[D_{\lambda_j}\psi(S_s^*(\dot{\eta}))]
\end{align*}
is increasing in $\lambda_j$, since one would then have 
\begin{align*}
    \frac{\partial}{\partial z_j}E_{Y(\dot{\eta})}[\psi(S_s^*(\dot{\eta}))] \geq \frac{\partial}{\partial z_k}E_{Y(\dot{\eta})}[\psi(S_s^*(\dot{\eta}))]\quad \forall \lambda_j > \lambda_k.
\end{align*}
It in turn suffices to show that $D_{\lambda_j}\psi(x)$ is increasing in $\lambda_j$ wherever it is well-defined.

Write 
\begin{align*}
S_s^*(\dot{\eta})=\underbrace{\sum\nolimits_{k\neq j} \lambda_k(Y_k(\dot{\eta}_k)-\dot{\eta}_k-m_k)}_{R(\dot{\eta}_{-j})} +\lambda_j(Y_j(\dot{\eta}_j)-\dot{\eta}_j-m_j)
\end{align*}
and further 
denote 
\begin{align*}
    f(y; R(\dot{\eta}_{-j}),\dot{\eta}_j) := \psi\left(R(\dot{\eta}_{-j})+\lambda_j(y-\dot{\eta}_j-m_j)\right).
\end{align*}

Then, with the density of $\chi_{m_j}^2(\dot{\eta}_j)$ denoted by $p_{m_j,\dot{\eta}_j}(y)$ and $V_j\sim \chi_2^2$ independent of $Y_1(\dot{\eta}_1), \dotsc, Y_m(\dot{\eta}_m)$ (so that $Y_j(\dot{\eta}_j)+V_j\sim \chi_{m_j+2}^2(\dot{\eta}_j)$), 
\begin{align*}
    &\frac{\partial}{\partial \dot{\eta}_j} E_{Y(\dot{\eta})}[\psi(S_s^*(\dot{\eta}))]\\
    =& \frac{\partial}{\partial \dot{\eta}_j} E_{Y(\dot{\eta})}[f(Y_j(\dot{\eta}_j);R(\dot{\eta}_{-j}),\dot{\eta}_j)]\\
    =& \frac{\partial}{\partial \dot{\eta}_j}E_{R(\dot{\eta}_{-j})}\left[\int f(y;R(\dot{\eta}_{-j}),\dot{\eta}_j) p_{m_j,\dot{\eta}_j}(y) dy\right] \\
    =& E_{R(\dot{\eta}_{-j})}\left[\int f(y;R(\dot{\eta}_{-j}),\dot{\eta}_j)  \frac{\partial p_{m_j,\dot{\eta}_j}(y)}{\partial \dot{\eta}_j} dy+\int \frac{\partial f(y;R(\dot{\eta}_{-j}),\dot{\eta}_j)}{\partial \dot{\eta}_j} p_{m_j,\dot{\eta}_j}(y) dy\right]\\
    =& \frac{1}{2}\left(E_{Y(\dot{\eta}),V_j}[f(Y_j(\dot{\eta}_j)+V_j;R(\dot{\eta}_{-j}),\dot{\eta}_j)-f(Y_j(\dot{\eta}_j);R(\dot{\eta}_{-j}),\dot{\eta}_j)]\right)\\
    &+ E_{Y(\dot{\eta})}\left[\frac{\partial f(Y_j(\dot{\eta}_j);R(\dot{\eta}_{-j}),\dot{\eta}_j)}{\partial \dot{\eta}_j}\right]\\
    =& \frac{1}{2}\left(E_{Y(\dot{\eta}),V_j}[f(Y_j(\dot{\eta}_j)+V_j;R(\dot{\eta}_{-j}),\dot{\eta}_j)-f(Y_j(\dot{\eta}_j);R(\dot{\eta}_{-j}),\dot{\eta}_j)]\right) -E_{Y(\dot{\eta})}[\lambda_j \psi'(S_s^*(\dot{\eta}))]\\
    =& \frac{1}{2}E_{Y(\dot{\eta}),V_j}[\psi(S_s^*(\dot{\eta})+\lambda_jV_j)-\psi(S_s^*(\dot{\eta}))-\lambda_j V_j\psi'(S_s^*(\dot{\eta}))].
\end{align*}
The second equality uses the independence of $Y_j(\dot{\eta}_j)$ and $R(\dot{\eta}_{-j})$. In the second term following the third equality, the $1$-Lipschitz
property of $\psi$ bounds the difference quotients by $|\lambda_j|$.
Since the signed score has a density, it avoids the kinks of $\psi$
almost surely, and the quotients converge to
$-\lambda_j\psi'(S_s^*(\dot\eta))$. Dominated convergence justifies
bringing this derivative inside the integral. The fourth equality uses 
\begin{align*}
    \frac{\partial }{\partial \eta_j} p_{m_j,\eta_j}(y) &= \frac{1}{2}\left(p_{m_j+2,\eta_j}(y)-p_{m_j,\eta_j}(y)\right)
\end{align*}
and the last equality uses $E[V_j]=2$ and $V_j\perp Y_1,\dotsc, Y_m$. 
Now set 
\begin{align*}
    D_{\lambda_j}\psi(x) &= \frac{1}{2\lambda_j} E_{V_j}[\psi(x+\lambda_jV_j)-\psi(x)-\lambda_j V_j\psi'(x)],
\end{align*}
the derivative of which with respect to $\lambda_j$ is 
\begin{align*}
    \frac{\partial}{\partial \lambda_j} D_{\lambda_j}\psi(x) &= \frac{E_{V_j}\left[\lambda_jV_j\psi'(x+\lambda_jV_j)-(\psi(x+\lambda_jV_j)-\psi(x))\right]}{2\lambda_j^2} \geq 0,
\end{align*}
where the inequality follows from the convexity of $\psi$. Therefore, $D_{\lambda_j}\psi(x)$ is increasing in $\lambda_j$. 
\end{proof}

\begin{proof}[Proof of Corollary~\ref{cor:co_validity_iv}]

Suppress $\beta_0$ from $r_n(\beta_0)$, $\mu_n(\beta_0)$ and $\Sigma_n(\beta_0)$, and let $\widetilde{b}_n=2\Sigma_{n}^{1/2}H\mu_n$, $A_n=\Sigma_{n}^{1/2}H\Sigma_n^{1/2}$, $\widetilde{N}_n=\lVert \widetilde{b}_n\rVert+\lVert A_n\rVert_F$, $W_n=\Sigma_n^{-1/2}(r_n-\mu_n)\overset{d}{\to} \mathcal{N}(0_p,I_p)$, $\rho_{\varepsilon_{1n}}=\sqrt{\chi_{p,1-\varepsilon_{1n}}^2}$. Let $T_n$, $D_{\Sigma,n}$ be as defined in the proof of Corollary~\ref{cor:ss_validity_iv}, i.e., $D_{\Sigma,n}=\Sigma_n^{-1/2}(\widehat{\Sigma}_n-\Sigma_n)\Sigma_n^{-1/2}=o_p(1)$ and $T_n=(I_p+D_{\Sigma,n})^{1/2}=I_p+o_p(1)$. 

Let $G_n$ be the event that the feature $\eta_n$ reparameterized from $\mu_n$ and $\widehat{\Sigma}_n$ belongs to $\widehat{\mathcal{E}}_{\varepsilon_{1n}}$ in the feasible test $\Phi_{\alpha,n}^{CO}(\varepsilon_{1n},\beta_0)$. Then the asymptotic Gaussianity of $W_n$ and $D_{\Sigma,n}=o_p(1)$ imply $\lVert \widehat{\Sigma}_n^{-1/2}(r_n-\mu_n)\rVert^2=W_n'T_n^{-2}W_n\overset{d}{\to}\chi_p^2$, hence 
\begin{align*}
    \liminf_{n\to\infty} \Prob_n(G_n) \geq \liminf_{n\to\infty} \Prob_n(\lVert \widehat{\Sigma}_n^{-1/2}(r_n-\mu_n)\rVert\leq \rho_{\varepsilon_{1n}}) = 1-\varepsilon_1.
\end{align*}
On $G_n$, the critical value $\widehat{c}_{\alpha,n}^{CO}$ for  $\Phi_{\alpha,n}^{CO}(\varepsilon_{1n},\beta_0)$ satisfies
\begin{align*}    \widehat{c}_{\alpha,n}^{CO}/\widetilde{N}_n\geq \text{CVaR}_{1-(\alpha-\varepsilon_{1n})}(S_n^*/\widetilde{N}_n)
\end{align*}
where 
\begin{align*}
    S_n^* = \left\lvert \widetilde{b}_n'T_nW_0+W_0'T_nA_nT_nW_0-\text{tr}(T_nA_nT_n)\right\rvert, \quad W_0\sim \mathcal{N}(0_p,I_p)
\end{align*}
by construction. For any subsequence of $(n)$, take a further subsequence along which $(\widetilde{b}_n,A_n)/\widetilde{N}_n\to (\overline{b},\overline{A})$ where $\lVert\overline{b}\rVert+\lVert \overline{A}\rVert_F=1$. Then $S_n^*/\widetilde{N}_n\overset{d}{\to} \overline{S}=\lvert \overline{b}'W_0+W_0'\overline{A}W_0-\text{tr}(\overline{A})\rvert$ and further $\text{CVaR}_{1-a}(S_n^*/\widetilde{N}_n)\overset{p}{\to} \text{CVaR}_{1-a}(\overline{S})$ for any $a\in (0,1)$, and the score statistic $S_n$ satisfies $S_n/\widetilde{N}_n\overset{d}{\to} \overline{S}$ too. Consider any $a\in (\alpha-\varepsilon_1,1)$, for which $\text{CVaR}_{1-a}(S_n^*/\widetilde{N}_n)\leq \text{CVaR}_{1-(\alpha-\varepsilon_{1n})}(S_n^*/\widetilde{N}_n)$ for large $n$. Along the further subsequence, 
\begin{align*}
    \limsup_{n\to\infty} E_n[\Phi_{\alpha,n}^{CO}(\varepsilon_{1n},\beta_0)] &\leq \limsup_{n\to\infty} \left(\Prob_n(G_n^c)+\Prob_n(S_n/\widetilde{N}_n>\text{CVaR}_{1-(\alpha-\varepsilon_{1n})}(S_n^*/\widetilde{N}_n))\right)\\
    &\leq \varepsilon_1 + \Prob (\overline{S}>\text{CVaR}_{1-a}(\overline{S}))\\
    &\leq \varepsilon_1+a.
\end{align*}
Letting $a\to \alpha-\varepsilon_1$ proves the claim along the further subsequence, which every subsequence admits.
\end{proof}

\begin{figure}
    \centering
    \includegraphics[width=0.5\linewidth]{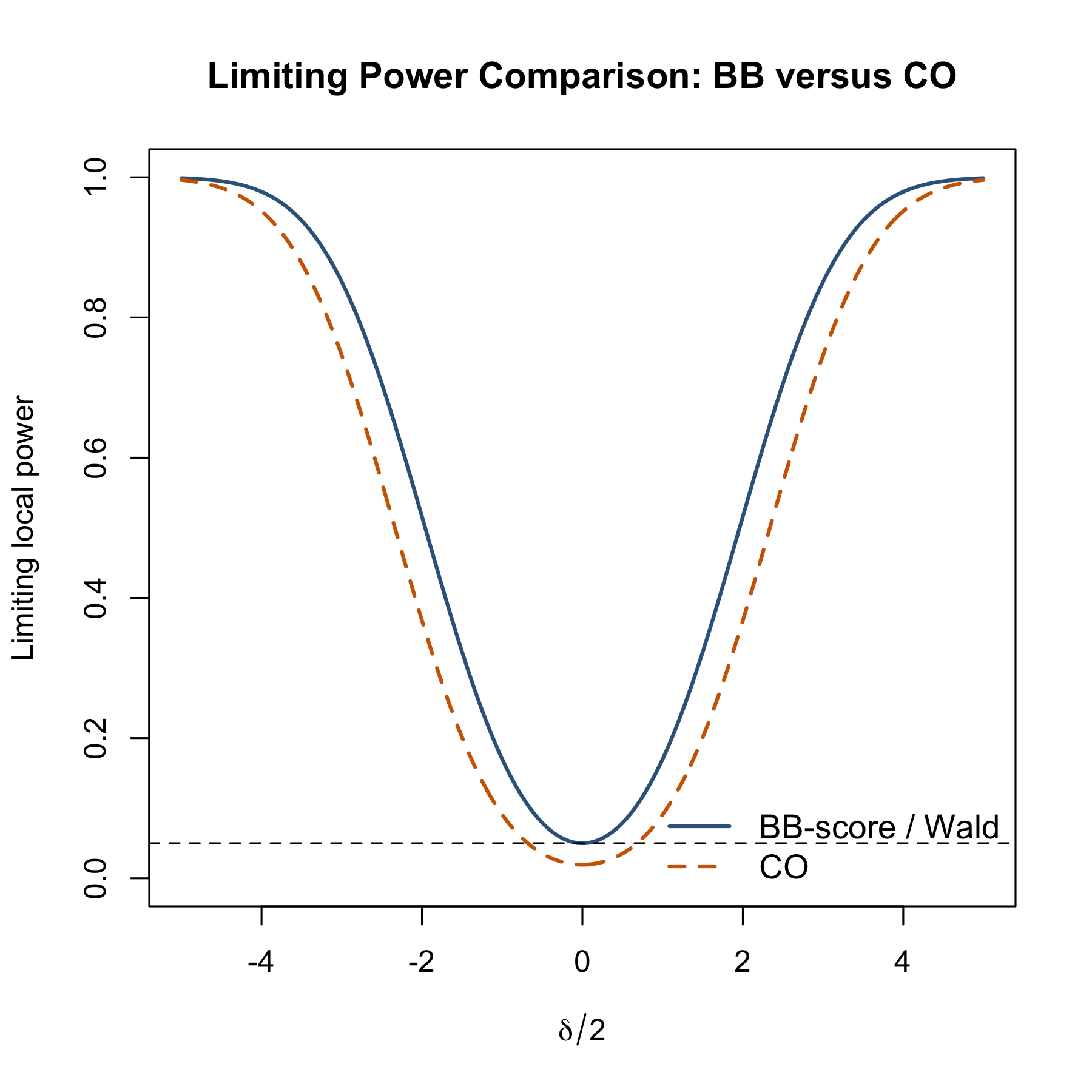}
    \caption{Limiting powers of $\Phi_\alpha^{BB}$ and $\Phi_\alpha^{CO}$ under \eqref{eq:cond_bb_wald_equivalence}}
    \label{fig:pow_sid_BB_CO}
\end{figure}

\section{Other valid tests}
\label{app:competitors}
\label{app:other_valid_tests}

\subsection{Minimum distance test with curvature correction}
\label{app:am16}

\begin{proof}[Proof of Proposition~\ref{prop:am16}]
Consider any $\mu\in N_\mu(\theta_0)$. Let $\widetilde{q}(x,t):=x'Hx-\theta_0 t^2$. By Sylvester’s law of inertia, there exist invertible linear coordinates $(u,v,w)\in \mathbb{R}^{\widetilde{n}_+}\times \mathbb{R}^{\widetilde{n}_-}\times \mathbb{R}^{\widetilde{n}_0}$, where 
       \begin{align*}
           \begin{pmatrix}
               \widetilde{n}_+\\
               \widetilde{n}_-\\
               \widetilde{n}_0
           \end{pmatrix} :=\begin{pmatrix}
               n_+ + \mathbf{1}[\theta_0<0]\\
               n_- + \mathbf{1}[\theta_0>0]\\
               n_0 + \mathbf{1}[\theta_0=0]
           \end{pmatrix}, 
       \end{align*}
       i.e., the numbers of positive, negative and zero eigenvalues of $\text{diag}(H,-\theta_0)$, such that $\widetilde{q}=\lVert u\rVert^2 - \lVert v\rVert^2$. Let $(u^*,v^*,w^*)$ be the coordinates for $(\mu',1)'$. Then $\lVert u^*\rVert =\lVert v^*\rVert$. 

    Let $(e_i), (f_i)$ 
       be orthonormal bases of $\mathbb{R}^{\widetilde{n}_+}$ and $\mathbb{R}^{\widetilde{n}_-}$, 
with $e_1=u^*/\lVert u^*\rVert$ and $f_1=v^*/\lVert v^*\rVert$ if $\lVert u^*\rVert>0$. Then 
\begin{align*}
    (u^*,v^*,w^*)\in \widetilde{L}^*_{(u^*,v^*,w^*)} := \left\{\left(\sum_{i=1}^m s_ie_i,\sum_{i=1}^m s_if_i, w\right) \mid s\in \mathbb{R}^m, w\in \mathbb{R}^{\widetilde{n}_0}\right\}, \quad m:= \min\left\{\widetilde{n}_+, \widetilde{n}_-\right\}
\end{align*}
with $s_1=\lVert u^*\rVert$ and $s_i=0$ for $2\leq i\leq m$ if $\lVert u^*\rVert>0$ and $s_i=0$ for all $1\leq i\leq m$ if $\lVert u^*\rVert=0$. Denote $\widetilde{L}^*_{(u^*,v^*,w^*)}$ in the original coordinates by $\widetilde{L}_\mu$. Then 
\begin{align*}
    \mu \in L_\mu := \left\{x\in \mathbb{R}^p: (x',1)'\in \widetilde{L}_\mu\right\}\subseteq N_{\mu}(\theta_0), 
\end{align*}
where the dimension of $L_\mu$ is $m+\widetilde{n}_0-1=p-\max\left\{\widetilde{n}_+, \widetilde{n}_-\right\}=p-p_{\text{eff}}$. Let $P_\mu$ project orthogonally onto $\Sigma^{-1/2}(L_\mu-\mu)$. Then 
\begin{align*}    \min\nolimits_{\dot{\mu}\in N_\mu(\theta_0)} \lVert \Sigma^{-1/2}(r-\dot{\mu})\rVert^2\leq  \min\nolimits_{\dot{\mu}\in L_\mu} \lVert \Sigma^{-1/2}(r-\dot{\mu})\rVert^2 =\lVert (I_p-P_\mu)W \rVert^2\sim \chi_{p_\text{eff}}^2.
\end{align*}
\end{proof}

\subsection{Tests valid without quadraticity and Gaussianity}
\label{app:nongaussian}

Consider the general benchmark problem in \eqref{eq:benchmark}. The following general-purpose methods are valid for testing $H_0:f(\mu)=\theta_0$ even under arbitrarily weak identification of $\mu$. 

\subsubsection{Projection}
\label{app:nongaussian_proj}

This is again the method described in \citet{dufour1997some}. Under \eqref{eq:benchmark}, suppose that  $f(\mu)=\widetilde{f}(g(\mu))$, so the null depends on $\mu$ only through $g(\mu)$. Let   $\widehat{\mathcal{E}}_{\alpha}$ be a $100(1-\alpha)\%$ confidence set for $g(\mu)$ and $N_g(\theta_0)=\{g(\dot{\mu}):f(\dot{\mu})=\theta_0\}$ be the set of nuisance feature values consistent with the null. A projection-based $100(1-\alpha)\%$ confidence set for $f(\mu)$ is
\begin{align*}
    CS_\alpha^{\theta,\text{proj}}(r) &:= \widetilde{f}(\widehat{\mathcal{E}}_\alpha\cap g(\mathbb{R}^p))=\{\dot{\theta}_0: N_g(\dot{\theta}_0)\cap \widehat{\mathcal{E}}_\alpha \neq \emptyset\}
\end{align*}
and a test for $H_0: \theta=\theta_0$ rejects if and only if $\theta_0\not\in CS_\alpha^{\theta,\text{proj}}(r)$. 

\subsubsection{Berger-Boos modification}
\label{app:nongaussian_bb}

A general Berger-Boos test $\Phi_\alpha^{BB}(T,\varepsilon_1, \theta_0)$ that uses a given test statistic $T(\theta_0)$ for $H_0:f(\mu)=\theta_0$, a nuisance feature $g(\mu)$ such that $T(\theta_0)=_{H_0} t_0(g(\mu),W_T)$ for every $\mu$ satisfying $f(\mu)=\theta_0$ where $W_T$ has a distribution known from $F$, and 
a $100(1-\varepsilon_1)\%$ confidence set $\widehat{\mathcal{E}}_{\varepsilon_1}$ for $g(\mu)$ constructed from $r$ rejects $H_0$ if $\widehat{\mathcal{E}}_{0,\varepsilon_1}=\widehat{\mathcal{E}}_{\varepsilon_1}\cap N_g(\theta_0)$ with $N_g(\theta_0)=\{g(\dot{\mu}):f(\dot{\mu})=\theta_0\}$ is empty or if $\widehat{\mathcal{E}}_{0,\varepsilon_1}$ is nonempty and $T(\theta_0)$ exceeds 
\begin{align}
   \sup\nolimits_{\dot{g}\in \widehat{\mathcal{E}}_{0,\varepsilon_1}} Q_{1-(\alpha-\varepsilon_1)}\left(t_0(\dot{g}, W_T\right)).
\end{align}

This is a generalization of the Berger-Boos score test defined in~\eqref{eq:def_cval_bb}, which uses the test statistic $T(\theta_0)=S(\theta_0)$. It is a special subclass of the two-step framework in Section~\ref{sec:proposal_summary} that first sets the nuisance feature $g(\mu,W_T)$ independent of the noises $W_T$ in the test statistic under the null $t_0(g(\mu),W_T)$, i.e., $g(\mu)\equiv g(\mu,W_T)$, and then sets $c_\alpha$ at the supremum of the $(1-\alpha+\varepsilon_1)$-th quantile of $t_0(\dot{g},W_T)$ over the subset of null-consistent candidate values for $g(\mu)$ in the first-step $100(1-\varepsilon_1)\%$ confidence set for $g(\mu)$, $\widehat{\mathcal{E}}_{\varepsilon_1}$, and sets $c_\alpha=-\infty$ if there are no such null-consistent values. 
This choice of $c_\alpha$ is not generally available when $g(\mu,W_T)$ depends on $W_T$. 

The validity of $\Phi_\alpha^{BB}$ results from 
\begin{align*}
    \Prob_\mu(T(\theta_0)>c_{\alpha}^{BB}(r;\varepsilon_1, \theta_0), g(\mu)\in \widehat{\mathcal{E}}_{\varepsilon_1})\leq \alpha-\varepsilon_1
\end{align*}
for any $\mu$ such that $H_0:f(\mu)=\theta_0$ holds. 

A merit of the Berger-Boos method is that, if the test $\Phi_\alpha^s = \mathbf{1}[T(\theta_0)>c_\alpha^{s}]$ with a pivotal critical value $c_\alpha^s$ is valid under strong identification, then it may be possible to prove $c_\alpha^{BB}/c_\alpha^{s} \overset{p}{\to} 1$ along certain sequences of DGPs with a strong signal~\eqref{eq:strong_signal} and a vanishing first step $\varepsilon_1\to 0$, e.g., \eqref{eq:cond_bb_wald_equivalence} for the problem in \eqref{eq:benchmark_gaussian_full}. We derive this result for the score test defined in~\eqref{eq:def_cval_bb} under the quadratic, Gaussian set-up in the following section. 

As discussed in Section~\ref{sec:co} and illustrated by Example~\ref{eg:bb_opt_failure} for the score test in~\eqref{eq:def_cval_bb}, the main drawback of a Berger-Boos adjustment to the critical value $c_\alpha^s$ is that it generally requires numerically solving a nonconvex optimization problem over a $m$-dimensional nuisance set $\widehat{\mathcal{E}}_{0,\varepsilon_1}$. The approach remains relevant only when the dimension of the feature $m\equiv \text{dim}(\eta)$ is low or when the supremization problem has a corner solution.\footnote{This is the case in \citet{romano2014practical}, which proposes a two-step inference procedure similar to our framework in Section~\ref{sec:proposal_summary} for a different problem.}

\subsection{Berger-Boos modification to strong-identification-only tests for the quadratic, Gaussian problem}
\label{app:gaussian_bb}

We now restrict ourselves to the Gaussian benchmark problem \eqref{eq:benchmark_gaussian_full} and the quadratic null $f(\mu)=\mu'H\mu=\theta_0$ with a symmetric, nonrandom, nonzero $H$. With the null set for the nuisance feature $\eta$ in the reparameterized problem \eqref{eq:benchmark_gaussian_reparam} defined as $N_{\eta}(\theta_0):=\left\{\dot{\eta}: \lambda'\dot{\eta}=\theta_0\right\}$ and $\widehat{\mathcal{E}}_{\varepsilon_1}$ defined in \eqref{eq:cs_eta_box}, the Berger-Boos-modified score test we defined in \eqref{eq:def_cval_bb} rejects $H_0$ if $\widehat{\mathcal{E}}_{0,\varepsilon_1}:=\widehat{\mathcal{E}}_{\varepsilon_1}\cap N_{\eta}(\theta_0)$ is empty or if $\widehat{\mathcal{E}}_{0,\varepsilon_1}\neq \emptyset$ and the unstudentized score $S(\theta_0):= \lvert\widehat{\theta}-\theta_0\rvert$ exceeds the critical value 
\begin{align*}
c_\alpha^{BB}(r; \theta_0) &= \sup\nolimits_{\dot{\eta}\in \widehat{\mathcal{E}}_{0,\varepsilon_1}} Q_{1-(\alpha-\varepsilon_1)} \left(S_0^*(\dot{\eta})\right) 
\end{align*}
where $S_0^*(\dot{\eta}) := \lvert\sum_{j=1}^m \lambda_j \left(Y^*_j(\dot{\eta}_j)-m_j-\dot{\eta}_j\right)\rvert$ with independent $Y^*_j(\dot{\eta}_j)\sim \chi_{m_j}^2(\dot{\eta}_j)$, so that $S(\theta_0)$ equals $S_0^*(\eta)$ under the true $\eta$, provided the null $\lambda'\eta=\theta_0$ holds.

Keeping the same choices for $\eta$ and $\widehat{\mathcal{E}}_{\varepsilon_1}$, we now replace $S(\theta_0)$ by the studentized score/Wald statistic in \eqref{eq:def_wald}, which uses $\chi_{1,1-\alpha}^2$ as a pivotal critical value along strong-signal sequences~\eqref{eq:strong_signal}, i.e., 
\begin{align*}
    \text{Wald}_\theta(\theta_0) = \frac{\lvert \widehat{\theta}-\theta_0\rvert^2}{4\lVert \Sigma^{1/2}Hr\rVert^2}  \overset{d, \eqref{eq:strong_signal}, H_0}{\to} \chi_1^2
\end{align*}
A Berger-Boos modification to the critical value gives 
\begin{align*}
    &c_\alpha^{\text{Wald}_{\theta}}(r;\theta_0) := \sup\nolimits_{\dot{\eta}\in \widehat{\mathcal{E}}_{0,\varepsilon_1}} Q_{1-(\alpha-\varepsilon_1)} \left(\mathcal{W}_{\theta,0}^*(\dot{\eta})\right), 
\end{align*}
where $\mathcal{W}_{\theta,0}^*(\dot{\eta}) := \frac{\lvert\sum_{j=1}^m \lambda_j \left(Y^*_j(\dot{\eta}_j)-m_j-\dot{\eta}_j\right)\rvert^2}{4\sum_{j} \lambda_j^2 Y_j^*(\dot{\eta}_j)}$ and, again, $Y^*_j(\dot{\eta}_j)\sim \chi_{m_j}^2(\dot{\eta}_j)$ are independent.  

When applied to~\eqref{eq:benchmark_gaussian_full} for inference on the quadratic functional $\mu'H\mu$, the studentized score test equals the delta-method-based Wald test. It further coincides with the centered LM/score test for the TSLS problem in~\eqref{eq:def_tsls_estimand} defined in Appendix~\ref{app:tsls_lm}. The delta-method-based Wald test for the TSLS problem in~\eqref{eq:def_tsls_estimand}, an explicit expression for which is given in Appendix~\ref{app:tsls_wald}, estimates the variance of the score at the TSLS estimator $\widehat{\beta}$ instead of at the null $\beta=\beta_0$. We can also consider the LR test defined in Appendix~\ref{app:tsls_lr}, whose test statistic is invariant under reparameterization and equals the minimum-distance statistic $MD(\theta_0)$ in~\eqref{eq:am16_test} when $k\geq 2$. Next, we derive robust critical values for both remaining tests using the Berger-Boos approach.  We expect both critical values to converge in probability to $c_\alpha^s=\chi_{1,1-\alpha}^2$ along suitable sequences of DGPs. Appendix \ref{app:tsls_trinity} provides sufficient conditions for the asymptotic validity of the standard tests. Establishing additional conditions analogous to \eqref{eq:cond_bb_wald_equivalence} that guarantee convergence of the Berger–Boos critical values for Wald and LR lies outside the scope of this paper.

\paragraph{A Berger-Boos TSLS-Wald test.} From Berger-Boos, a robust Wald-type test for inference on the TSLS estimand $\beta$ defined in \eqref{eq:def_tsls_estimand} is $\mathbf{1}[\text{Wald}_\beta(\beta_0)>c_\alpha^{\text{Wald}_\beta}(r_n(\beta_0);\varepsilon_1,\beta_0)]$ with
    \begin{align*}
        \text{Wald}_\beta(\beta_0) &:=\frac{\lvert\widehat{\beta}_n-\beta_0\rvert^2}{\widehat{\text{Var}}(\widehat{\beta})} =\frac{\left|r_n(\beta_0)'Hr_n(\beta_0)\right|^2}{4\lVert\widehat{\Sigma}_n(\widehat{\beta})^{1/2}Hr_n(\widehat{\beta})\rVert^2}, \\
         c_\alpha^{\text{Wald}_\beta}(r_n(\beta_0);\varepsilon_1,\beta_0) &:= \sup\nolimits_{\dot{\mu}\in \widehat{\mathcal{E}}^{\mu}_{\varepsilon_1}\cap N_\mu} Q_{1-(\alpha-\varepsilon_1)} \left(\mathcal{W}_0^*(\dot{\mu})\right),
\end{align*}
where 
\begin{align*}
    \widehat{\beta}_n:= \frac{\mathbf{X}'\mathbf{Z}\mathbf{Z}^+  \mathbf{Y}}{\mathbf{X}'\mathbf{Z}\mathbf{Z}^+  \mathbf{X}}
\end{align*}
is the sample TSLS estimator, $\widehat{\mathcal{E}}_{\varepsilon_1}^\mu$ is any asymptotically valid $100(1-\varepsilon_1)\%$ confidence set for $\mu_n(\beta_0)$,  
e.g.,  $\widehat{\mathcal{E}}^{\mu}_{\varepsilon_1} = \{\dot{\mu}: \lVert \widehat{\Sigma}_n(\beta_0)^{-1/2}(r_n(\beta_0)-\dot{\mu})\rVert^2 \leq \chi_{2k,1-\varepsilon_1}^2\}$, $N_\mu:=\{\dot{\mu}:\dot{\mu}'H\dot{\mu}=0\}$ is the null set for $\mu_n(\beta_0)$ and 
\begin{align*}
    \mathcal{W}_0^*(\dot{\mu}) := \frac{\lvert r_0^{*'}Hr_0^*\rvert^2}{4\lVert\widehat{\Sigma}_n(\widehat{\beta}^*)^{1/2}Hr^*\rVert^2}
\end{align*}
with 
\begin{align*}
    r_0^* &\sim \mathcal{N}(\dot{\mu}, \widehat{\Sigma}_n(\beta_0)),  
    \begin{pmatrix}
        r_Y^*\\
        r_X^*
    \end{pmatrix} := \begin{pmatrix}
        I_k & -\beta_0 I_k\\
        0_{k\times k} & I_k
    \end{pmatrix}^{-1} r_0^*,  r^* := \begin{pmatrix}
        r_Y^{*}-\widehat{\beta}^* r_X^*\\
        r_X^*
    \end{pmatrix},  
     \widehat{\beta}^* := \frac{r_Y^{*'}r_X^{*}}{r_X^{*'}r_X^{*}}. 
\end{align*}

\paragraph{A Berger-Boos LR test.} From Berger-Boos, a robust LR-type test for inference on the TSLS estimand $\beta$ defined in \eqref{eq:def_tsls_estimand} is $\mathbf{1}[\text{LR}(\beta_0)>c_\alpha^{\text{LR}}(r_n(\beta_0);\varepsilon_1,\beta_0)]$ with
\begin{align*}
    LR(\beta_0) &:= \min\nolimits_{\dot{\mu}'H\dot{\mu}=0}\lVert \Sigma^{-1/2}(r-\dot{\mu})\rVert^2, \\
    c_\alpha^{LR}(r_n(\beta_0);\varepsilon_1,\beta_0) &:= \sup\nolimits_{\dot{\eta}_j\geq 0, \dot{\eta}\in \widehat{\mathcal{E}}_{\varepsilon_1}^{E}, \lambda'\dot{\eta}=0} Q_{1-(\alpha-\varepsilon_1)} \left(LR_0^*(\dot{\eta})\right), 
\end{align*}
where 
\begin{align*}
    LR_0^*(\dot{\eta}):= \min\nolimits_{\overline{\eta}_j\geq 0,  \lambda'\dot{\eta}=\lambda'\overline{\eta}} \sum_{j} \left(\sqrt{Y^*_j(\dot{\eta}_j)}-\sqrt{\overline{\eta}_j}\right)^2 
\end{align*}
again with independent random variables $Y^*_j(\dot{\eta}_j)\sim \chi_{m_j}^2(\dot{\eta}_j)$, $\widehat{\eta}$ constructed from the reparameterized problem in \eqref{eq:benchmark_gaussian_reparam} with $r_n(\beta_0), \widehat{\Sigma}_n(\beta_0)$ replacing $r, \Sigma$, and $\widehat{\mathcal{E}}_{\varepsilon_1}^E$ defined in \eqref{eq:cs_eta_ellipsoid}. 

\begin{remark}[Corner cases]
    As discussed in both Sections~\ref{sec:proposal_summary} and~\ref{sec:projection}, the projection method can be understood as a corner case of Berger-Boos when $\varepsilon_1=\alpha$ and $T(\theta_0)$ is any test statistic. The result in \citet{andrews2016geometric}, discussed in Section~\ref{sec:am16}, is an upper bound for $c_\alpha^{LR}(r_n(\beta_0);\varepsilon_1,\beta_0)$ when $\varepsilon_1=0$ and the first-step set is $\widehat{\mathcal{E}}_{\varepsilon_1}=\mathbb{R}^m$.
\end{remark}

\begin{remark}[A priori choice of the first-step level]
    For certain values of the test statistic $T(\theta_0)$ and $H$, $\Sigma$, $\theta_0$, some choices of $\varepsilon_1\in [0,\alpha]$ clearly lead to less conservative tests. For example, when the $\lambda_j$'s in \eqref{eq:benchmark_gaussian_reparam} have mixed signs and $\theta_0=0$,  as in TSLS-IV, the null distribution of the unstudentized score statistic $S_0^*(\dot{\eta})$ is unbounded on the null set $\{\dot{\eta}\in \mathbb{R}_+^m:\lambda'\dot{\eta}=0\}$, so that $c_\alpha^{BB}(r_n(\beta_0); \varepsilon_1, \beta_0)=+\infty$ at $\varepsilon_1=0$, yet $c_\alpha^{BB}(r_n(\beta_0); \varepsilon_1, \beta_0)<+\infty$ for any $\varepsilon_1\in (0,\alpha)$.  
\end{remark}

Finally, we state and prove the asymptotic equivalence between the BB score test in \eqref{eq:def_cval_bb} and the Wald test in \eqref{eq:def_wald} under sequences of parameters that satisfy \eqref{eq:cond_bb_wald_equivalence}, where the signal is strong and the first-step level $\varepsilon_1$ converges to zero. These conditions are comparable to \eqref{eq:cond_ss_wald_equivalence}, under which the proposed split-sample test is asymptotically equivalent to the Wald test, but leave out the coupling weight on the \emph{feature} fold/the split ratio, which is no longer relevant.\footnote{Under the 
setup in \eqref{eq:benchmark_gaussian_split}, \eqref{eq:cond_bb_wald_equivalence} is implied by \eqref{eq:cond_ss_wald_equivalence}. As the coupling imposed in \eqref{eq:benchmark_gaussian_split} is irrelevant to the CO and BB tests, we state \eqref{eq:cond_bb_wald_equivalence} under \eqref{eq:benchmark_gaussian_full} separately for clarity. Similarly, the results on $\Phi_\alpha^{\text{Wald}}$, $\Phi_\alpha^{BB}$ and $\Phi_\alpha^{CO}$ in Proposition~\ref{prop:co_power_strong_signal} in the main text could have been stated under~\eqref{eq:benchmark_gaussian_full} instead of~\eqref{eq:benchmark_gaussian_split}.}

\begin{proposition}  
[Equivalence to the Wald test under Gaussianity and a strong signal]
\label{prop:bb_wald_equivalence}
    Consider the model in \eqref{eq:benchmark_gaussian_full}. Under sequences of 
    \begin{align*}
   \left(\frac{\mu'H\mu-\theta_0}{\lVert \Sigma^{1/2}H\mu\rVert}, \frac{\lVert \Sigma^{1/2}H\mu\rVert}{\lVert \Sigma^{1/2}H\Sigma^{1/2}\rVert_F}, \varepsilon_1\right) 
    \end{align*}
    satisfying \eqref{eq:cond_bb_wald_equivalence}, i.e.,
    \begin{align*}       
     \frac{\mu'H\mu-\theta_0}{\lVert \Sigma^{1/2}H\mu\rVert}\to \delta\in \mathbb{R}, \quad
        \varepsilon_1\to 0, \quad \mathcal{Z}_{1-\varepsilon_1/2}\frac{\lVert \Sigma^{1/2}H\Sigma^{1/2}\rVert_F}{\lVert \Sigma^{1/2}H\mu\rVert}\to 0, 
    \end{align*}
the Berger-Boos-modified score test $\mathbf{1}[S(\theta_0)>c_\alpha^{BB}(r;\varepsilon_1,\theta_0)]$ in \eqref{eq:def_cval_bb} is equivalent to the Wald test in \eqref{eq:def_wald}, i.e., 
\begin{align*}
    \Prob_{\mu,\varepsilon_1}\left(\mathbf{1}[S(\theta_0)>c_\alpha^{BB}(r;\varepsilon_1,\theta_0)]\neq \mathbf{1}[\text{Wald}_\theta(\theta_0)>\chi_{1,1-\alpha}^2]\right) \to 0.
\end{align*}
\end{proposition}

\begin{proof}[Proof of Proposition~\ref{prop:bb_wald_equivalence}]
    It suffices to prove, under \eqref{eq:cond_bb_wald_equivalence}, that  
    \begin{align*}
        \frac{S(\theta_0)}{2\lVert \Sigma^{1/2}H\mu\rVert} &= \lvert Z_S\rvert + o_p(1) \text{ for } Z_S\sim \mathcal{N}(\delta/2,1), \quad \frac{c_\alpha^{BB}(r;\varepsilon_1,\theta_0)}{2\lVert \Sigma^{1/2}H\mu\rVert} \overset{p}{\to} \mathcal{Z}_{1-\frac{\alpha}{2}}. 
    \end{align*}
    The first claim follows from the decomposition in \eqref{eq:score_stat_decomposition} and the strong signal condition \eqref{eq:strong_signal} implied by the last condition in \eqref{eq:cond_bb_wald_equivalence}. To prove the second claim, first check $\widehat{\mathcal{E}}_{0,\varepsilon_1}\neq \emptyset$ with probability approaching $1$, no matter which of the first-step boxes $\widehat{\mathcal{E}}_{\varepsilon_1}$ is used:  there exists $\tau\to -\delta/2$ which solves  
    \begin{align*}
        \left(\mu + \tau \Sigma^{1/2}\frac{ \Sigma^{1/2}H\mu}{\lVert \Sigma^{1/2}H\mu\rVert}\right)'H\left(\mu + \tau \Sigma^{1/2}\frac{ \Sigma^{1/2}H\mu}{\lVert \Sigma^{1/2}H\mu\rVert}\right)=\theta_0
    \end{align*}
    under the first and the last conditions in \eqref{eq:cond_bb_wald_equivalence}. Then  $\Prob_{\mu,\varepsilon_1} (\eta_0 \not\in \widehat{\mathcal{E}}_{0,\varepsilon_1}) \leq \text{exp}(\tau^2/2)\sqrt{\varepsilon_1}=o(1)$ from Gaussianity, where $\eta_0$ is the reparameterization \eqref{eq:benchmark_gaussian_reparam} of $\mu + \tau \Sigma^{1/2}\frac{ \Sigma^{1/2}H\mu}{\lVert \Sigma^{1/2}H\mu\rVert}$.
    
    Second, uniformly over  $\dot{\eta}\in \widehat{\mathcal{E}}_{\varepsilon_1}$, $\lvert (\sum_j \lambda_j^2 \dot{\eta}_j)^{1/2}-\lVert \Sigma^{1/2}H\mu\rVert\rvert=O(\lVert \Sigma^{1/2}H\Sigma^{1/2}\rVert_F(\mathcal{Z}_{1-\varepsilon_1/2}+\lVert W\rVert))$, implying 
    \begin{align}   \label{eq:pf_bb_wald_equivalence}
        \frac{S_0^*(\dot{\eta})}{2\lVert \Sigma^{1/2}H\mu\rVert} 
        &= \left\lvert 
        \frac{2\dot{\mu}'H\Sigma^{1/2}W^*}{2\lVert \Sigma^{1/2}H\mu\rVert}+\frac{W^{*'}\Sigma^{1/2}H\Sigma^{1/2}W^*-\text{tr}(\Sigma^{1/2}H\Sigma^{1/2})}{2\lVert \Sigma^{1/2}H\mu\rVert}\right\rvert\nonumber\\
        &= \left\lvert 
        \frac{(\sum_j \lambda_j^2 \dot{\eta}_j)^{1/2}}{\lVert \Sigma^{1/2}H\mu\rVert}Z_0 + O_p\left(\frac{\lVert \Sigma^{1/2}H\Sigma^{1/2}\rVert_F}{\lVert \Sigma^{1/2}H\mu\rVert}\right)
        \right\rvert\nonumber\\
        &= \left\lvert (1+o_p(1))Z_0
        + o_p(1)\right\rvert\nonumber\\ 
        &= |Z_0|+o_p(1),
    \end{align}  
    with $W^*\sim \mathcal{N}(0_p, I_p)$ and $Z_0=\left(\frac{\Sigma^{1/2}H\dot{\mu}}{\lVert\Sigma^{1/2}H\dot{\mu}\rVert}\right)'W^*\sim \mathcal{N}(0,1)$, from which 
    $\frac{c_\alpha^{BB}(r;\varepsilon_1,\theta_0)}{2\lVert \Sigma^{1/2}H\mu\rVert} \overset{p}{\to} \mathcal{Z}_{1-\frac{\alpha}{2}}$ follows from the definition of $c_\alpha^{BB}$. 
\end{proof}

\eqref{eq:pf_bb_wald_equivalence} in the proof above also implies the limiting power of the CO test under \eqref{eq:cond_bb_wald_equivalence}, which has $\text{CVaR}_{1-\alpha}\left(\lvert Z_0\rvert\right)=2\phi(\mathcal{Z}_{1-\alpha/2})/\alpha$ as the limiting critical value for the scaled score $S(\theta_0)/\lVert 2\Sigma^{1/2}H\mu\rVert$. 

Moreover, since $\lVert \Sigma^{1/2}Hr\rVert/ \lVert \Sigma^{1/2}H\mu\rVert \to_p 1$ under a strong signal \eqref{eq:strong_signal}, the proof above also implies $c_\alpha^{\text{Wald}_\theta}(\varepsilon_1,\theta_0)\overset{p}{\to} \chi_{1,1-\alpha}^2$ for the studentized score/Wald test along sequences of DGPs satisfying \eqref{eq:cond_bb_wald_equivalence}. 

By the same argument as in the proof of Corollary~\ref{cor:co_validity_iv}, the limiting local powers of the BB and CO tests for the Gaussian benchmark problem~\eqref{eq:benchmark_gaussian_full}  under~\eqref{eq:cond_bb_wald_equivalence} (as well as~\eqref{eq:benchmark_gaussian_split} under~\eqref{eq:cond_ss_wald_equivalence}) are also the asymptotic local powers of the feasible BB and CO tests applied to the TSLS setup in Section~\ref{sec:setup} under~\eqref{eq:tsls_local_alternative}, \eqref{eq:tsls_vanishing_feature} and \eqref{eq:stronger_signal_tsls}. This proves \Cref{prop:co_power_strong_signal}.

\section{Simulations}
\label{app:simulations}

\subsubsection*{Expression for $\Sigma_n(\beta_0)$ for standard normal instruments $Z_i\sim \mathcal{N}(0_k, I_k)$}

Our simulations use standard normal instruments. We now have $L_{\Sigma_Z^{1/2}}(Z_iZ_i'-\Sigma_Z)=\frac{1}{2}(Z_iZ_i'-I_k)$ and $\Sigma_{IV}(\beta_0)= \text{Var}\begin{pmatrix}
        \frac{1}{2}Z_iZ_i'\pi_e(\beta_0)\\
        \frac{1}{2}Z_iZ_i'\pi
    \end{pmatrix}$. Hence, with $\pi_{e,n}(\beta_0)=\pi_{Y,n}- \pi_n\beta_0$, 
\begin{align}
\label{eq:def_Sigma_sim}
    \Sigma_n(\beta_0) &= 
    \text{Var}
    \begin{pmatrix}
        L_{\Sigma_Z^{1/2}}(Z_iZ_i'-\Sigma_Z)\pi_{e,n}(\beta_0) + \Sigma_Z^{-1/2}Z_i\varepsilon_i(\beta_0)\\
        L_{\Sigma_Z^{1/2}}(Z_iZ_i'-\Sigma_Z)\pi_n + \Sigma_Z^{-1/2}Z_i\eta_i
    \end{pmatrix}
    = \Sigma_{\text{IV},n}(\beta_0) + \Sigma_{\widehat{\pi},n}(\beta_0),\nonumber\\
    \Sigma_{\text{IV},n}(\beta_0) &= \frac{1}{4} \begin{pmatrix}
        \lVert \pi_{e,n}(\beta_0)\rVert^2 I_k + \pi_{e,n}(\beta_0)\pi_{e,n}(\beta_0)' &  (\pi_{e,n}(\beta_0)'\pi_{n}) I_k + \pi_{n}\pi_{e,n}(\beta_0)' \\
        (\pi_n'\pi_{e,n}(\beta_0)) I_k + \pi_{e,n}(\beta_0)\pi_n' & \lVert \pi_n\rVert^2I_k + \pi_n\pi_n'
    \end{pmatrix},\nonumber\\
    \Sigma_{\widehat{\pi},n}(\beta_0) &= (I_2\otimes \Sigma_Z)^{-1/2}\begin{pmatrix}
                E[\varepsilon_i(\beta_0)^2Z_iZ_i'] & E[\varepsilon_i(\beta_0)\eta_iZ_iZ_i'] \\
                E[\varepsilon_i(\beta_0)\eta_iZ_iZ_i'] & 
                E[\eta_i^2Z_iZ_i']
            \end{pmatrix}
            (I_2\otimes \Sigma_Z)^{-1/2}. 
\end{align}
The second equality in the expression for $\Sigma_n(\beta_0)$ follows from the linearity of the conditional expectations. When $\pi_{Y,n},\pi_n=o(1)$, $\Sigma_{IV,n}(\beta_0)\to 0_{2k\times 2k}$ and the sandwich formula holds asymptotically. 

\begin{figure}[p]
\centering
\begin{subfigure}{0.45\textwidth}
    \centering
    \includegraphics[width=\linewidth]{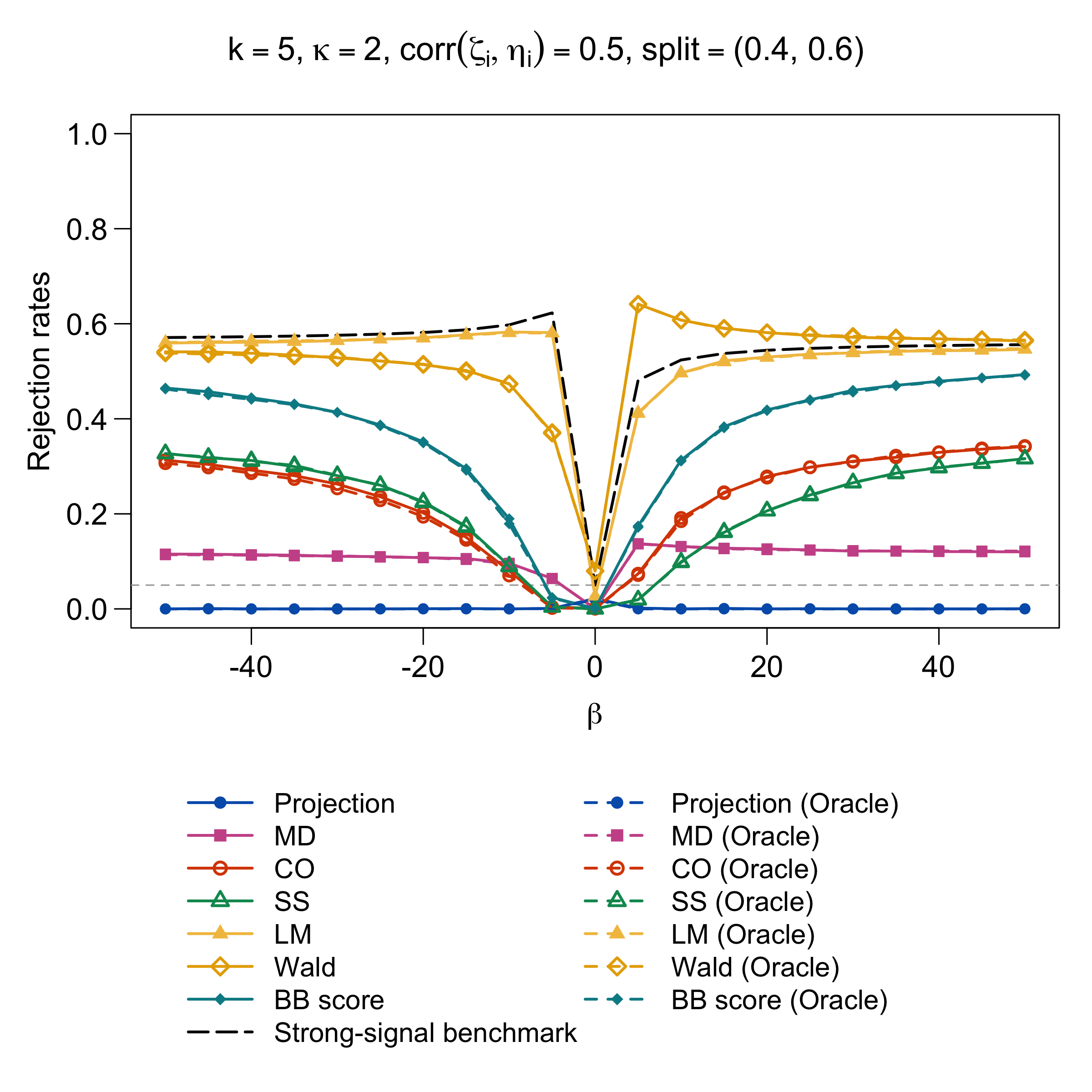}
\end{subfigure}
\hfill
\begin{subfigure}{0.45\textwidth}
    \centering
    \includegraphics[width=\linewidth]{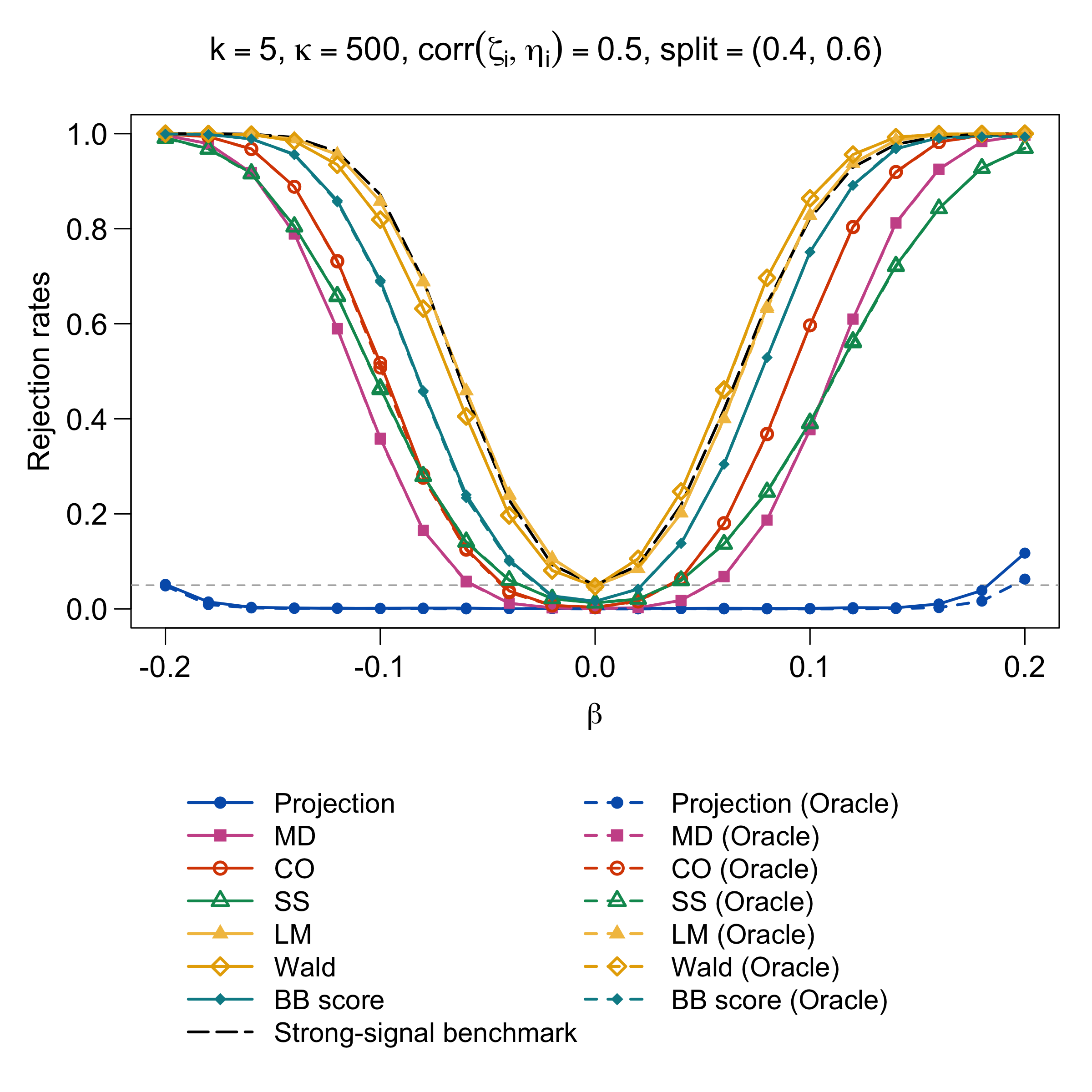}
\end{subfigure}
\begin{subfigure}{0.48\textwidth}
    \centering
    \includegraphics[width=\linewidth]{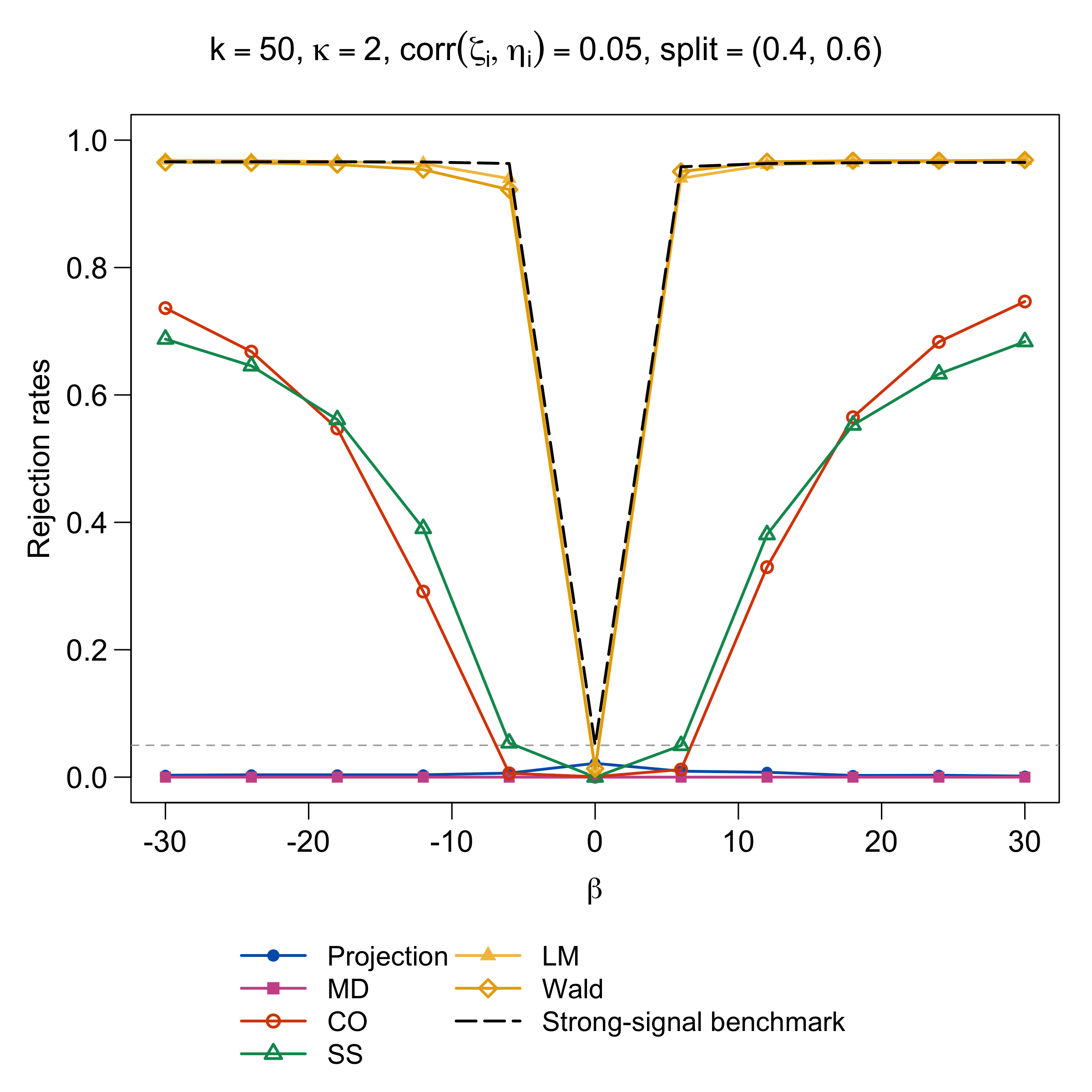}
\end{subfigure}
\hfill
\begin{subfigure}{0.45\textwidth}
    \centering
    \includegraphics[width=\linewidth]{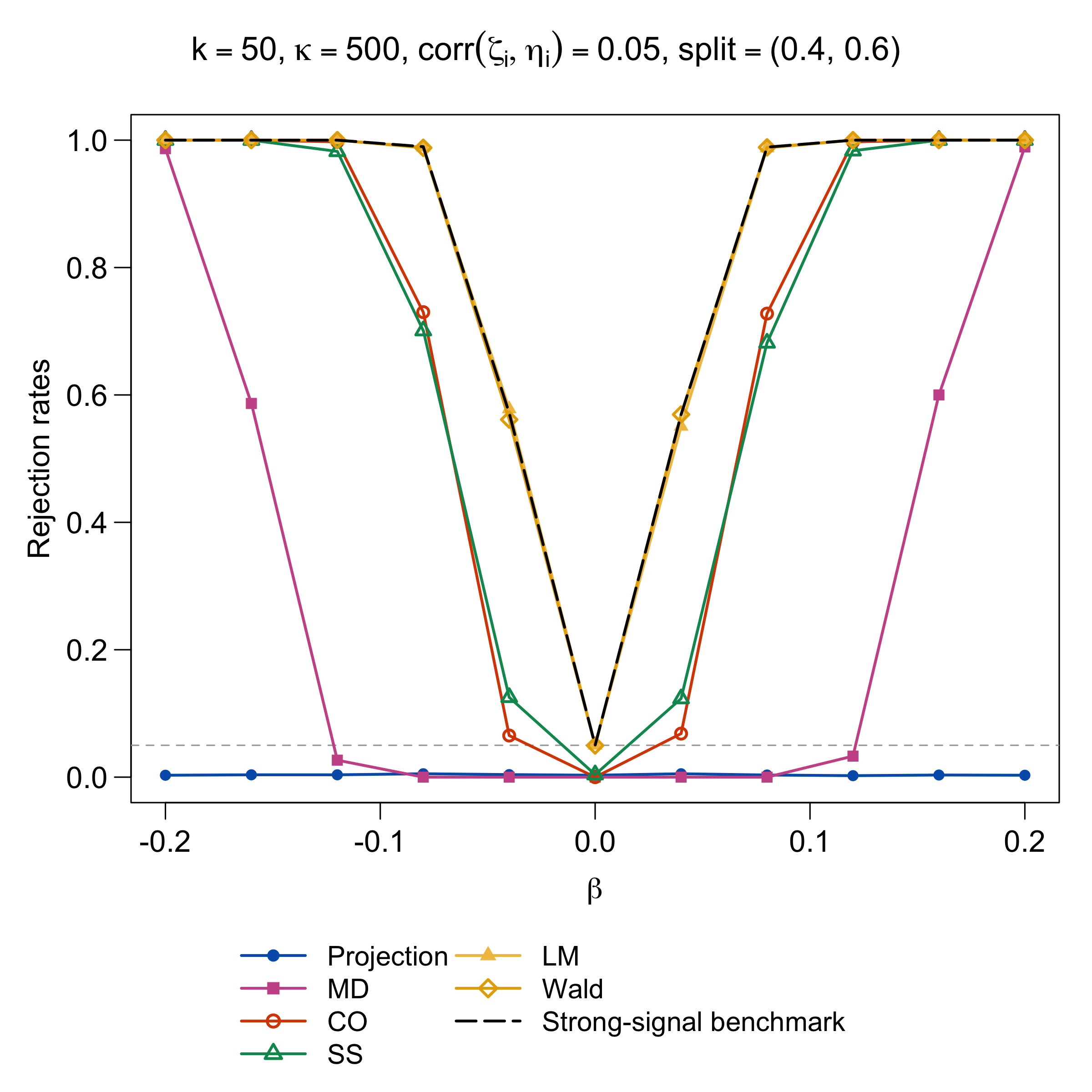}
\end{subfigure}

\caption{Rejection rates of tests under a fixed null $\beta_0=0$}
\medskip

 \begin{minipage}{0.98\textwidth}
        \scriptsize
        The nominal significance level of $5\%$ is indicated by a horizontal gray dashed line. The sample size is set at $n=20000$. The number of instruments is $k$. The measure of identification strength $\kappa$ is as defined in~\eqref{eq:id_str_measure}. Treatment effect heterogeneity 
        is modelled by $\lVert \mu_{Y,n}^\perp \rVert/\lVert \mu_{X,n} \rVert=0.5$. The reduced-form errors $\zeta_i$ and $\eta_i$ each have unit unconditional variance, and their correlation $\text{Corr}(\zeta_i, \eta_i)$ is fixed in each plot. We use $3000$ replications, with $3000$ draws of $W_b^{(2)}$ for each SS test and $3000$ draws of $S_0^*(\eta^*)$ for each CO test. All two-step tests (SS, CO and BB) use the first-step level $\varepsilon_1=\alpha/n^{1/3}$. 
        
        Tests labeled ``Oracle" use oracle $\Sigma_n(\beta_0)$ in \eqref{eq:def_Sigma_sim}, while the others use the estimated covariance $\widehat{\Sigma}_n(\beta_0)$ in Proposition~\ref{prop:Sigma_hat}. BB is computed only for $k=5$, because optimization is slow and imprecise when $k=50$. 

        Projection uses $\widehat{\mathcal{E}}_\alpha^B$, the box-shaped confidence set for $\eta$ defined in \eqref{eq:cs_eta_box} built from equal-tailed inversion of chi-squared quantiles. Similarly, BB and CO use $\widehat{\mathcal{E}}_{\varepsilon_1}^B$. MD uses the minimum distance statistic in \citet{andrews2016geometric} and the critical value $\chi_{k,1-\alpha}^2$, whose asymptotic validity is proven in Proposition~\ref{prop:am16}.  It is weakly less conservative than the projection-based test that uses the Gaussian ellipsoid $\{\dot{\mu}: \lVert\widehat{\Sigma}_n(\beta_0)^{-1/2}(r_n(\beta_0)-\dot{\mu})\rVert^2\leq \chi_{2k,1-\alpha}^2\}$. 

        LM and Wald are as defined in Appendix~\ref{app:tsls_trinity}. They are valid only under strong-signal conditions defined in the same appendix. The strong-signal benchmark $\text{Pr}(\lvert \mathcal{N}(\delta/2,1)\rvert>\mathcal{Z}_{1-\alpha/2})$, where $\delta =(\mu_n(\beta_0)'H\mu_n(\beta_0))/\lVert \Sigma_n(\beta_0)^{1/2}H\mu_n(\beta_0)\rVert$, is analytically computed. As the UMP unbiased envelope under a strong signal~\eqref{eq:strong_signal_tsls}, it is the limiting power of LM and Wald when they are valid and the limiting power of SS under \eqref{eq:tsls_vanishing_feature} and \eqref{eq:stronger_signal_tsls}. It is \emph{not} the envelope under a weak signal. Departures of the power of LM and Wald from the benchmark when $\kappa$ is small indicate distortion of the strong-signal Gaussian limit experiment by a quadratic noise term of the same order of magnitude.
    \end{minipage}
    \label{fig:power_app}
\end{figure}

\begin{figure}[p]
\centering
\begin{subfigure}{0.45\textwidth}
    \centering
    \includegraphics[width=\linewidth]{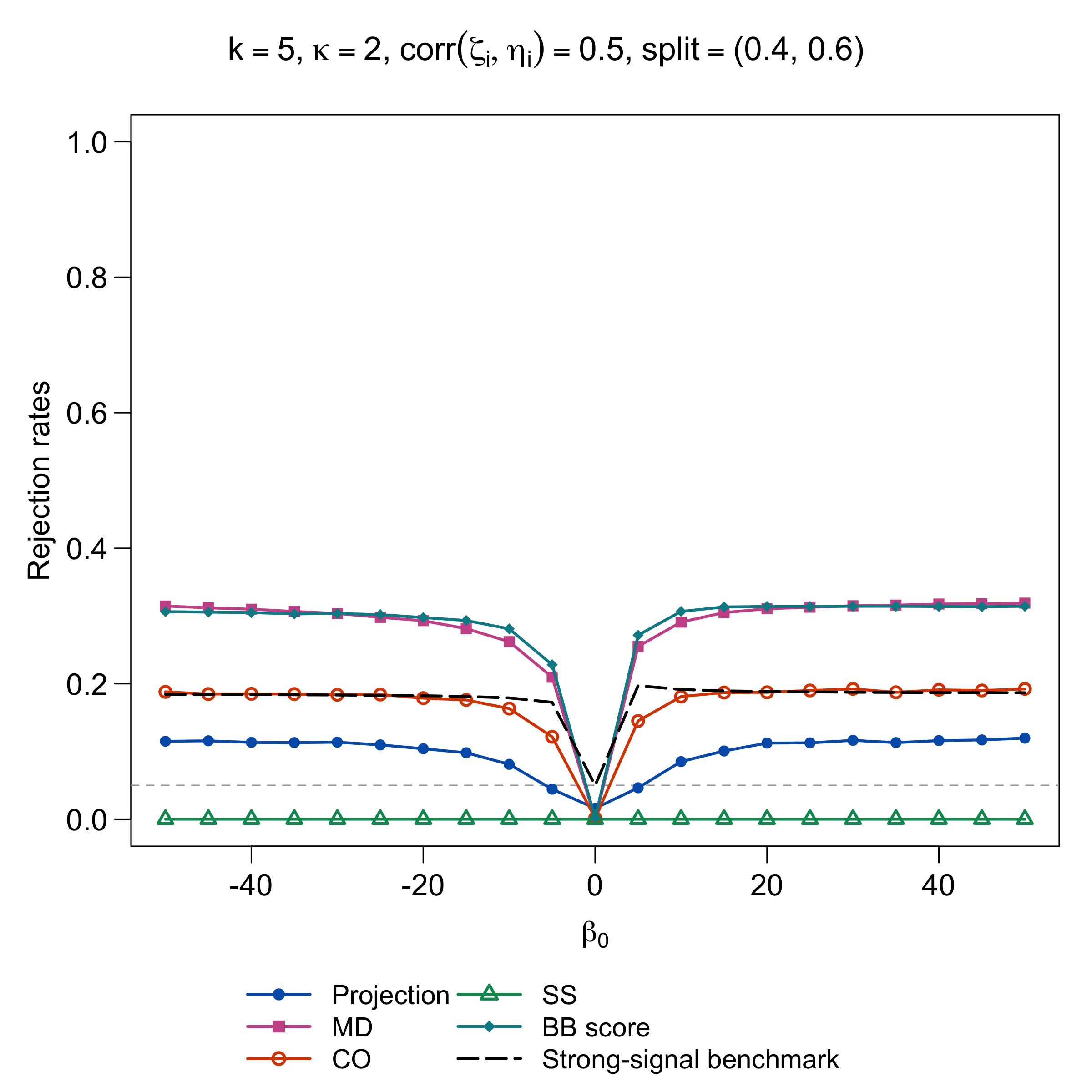}
\end{subfigure}
\hfill
\begin{subfigure}{0.45\textwidth}
    \centering
    \includegraphics[width=\linewidth]{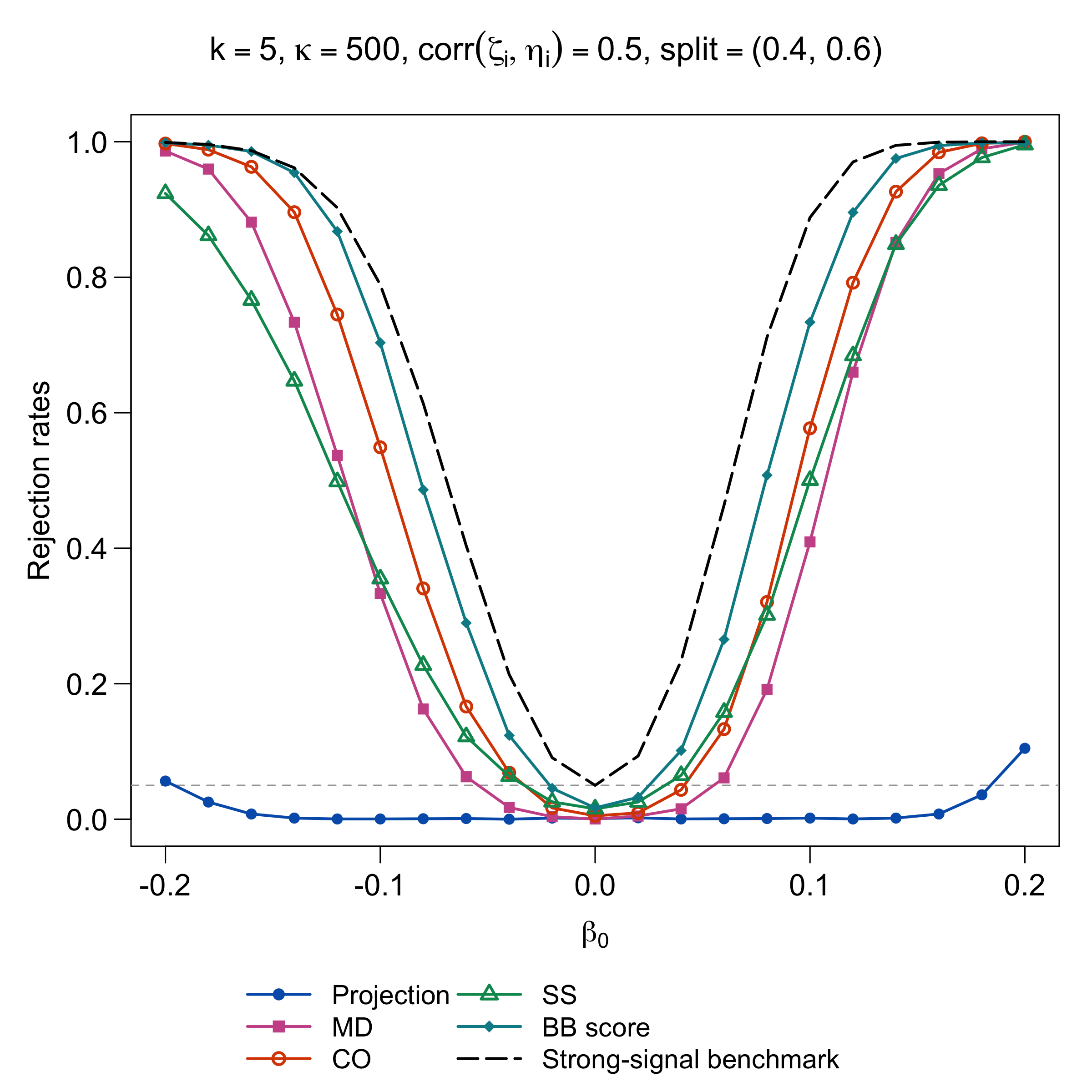}
\end{subfigure}
\begin{subfigure}{0.45\textwidth}
    \centering
    \includegraphics[width=\linewidth]{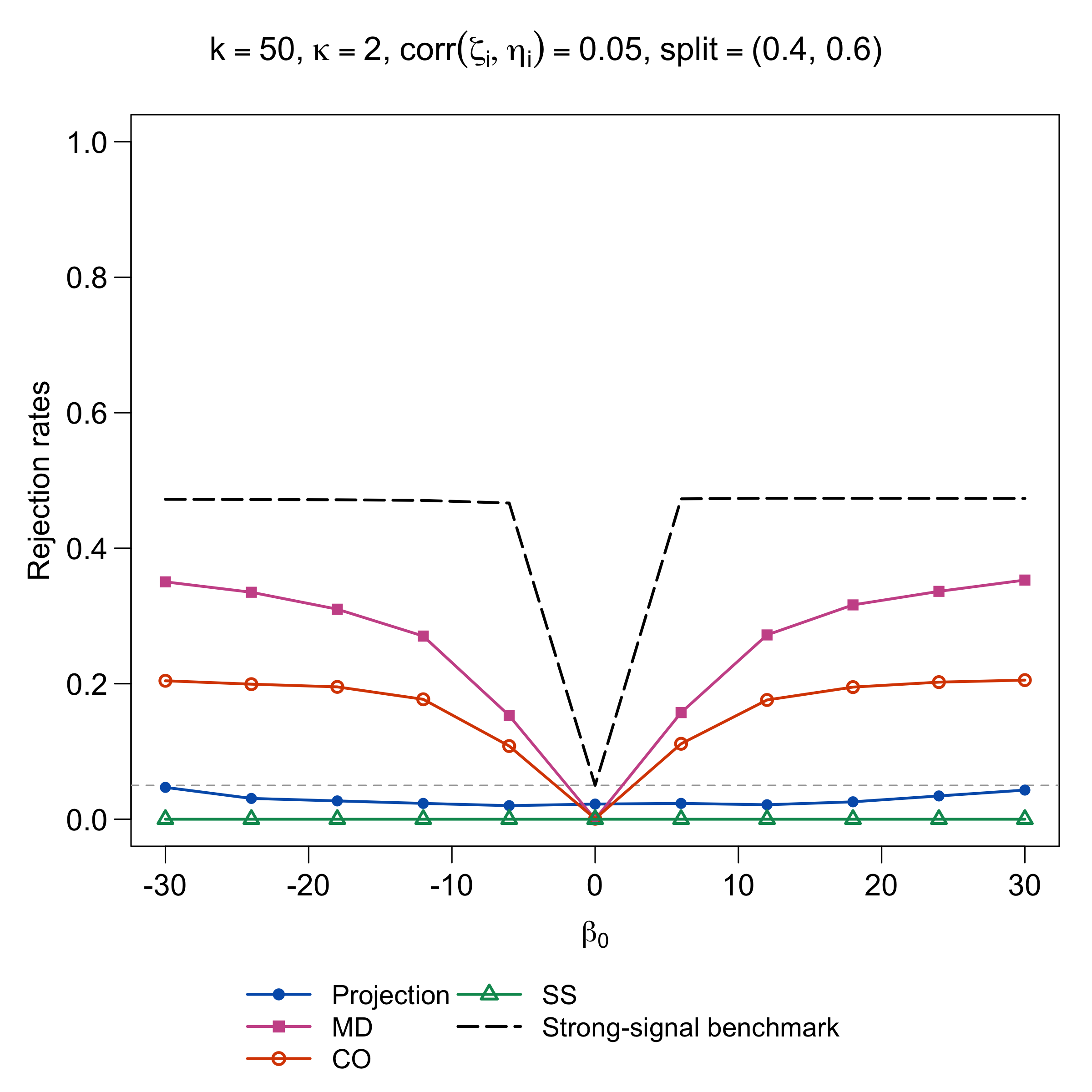}
\end{subfigure}
\hfill
\begin{subfigure}{0.45\textwidth}
    \centering
    \includegraphics[width=\linewidth]{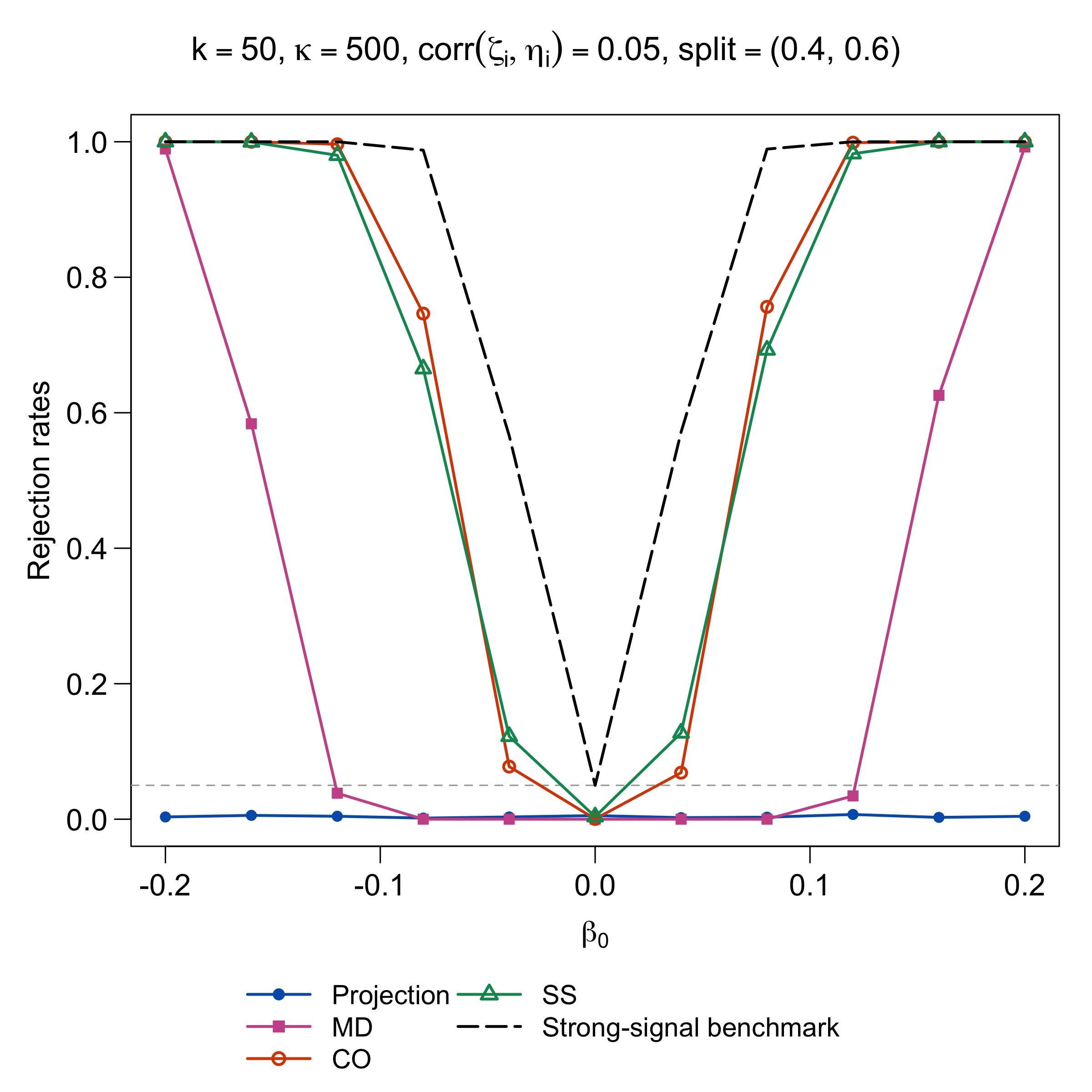}
\end{subfigure}

\caption{Rejection rates of robust tests when $\beta_0$ varies around a fixed true $\beta=0$}
\medskip

 \begin{minipage}{0.98\textwidth}
        \scriptsize
        The nominal significance level of $5\%$ is indicated by a horizontal gray dashed line. The sample size is set at $n=20000$. The number of instruments is $k$. The measure of identification strength $\kappa$ is as defined in~\eqref{eq:id_str_measure}. Treatment effect heterogeneity 
        is modelled by $\lVert \mu_{Y,n}^\perp \rVert/\lVert \mu_{X,n} \rVert=0.5$. The reduced-form errors $\zeta_i$ and $\eta_i$ each have unit unconditional variance, and their correlation $\text{Corr}(\zeta_i, \eta_i)$ is fixed in each plot. We use $3000$ replications, with $3000$ draws of $W_b^{(2)}$ for each SS test and $3000$ draws of $S_0^*(\eta^*)$ for each CO test. All two-step tests (SS, CO and BB) use the first-step level $\varepsilon_1=\alpha/n^{1/3}$. 
        
        Tests use the estimated covariance $\widehat{\Sigma}_n(\beta_0)$ in Proposition~\ref{prop:Sigma_hat}. BB is computed only for $k=5$, as optimization is time-consuming and imprecise when $k=50$. 

        Projection uses $\widehat{\mathcal{E}}_\alpha^B$, the box-shaped confidence set for $\eta$ defined in \eqref{eq:cs_eta_box} built from equal-tailed inversion of chi-squared quantiles. Similarly, BB and CO use $\widehat{\mathcal{E}}_{\varepsilon_1}^B$. MD uses the minimum distance statistic in \citet{andrews2016geometric} and the critical value $\chi_{k,1-\alpha}^2$, whose asymptotic validity is proven in Proposition~\ref{prop:am16}.  It is weakly less conservative than the projection-based test that uses the Gaussian ellipsoid $\{\dot{\mu}: \lVert\widehat{\Sigma}_n(\beta_0)^{-1/2}(r_n(\beta_0)-\dot{\mu})\rVert^2\leq \chi_{2k,1-\alpha}^2\}$. 

        The strong-signal benchmark $\text{Pr}(\lvert \mathcal{N}(\delta/2,1)\rvert>\mathcal{Z}_{1-\alpha/2})$, where $\delta =(\mu_n(\beta_0)'H\mu_n(\beta_0))/\lVert \Sigma_n(\beta_0)^{1/2}H\mu_n(\beta_0)\rVert$, is analytically computed. As the UMP unbiased envelope under a strong signal~\eqref{eq:strong_signal_tsls}, it is  the limiting power of SS under \eqref{eq:tsls_vanishing_feature} and \eqref{eq:stronger_signal_tsls}. It is \emph{not} the envelope under a weak signal.
    \end{minipage}
    \label{fig:power_fixedbeta}
\end{figure}

\end{document}